\pdfoutput=1

\documentclass[12pt,a4paper]{article}

\usepackage{ifthen} 
\newboolean{pdflatex}

\newboolean{articletitles}
\setboolean{articletitles}{true} 

\newboolean{uprightparticles}
\setboolean{uprightparticles}{false} 

\def\paperauthors{LHCb RICH group} 
\def\paperasciititle{Commissioning, operations and performance of the upgraded LHCb RICH detectors}
\def\papertitle{Commissioning, operations and performance of the upgraded \lhcb \rich detectors}
\def\paperkeywords{{Cherenkov and transition radiation}, {Cherenkov detectors}, {Particle identification methods}, {Performance of High Energy Physics Detectors}}
\def\papercopyright{\the\year\ CERN for the benefit of the LHCb collaboration}
\def\paperlicence{CC BY 4.0 licence}
\def\paperlicenceurl{https://creativecommons.org/licenses/by/4.0/}

\usepackage[top=1in, bottom=1.25in, left=1in, right=1in]{geometry}

\usepackage{microtype}
\usepackage{lineno}  %
\usepackage{xspace} %
\usepackage{caption} %

\usepackage{graphicx}  %
\usepackage{color}
\usepackage{colortbl}

\usepackage{amsmath} %
\usepackage{amssymb}
\usepackage{amsfonts}
\usepackage{upgreek} %

\newcommand*\patchAmsMathEnvironmentForLineno[1]{%
\expandafter\let\csname old#1\expandafter\endcsname\csname #1\endcsname
\expandafter\let\csname oldend#1\expandafter\endcsname\csname
end#1\endcsname
 \renewenvironment{#1}%
   {\linenomath\csname old#1\endcsname}%
   {\csname oldend#1\endcsname\endlinenomath}%
}
\newcommand*\patchBothAmsMathEnvironmentsForLineno[1]{%
  \patchAmsMathEnvironmentForLineno{#1}%
  \patchAmsMathEnvironmentForLineno{#1*}%
}
\AtBeginDocument{%
\patchBothAmsMathEnvironmentsForLineno{equation}%
\patchBothAmsMathEnvironmentsForLineno{align}%
\patchBothAmsMathEnvironmentsForLineno{flalign}%
\patchBothAmsMathEnvironmentsForLineno{alignat}%
\patchBothAmsMathEnvironmentsForLineno{gather}%
\patchBothAmsMathEnvironmentsForLineno{multline}%
\patchBothAmsMathEnvironmentsForLineno{eqnarray}%
}

\usepackage[pdftex]{hyperref}
\usepackage{hyperxmp}
\hypersetup{
            pdfauthor={\paperauthors},
            pdftitle={\paperasciititle},
            pdfkeywords={\paperkeywords},
            pdfcopyright={Copyright (C) \papercopyright},
            pdflicenseurl={\paperlicenceurl}}

\usepackage[colorinlistoftodos,textsize=scriptsize]{todonotes}

\usepackage[bottom,flushmargin,hang,multiple]{footmisc}

\usepackage[all]{hypcap} %

\usepackage{xspace} 
\usepackage{upgreek}

\def\lhcb   {\mbox{LHCb}\xspace}

\def\cern {\mbox{CERN}\xspace}
\def\lhc    {\mbox{LHC}\xspace}

\def\velo   {VELO\xspace}
\def\rich   {RICH\xspace}
\def\richone {RICH1\xspace}
\def\richtwo {RICH2\xspace}

\def\MagUp {\mbox{\em Mag\kern -0.05em Up}\xspace}

\def\ecs    {ECS\xspace}

\ifthenelse{\boolean{uprightparticles}}%
{

 \def\Ppi         {\ensuremath{\uppi}\xspace}

 \def\PDelta      {\ensuremath{\Delta}\xspace}                 
 \def\PXi         {\ensuremath{\Xi}\xspace}                 
 \def\PLambda     {\ensuremath{\Lambda}\xspace}                 
 \def\PSigma      {\ensuremath{\Sigma}\xspace}                 
 \def\POmega      {\ensuremath{\Omega}\xspace}                 
 \def\PUpsilon    {\ensuremath{\Upsilon}\xspace}
 \let\oldPi\Pi
 \def\PPi         {\ensuremath{\oldPi}\xspace}

 \def\PB      {\ensuremath{\mathrm{B}}\xspace}                 
                  
 \def\PD      {\ensuremath{\mathrm{D}}\xspace}

 \def\PK      {\ensuremath{\mathrm{K}}\xspace}

 \def\Pi      {\ensuremath{\mathrm{i}}\xspace}

 \def\Pp      {\ensuremath{\mathrm{p}}\xspace}

 \def\Ps      {\ensuremath{\mathrm{s}}\xspace}

 \def\thebaroffset{0.0em}
}
{

 \def\Ppi         {\ensuremath{\pi}\xspace}

 \mathchardef\PDelta="7101
 \mathchardef\PXi="7104
 \mathchardef\PLambda="7103
 \mathchardef\PSigma="7106
 \mathchardef\POmega="710A
 \mathchardef\PUpsilon="7107
 \mathchardef\PPi="7105
                  
 \def\PB      {\ensuremath{B}\xspace}                 
                  
 \def\PD      {\ensuremath{D}\xspace}

 \def\PK      {\ensuremath{K}\xspace}

 \def\Pi      {\ensuremath{i}\xspace}

 \def\Pp      {\ensuremath{p}\xspace}

 \def\Ps      {\ensuremath{s}\xspace}

 \def\thebaroffset{0.18em}
}
\newcommand{\offsetoverline}[2][\thebaroffset]{\kern #1\overline{\kern -#1 #2}}%

\makeatletter
\ifcase \@ptsize \relax%
  \newcommand{\miniscule}{\@setfontsize\miniscule{4}{5}}%
\or%
  \newcommand{\miniscule}{\@setfontsize\miniscule{5}{6}}%
\or%
  \newcommand{\miniscule}{\@setfontsize\miniscule{5}{6}}%
\fi
\makeatother

\DeclareRobustCommand{\optbar}[1]{\shortstack{{\miniscule (\rule[.5ex]{1.25em}{.18mm})}
  \\ [-.7ex] $#1$}}

\def\squark    {{\ensuremath{\Ps}}\xspace}

\def\pion   {{\ensuremath{\Ppi}}\xspace}

\def\pip    {{\ensuremath{\pion^+}}\xspace}
\def\pim    {{\ensuremath{\pion^-}}\xspace}

\def\kaon    {{\ensuremath{\PK}}\xspace}

\def\KorKbar {\kern \thebaroffset\optbar{\kern -\thebaroffset \PK}{}\xspace}

\def\Km      {{\ensuremath{\kaon^-}}\xspace}

\def\D       {{\ensuremath{\PD}}\xspace}

\def\DorDbar {\kern \thebaroffset\optbar{\kern -\thebaroffset \PD}\xspace}
\def\Dz      {{\ensuremath{\D^0}}\xspace}

\def\Dp      {{\ensuremath{\D^+}}\xspace}
\def\Dm      {{\ensuremath{\D^-}}\xspace}

\def\DpDm    {\ensuremath{\Dp {\kern -0.16em \Dm}}\xspace}

\def\Dstarp  {{\ensuremath{\D^{*+}}}\xspace}

\def\B       {{\ensuremath{\PB}}\xspace}

\def\BorBbar {\kern \thebaroffset\optbar{\kern -\thebaroffset \PB}\xspace}

\def\Bd      {{\ensuremath{\B^0}}\xspace}

\def\BdorBdbar {\kern \thebaroffset\optbar{\kern -\thebaroffset \Bd}\xspace}

\def\Bs      {{\ensuremath{\B^0_\squark}}\xspace}

\def\BsorBsbar {\kern \thebaroffset\optbar{\kern -\thebaroffset \Bs}\xspace}

\def\Y#1S{\ensuremath{\PUpsilon{(#1S)}}\xspace}

\def\proton      {{\ensuremath{\Pp}}\xspace}

\def\LorLbar     {\kern \thebaroffset\optbar{\kern -\thebaroffset \PLambda}\xspace}
\def\Lambdares   {{\ensuremath{\PLambda}}\xspace}

\def\to                 {\ensuremath{\rightarrow}\xspace}

\def\CP                {{\ensuremath{C\!P}}\xspace}

\def\AT#1     {\ensuremath{A_{\mathrm{T}}^{#1}}\xspace}           %

\def\C#1      {\ensuremath{\mathcal{C}_{#1}}\xspace}                       %
\def\Cp#1     {\ensuremath{\mathcal{C}_{#1}^{'}}\xspace}                    %
\def\Ceff#1   {\ensuremath{\mathcal{C}_{#1}^{\mathrm{(eff)}}}\xspace}        %
\def\Cpeff#1  {\ensuremath{\mathcal{C}_{#1}^{'\mathrm{(eff)}}}\xspace}       %
\def\Ope#1    {\ensuremath{\mathcal{O}_{#1}}\xspace}                       %
\def\Opep#1   {\ensuremath{\mathcal{O}_{#1}^{'}}\xspace}                    %

\newcommand{\nospaceunit}[1]{\ensuremath{\text{#1}}}       
\newcommand{\aunit}[1]{\ensuremath{\text{\,#1}}}       

\newcommand{\tev}{\aunit{Te\kern -0.1em V}\xspace}
\newcommand{\gev}{\aunit{Ge\kern -0.1em V}\xspace}
\newcommand{\mev}{\aunit{Me\kern -0.1em V}\xspace}
\newcommand{\kev}{\aunit{ke\kern -0.1em V}\xspace}
\newcommand{\ev}{\aunit{e\kern -0.1em V}\xspace}
 
\newcommand{\mevc}{\ensuremath{\aunit{Me\kern -0.1em V\!/}c}\xspace}
\newcommand{\gevc}{\ensuremath{\aunit{Ge\kern -0.1em V\!/}c}\xspace}
\newcommand{\mevcc}{\ensuremath{\aunit{Me\kern -0.1em V\!/}c^2}\xspace}
\newcommand{\gevcc}{\ensuremath{\aunit{Ge\kern -0.1em V\!/}c^2}\xspace}

\def\cma  {\ensuremath{\aunit{cm}^2}\xspace}
\def\mm   {\aunit{mm}\xspace}
\def\mma  {\ensuremath{\aunit{mm}^2}\xspace}

\def\fb   {\ensuremath{\aunit{fb}}\xspace}
\def\invfb   {\ensuremath{\fb^{-1}}\xspace}

\def\mus  {\ensuremath{\,\upmu\nospaceunit{s}}\xspace}
\def\ns   {\ensuremath{\aunit{ns}}\xspace}

\def\mhz  {\ensuremath{\aunit{MHz}}\xspace}
\def\khz  {\ensuremath{\aunit{kHz}}\xspace}

\def\gsim{{~\raise.15em\hbox{$>$}\kern-.85em
          \lower.35em\hbox{$\sim$}~}\xspace}
\def\lsim{{~\raise.15em\hbox{$<$}\kern-.85em
          \lower.35em\hbox{$\sim$}~}\xspace}

\def\mrad{\aunit{mrad}\xspace}

\newcommand{\lum} {\ensuremath{\mathcal{L}}\xspace}

\def\tell1  {TELL1\xspace}
\def\ukl1   {UKL1\xspace}

\def\cfourften     {\ensuremath{\mathrm{ C_4 F_{10}}}\xspace}
\def\cffour        {\ensuremath{\mathrm{ CF_4}}\xspace}

\newcommand{\eg}{\mbox{\itshape e.g.}\xspace}
\newcommand{\ie}{\mbox{\itshape i.e.}\xspace}

\newcommand{\lhcborcid}[1]{\href{https://orcid.org/#1}{\hspace*{0.1em}\raisebox{-0.45ex}{\includegraphics[width=1em]{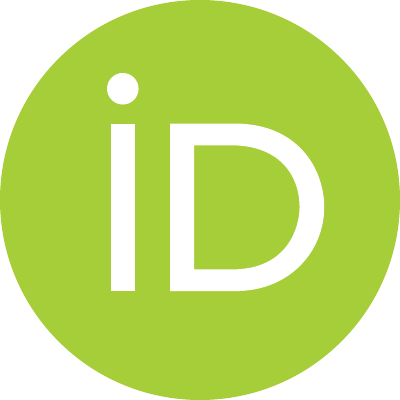}}}}

\usepackage{cite} %
\usepackage{mciteplus}

\usepackage{longtable}

\usepackage{subcaption}
\usepackage{graphicx}
\usepackage{float}
\usepackage{comment}

\begin{document}

\renewcommand{\thefootnote}{\fnsymbol{footnote}}
\setcounter{footnote}{1}

\begin{titlepage}
\pagenumbering{roman}

\vspace*{-1.5cm}
\centerline{\large EUROPEAN ORGANIZATION FOR NUCLEAR RESEARCH (CERN)}
\vspace*{1.5cm}
\noindent
\begin{tabular*}{\linewidth}{lc@{\extracolsep{\fill}}r@{\extracolsep{0pt}}}
\ifthenelse{\boolean{pdflatex}}%
{\vspace*{-1.5cm}\mbox{\!\!\!\includegraphics[width=.14\textwidth]{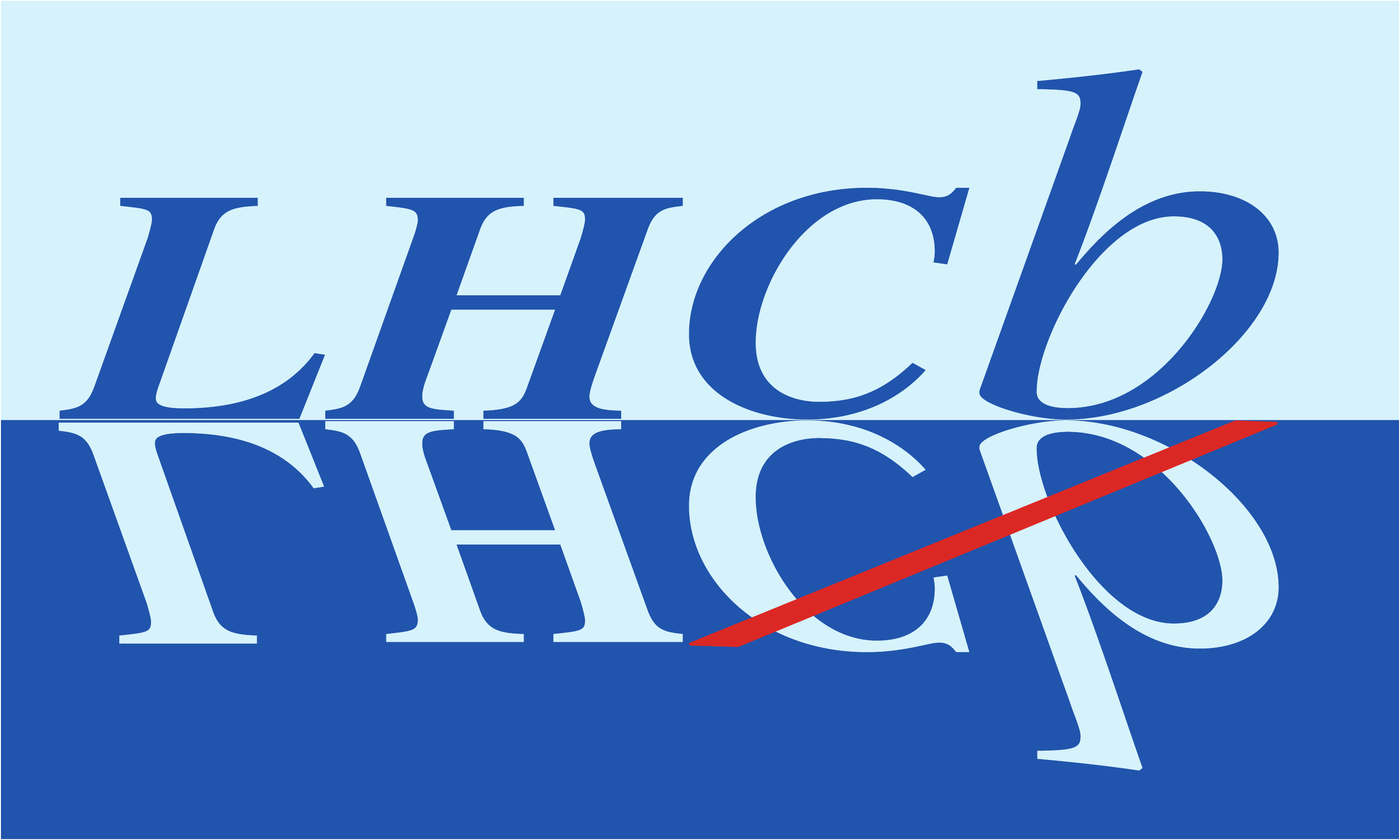}} & &}%
{\vspace*{-1.2cm}\mbox{\!\!\!\includegraphics[width=.12\textwidth]{lhcb-logo-eps-converted-to.pdf}} & &}%
\\
 & & CERN-LHCb-DP-2026-005 \\
 & & December 23, 2026 \\ %
 & & \\
\end{tabular*}

\vspace*{3.0cm}

{\normalfont\bfseries\boldmath\huge
\begin{center}
  \papertitle 
\end{center}
}

\vspace*{2.0cm}

\begin{center}
\paperauthors\footnote{Authors are listed at the end of this paper.}
\end{center}

\vspace{\fill}

\begin{abstract}
  \noindent
  The upgraded Ring-Imaging Cherenkov detectors of the \lhcb experiment have been operated 
  throughout \lhc Run~3 (2022--2026) under significantly increased luminosity and 
  a triggerless readout, in which the data from every 25\ns bunch crossing (40\mhz) are digitised and transmitted without 
  a hardware selection stage.
   This paper presents the quality-assurance programme, commissioning procedures, operational experience, 
   calibration strategies and performance achieved during the Run~3 data taking. 
   The combined data-taking and data-quality efficiency exceeded 99\%.
    The upgraded system achieves Cherenkov-angle resolutions of $1.028\pm0.034$\mrad in \richone and $0.568\pm0.024$\mrad in \richtwo, 
    and mean photon yields of about 45 and 23 photons per track in \richone and \richtwo, respectively. Kaon identification efficiencies above 95\% are achieved while maintaining pion misidentification probabilities below 5\% over the 2.6--100\gevc momentum range. These results demonstrate the successful operation of the upgraded RICH detectors and confirm their capability to provide the charged-hadron identification performance required for the \lhcb physics programme in Run~3 and beyond.
\end{abstract}

\vspace*{2.0cm}

\begin{center}
  Submitted to JINST
\end{center}

\vspace{\fill}

{\footnotesize 
\centerline{\copyright~\papercopyright. \href{\paperlicenceurl}{\paperlicence}.}}
\vspace*{2mm}

\end{titlepage}

\newpage
\setcounter{page}{2}
\mbox{~}

\renewcommand{\thefootnote}{\arabic{footnote}}
\setcounter{footnote}{0}

\cleardoublepage

\pagestyle{plain} 
\setcounter{page}{1}
\pagenumbering{arabic}

\section{Introduction}
\label{sec:Introduction}

The \lhcb experiment~\cite{LHCb-DP-2008-001} is designed to perform a wide variety of precise flavour physics measurements 
at the Large Hadron Collider (\lhc), including the determination of \CP violation parameters in the quark sector 
and studies of very rare decays that provide indirect probes of physics beyond the Standard Model (SM). 
In addition, the core physics programme of the \lhcb experiment has been extended to other open questions within the SM, 
\eg the understanding of the low-energy regime of Quantum Chromodynamics through hadron-spectroscopy studies. 
An essential ingredient to achieve these goals is particle identification (PID), in particular 
the discrimination between charged hadrons (pions, kaons and protons) over the momentum range typical 
of particles produced at the \lhc. During Run~1 and~2, the two Ring-Imaging 
Cherenkov (\rich) detectors, \richone and \richtwo, provided excellent charged hadron 
identification over a broad momentum range extending from approximately 3\gevc up to 
100\gevc~\cite{LHCb-DP-2012-003, Calabrese:2022eju}.\footnote{Run~1 refers 
to the 2011 and 2012 data-taking periods, during which $pp$ collision data corresponding to an integrated luminosity 
of about 3\invfb were collected at centre-of-mass energies of 7 and 8\tev, respectively. 
Run~2 started in 2015 and finished in 2018: 
about 6\invfb of $pp$ collision data were recorded at 13\tev.}

The excellent performance of the \lhcb detector~\cite{LHCb-DP-2014-002} motivated a major upgrade of the experiment, 
referred to as \lhcb Upgrade I, which was carried out during \lhc Long Shutdown 2 (2019 -- 2021). 
All detector subsystems were substantially redesigned or improved to operate at an instantaneous 
luminosity of $\lum=2 \times 10^{33}\,\mathrm{cm}^{-2}\,\mathrm{s}^{-1}$, approximately 
five times larger than that used during Run~2. In addition, the 
hardware-level trigger (the first, electronics-based, event-selection stage) 
was removed and replaced by a triggerless read-out architecture operating at the full 40\mhz \lhc crossing rate. 
Events are now selected by a fully software-based trigger system running at approximately 30\mhz, 
effectively improving the selection efficiency for fully hadronic decays of heavy-flavoured hadrons 
by about a factor two with respect to Run~1 and~2~\cite{LHCb:2023hlw}.\footnote{Not all \lhc crossings contain colliding bunches in \lhcb. During the \lhc physics production phase, 
the colliding bunch-crossing rate is about 25\mhz and the beam-gas rate is approximately 2.5\mhz.}

\lhc Run~3 started in 2022. The first two years were devoted primarily to experiment commissioning and optimisation.
Physics data-taking ran from 2024 to 2026, during which the \lhc delivered to \lhcb a $pp$ integrated luminosity of approximately 27\invfb at a centre-of-mass energy of 13.6\tev, \ie three times the integrated luminosity 
collected during Run~1 and~2 combined. In addition to $pp$ collisions, \lhcb recorded a broad programme of fixed-target, proton-ion and ion-ion collisions.

The performance of the \rich detectors is determined primarily by the number of detected Cherenkov 
photons per track (photon yield) and by the Cherenkov-angle resolution. Achieving optimal performance therefore 
requires precise calibration of the photon-detection chain, effective suppression of detector backgrounds, 
and stable long-term detector operation. The activities described in this paper cover these aspects and span 
approximately a decade, from component qualification during the production phase to detector operations and performance 
during Run~3. 

This paper is organised as follows. Section~\ref{sec:DetectorDescription} describes the upgraded photon-detection 
system and the path from production and quality assurance to detector installation. Section~\ref{sec:DetectorOperations} 
discusses detector operations, monitoring procedures and timing alignment. 
The optimisation and calibration of the opto-electronics chain are presented in Sec.~\ref{sec:Calibration}. Section~\ref{sec:performance} describes the high-level calibration procedures and detector performance, including Cherenkov-angle resolutions, photon yields and particle-identification capabilities. Finally, the main performance metrics of the upgraded \rich detectors are summarised in Sec.~\ref{sec:Conclusions}. \space

\section{Photon detection chain}
\label{sec:DetectorDescription}

The upgraded \rich system retains the gaseous radiators (the media in which charged particles emit Cherenkov light) used 
during Run~1 and~2, namely \cfourften in \richone and \cffour in \richtwo, 
while preserving the overall detector footprint. \richone covers an angular acceptance of $\pm (25$--$300)\mrad$ 
in the magnet bending plane (limited at low angles by the beam pipe size) 
and $\pm250\mrad$ in the vertical direction, extending from 990 to 2165\mm along the $z$ axis\footnote{The magnet bending plane 
is the horizontal, $x$-$z$ plane, with the $z$ coordinate along the beam axis and $y$ being the vertical direction.}.
Its photon-detector planes are located above and below the beam pipe. \richtwo is located downstream of the dipole magnet and is optimised to maximise the detection of high-momentum particles. It covers an angular acceptance of $\pm (15$--$120)\mrad$ in the bending plane and $\pm100\mrad$ in the vertical direction, 
extending from 9500 to 11832\mm along the $z$ axis. Its photon-detector planes are located on either side of the beam pipe, 
on the positive and negative $x$ sides in \lhcb coordinates (left and right in the horizontal plane).

\begin{figure}[tb]
  \begin{center}
    \includegraphics[width=0.5\textwidth]{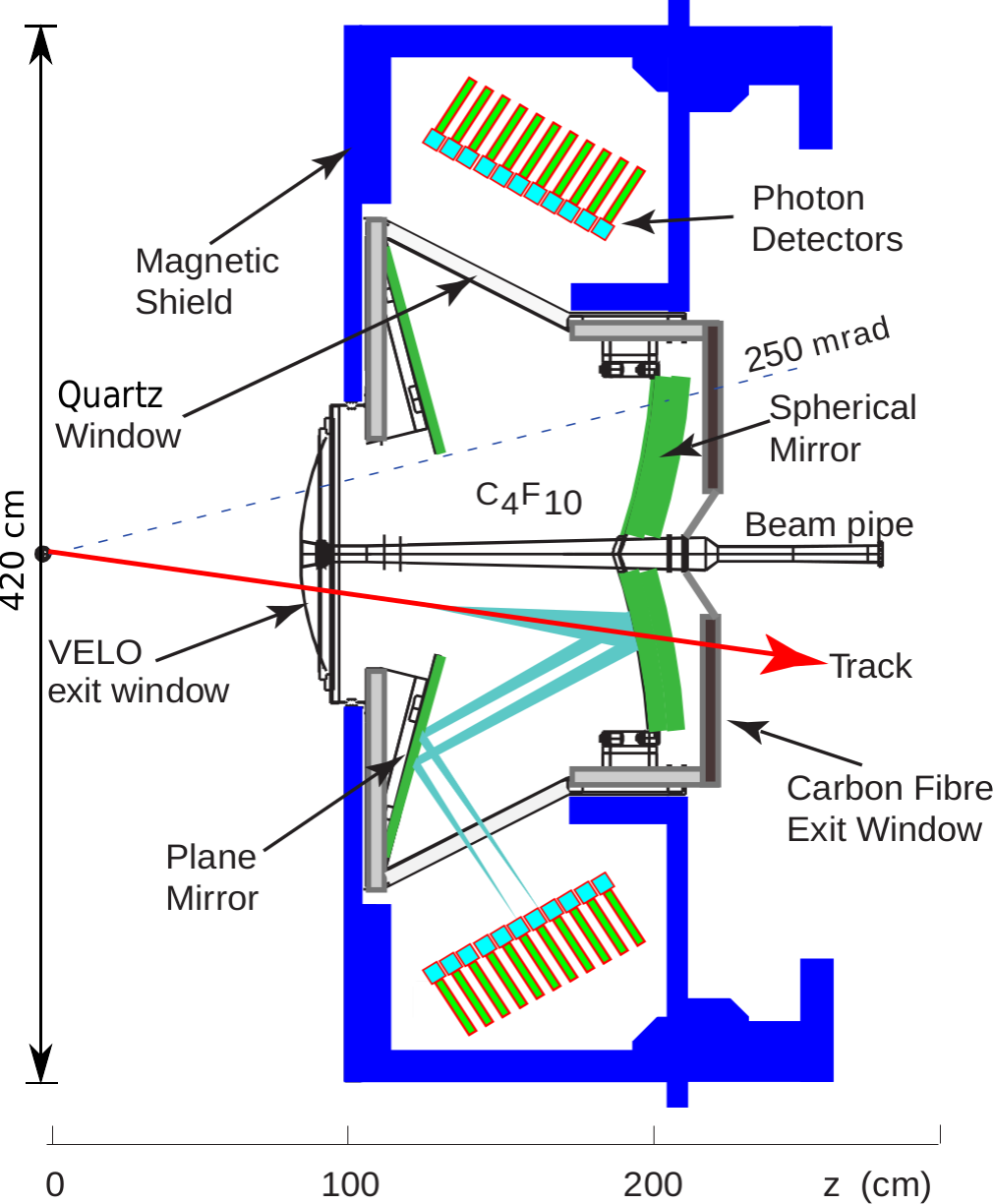}
    \includegraphics[width=0.45\textwidth]{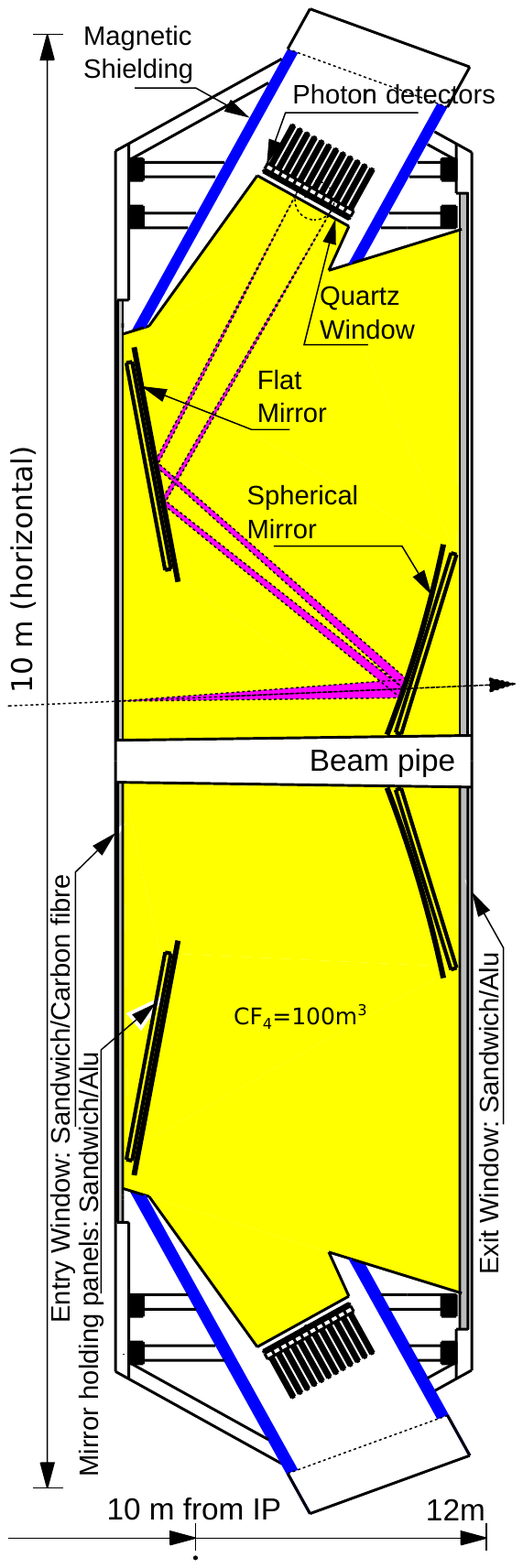}  
  \end{center}
  \caption{
    Schematic views of (left) \richone, side view, and (right) \richtwo, top view.}
  \label{fig:richOneEvolution}
\end{figure}

While the optical system and structure of \richtwo were largely retained from Run~2, \richone was completely 
re-optimised and rebuilt aiming to cope with the increased instantaneous luminosity by distributing Cherenkov 
photons more uniformly across the photon-detector planes and improving the angular resolution. 
These goals were achieved by increasing the radius of curvature of the spherical mirrors by a factor of 
approximately $\sqrt{2}$, reducing the tilt of the optical elements, and moving the focal plane further outside 
the spectrometer acceptance. These modifications reduced the expected peak photon-hit density by approximately a 
factor of two, reduced the contribution from pixel granularity to the angular resolution, and decreased the uncertainty 
associated with the photon emission point (the unknown position along the track at which each photon is emitted). In addition, the new configuration of the \richone spherical mirrors increased 
the radiator length along the beam line by approximately 100\mm, increasing the mean number of emitted Cherenkov photons 
per charged particle by about 15\%. Schematic views of the upgraded \richone and \richtwo optics and mechanics for 
Run~3 are shown in Fig.~\ref{fig:richOneEvolution}.

The photon-detection chain was completely redesigned in both \richone and \richtwo to meet the requirements of 
the \lhcb Upgrade I triggerless 40\mhz read-out architecture. The improved matching of the quantum efficiency (the probability that an incident photon produces a photo-electron) 
of the new photon sensors with the dispersion properties of the gas radiators made it possible to further improve the angular resolution, 
by reducing the chromatic uncertainty, and to increase the expected photon yield with respect to Run~1 and~2, 
as shown in Sec.~\ref{sec:performance}. 

\subsection{Opto-electronics chain design}

\begin{figure}[tb]
    \centering
    \includegraphics[width=0.75\linewidth]{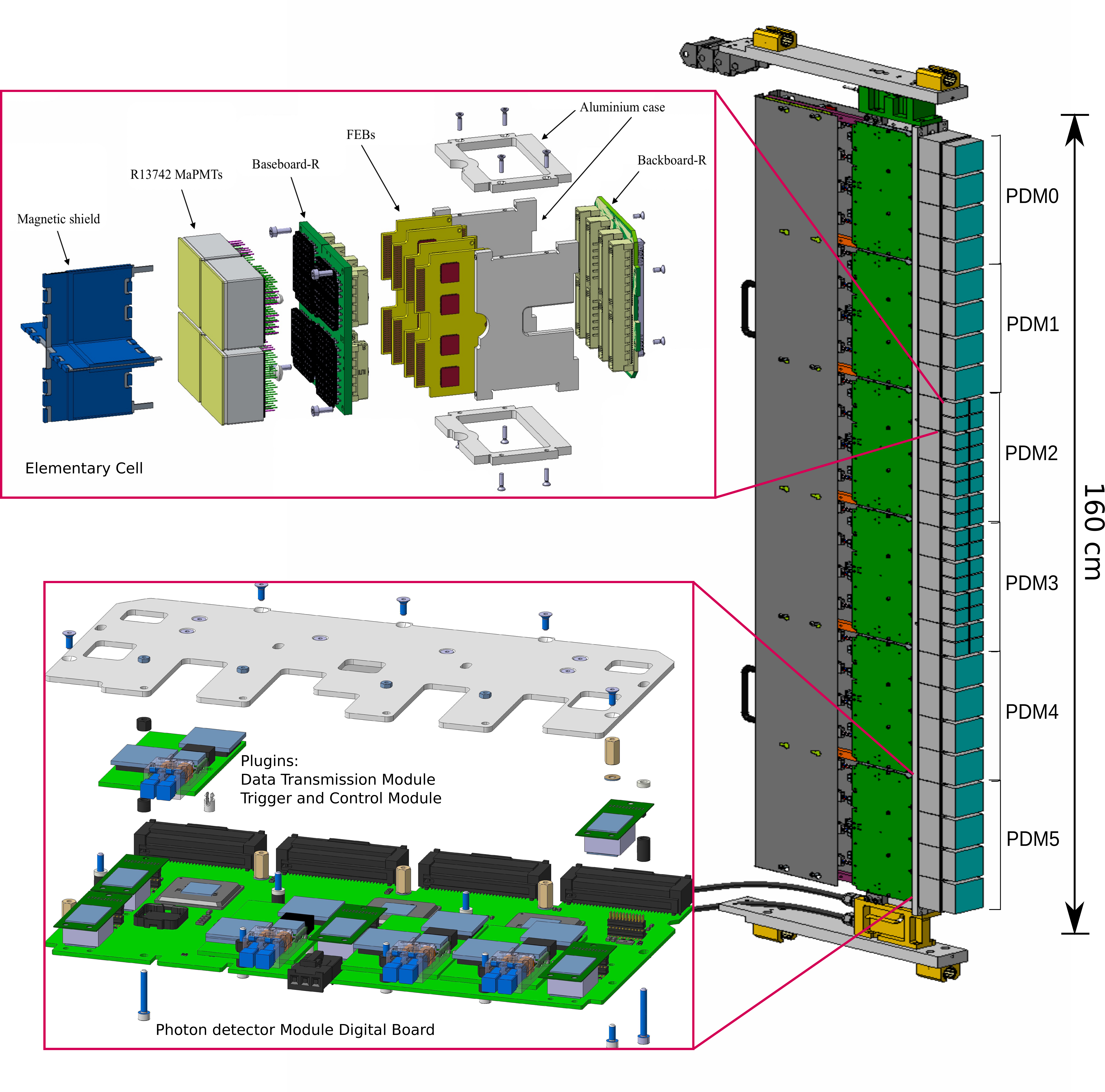}
    \caption{Schematic view of a \richtwo column (right). Each column is composed of six PDMs. Each PDM is composed of four ECs (top left), read out by PDMDBs (bottom left).}
    \label{fig:labels_rich}
\end{figure}

The previously employed Hybrid Photon Detectors~\cite{TA2:1999awj}, 
with embedded read-out electronics operating at 1\mhz, have been replaced by Multi-anode Photomultiplier Tubes (MaPMTs) 
and by new front-end electronics capable of digitising, packing and sending zero-suppressed data from the detector to the 
event-builder farm (the computer cluster that assembles the data fragments from all subdetectors into complete events) at 
the full 40\mhz \lhc crossing rate. Two models of Hamamatsu MaPMTs were selected: the R13742 
(custom version of the R11265), installed in \richone and the central region of \richtwo, and the R13743 
(custom version of the R12699), installed in the outer regions of \richtwo. The R13742 is a 1~inch device, with a 
matrix of $8\times8$ square pixels of 2.88\mm linear size. The R13743 is a 2~inch device, with a matrix of $8\times8$ 
square pixels of 6\mm linear size. The opto-electronics chain, shown in Fig.~\ref{fig:labels_rich}, is composed of 
Elementary Cells (ECs) encasing the MaPMTs mounted on a baseboard, to supply the high voltage (HV) and to collect the analogue signals, 
which are subsequently digitised by a custom-developed ASIC (application-specific integrated circuit), 
the CLARO~\cite{Baszczyk_2017}. The CLAROs are mounted on Front-End Boards (FEBs), which are connected through a 
back-board to the digital front-end, the Photon Detector Module Digital Board (PDMDB). 
The PDMDB is composed of a motherboard hosting plug-in modules for data transmission (Data Transmission Module, DTM) 
and for timing and control (Trigger and Control Module, TCM). 
Data are transmitted via optical links to back-end read-out boards (TELL40), which are common to the \lhcb 
read-out architecture. The TELL40 firmware combines a generic component shared across subdetectors with a detector-specific 
component. Four ECs, read out by one or two PDMDBs, form the Photon Detector Module (PDM) logical unit. 
Six PDMs form a column, as shown in Fig.~\ref{fig:labels_rich}. Each photon detector plane of \richone is 
composed of eleven columns while each plane of \richtwo is composed of twelve. A summary of the main parameters of the 
upgraded \rich detectors is provided in Table~\ref{tab:summaryTable}.

\begin{table}[tb]
    \centering
    \begin{tabular}{|c|c|c|}
    \hline
    Parameter & \richone & \richtwo \\
    \hline
    Radiator gas & \cfourften & \cffour \\
    Acceptance (bending plane) & $\pm(25$--$300)$ mrad & $\pm(15$--$120)$ mrad \\
    Acceptance (vertical) & $\pm250$ mrad & $\pm100$ mrad \\
    Position along $z$ & 990--2165~mm & 9500--11832~mm \\
    \hline
    MaPMT type & R13742 & R13742 / R13743\\
    Number of MaPMTs & 1888 & 768 / 384\\
    Pixel size & 2.88\mm & 2.88 / 6\mm \\
    Number of channels & 120832 & 73728 \\
    \hline
    \end{tabular}
    \caption{Main characteristics of the upgraded \lhcb \rich detectors. Outer \richone modules are 
    only partially equipped.}
    \label{tab:summaryTable}
\end{table}

\subsection{Quality assurance}

The Quality Assurance (QA) programme for the RICH upgrade~\cite{Giugliano:2866164} combined component-level validation, 
subsystem tests, and column commissioning to ensure reliable detector performance. The programme aimed to qualify all 
key elements of the photon detection system (including MaPMTs, ASICs, front-end electronics, digital boards, and ECs) 
before their integration into the detector columns. The QA activities were distributed across several collaborating 
institutes, allowing a highly parallelised production and validation programme. 

The relevant parameters, summarised below, together with the full set of information on the hardware components, 
have been stored in a custom \rich inventory, bookkeeping and connectivity database, 
built with the same software framework as the LHCb Experiment Control System (\ecs), the software that controls and 
monitors the whole experiment. The database stores tens of 
millions of parameters associated with approximately $2\times 10^5$ operational channels in the \rich detectors, in addition to spare components. It collects the results of the measurements performed in all the quality assurance phases, and has been updated with the calibration constants determined during operations. 

Two test facilities dedicated to the Photon-Detector Quality Assurance (PDQA) were assembled in Edinburgh and Padova to verify each unit against contractual requirements, reported in Table~\ref{tab:pdqa}, and collect calibration parameters. The requirements include limits on the dark count rate (DCR).

\begin{table}[tb]
    \centering
    \setlength{\tabcolsep}{5.5pt}
    \begin{tabular}{|c|c|c|c|c|c|}
    \hline
         Model & Average Gain & Uniformity & Total DCR & Pixel DCR & Peak-to-valley ratio \\
      \hline
      R13742 & $>10^6$ & $>25\%$ & $<$16~kHz & $<$1~kHz& $>1.3$ for 96\% of ch.\\ \hline
      R13743 & $>10^6$ & $>33\%$ & $<$70~kHz & $<$1~kHz& $>1.3$ for 96\% of ch.\\ \hline
    \end{tabular}
    \caption{Contractual requirements for the R13742 and R13743 MaPMTs at a reference voltage of 1000~V. 
    Minimum requirements are imposed on the average gain over 64 anodes; the uniformity is defined as the ratio of 
    the lowest to the highest pixel gain within a MaPMT; a maximum total level of DCR is 
    imposed as well as a maximum rate per pixel; 96\% of the 64 channels must show a well-separated single-photon peak, 
    quantified by the ratio of the peak height to the valley height (peak-to-valley ratio).}
    \label{tab:pdqa}
\end{table}

\begin{figure}[tb]
    \centering
    \includegraphics[width=0.26\linewidth]{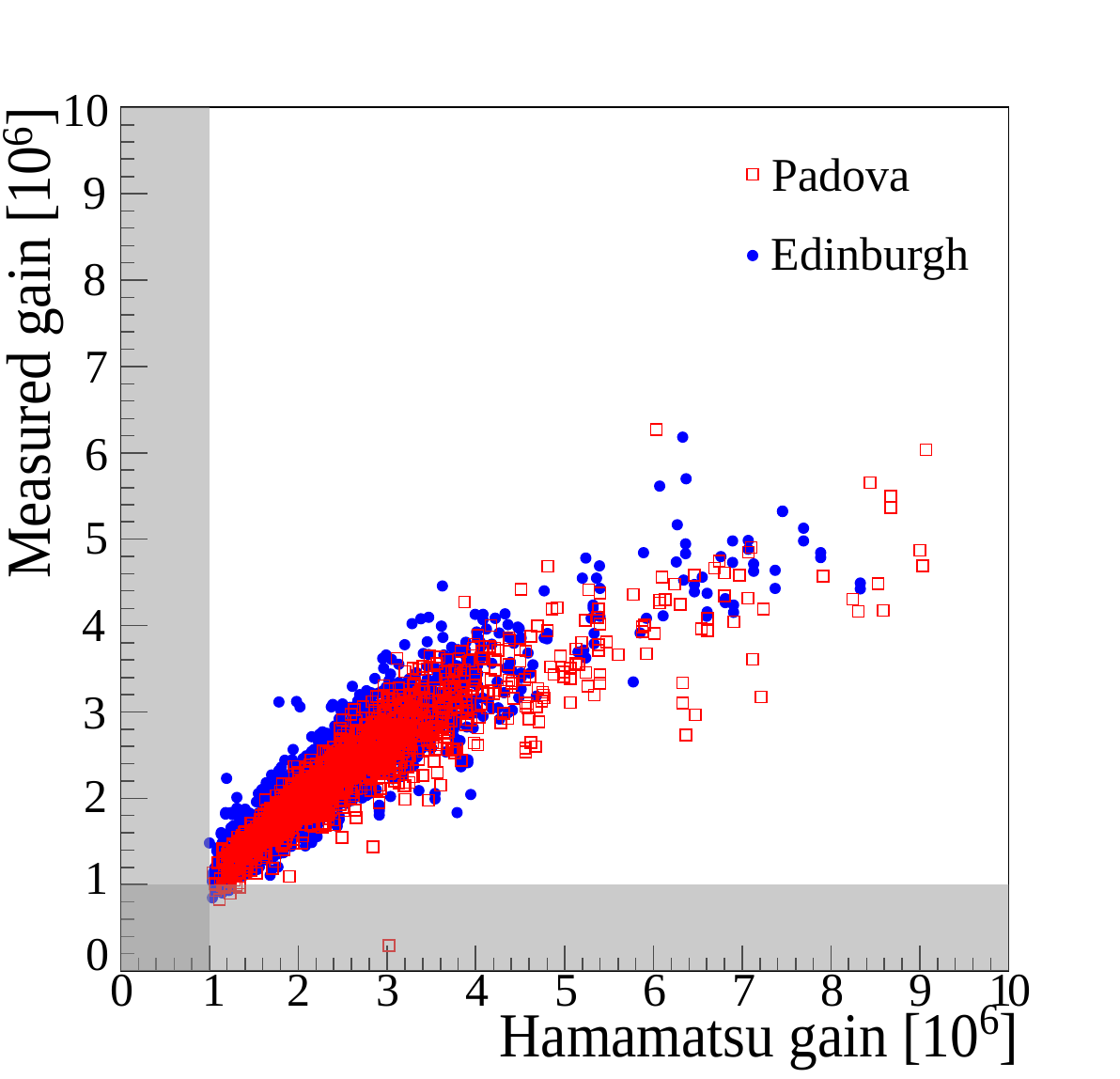}
    \includegraphics[width=0.36\linewidth]{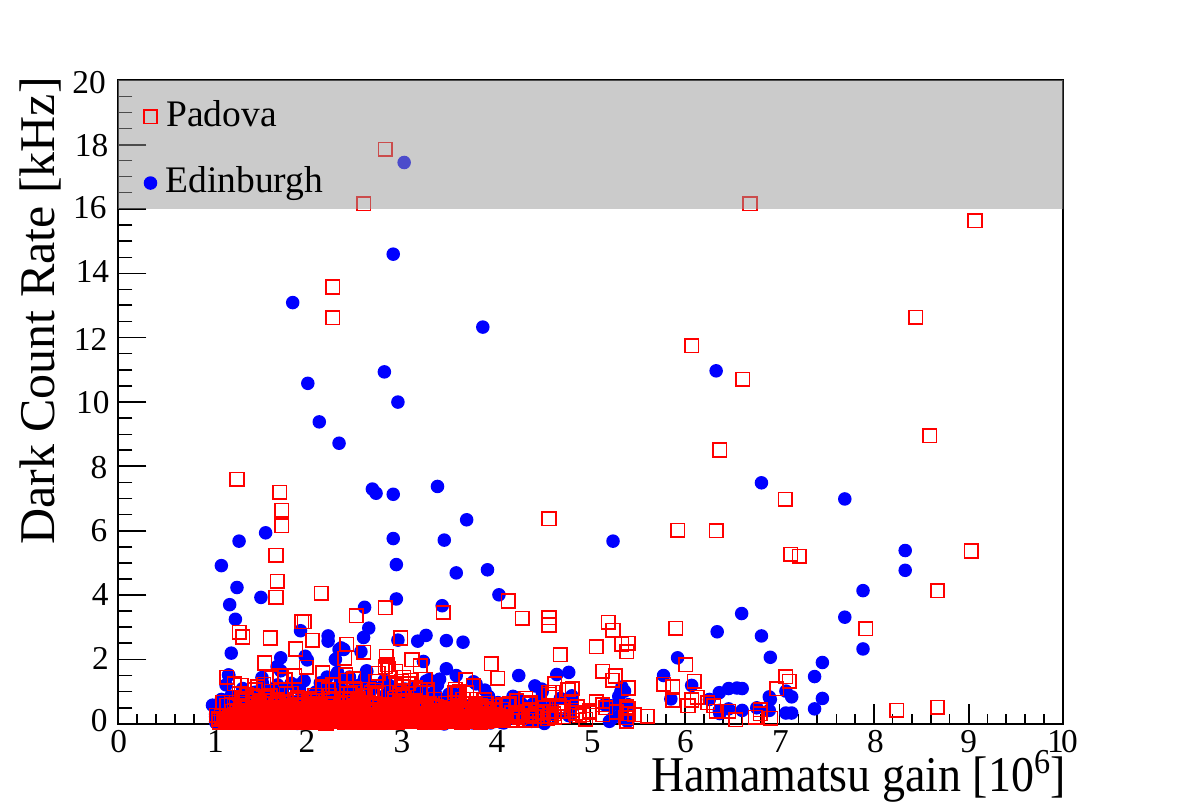}
    \includegraphics[width=0.36\linewidth]{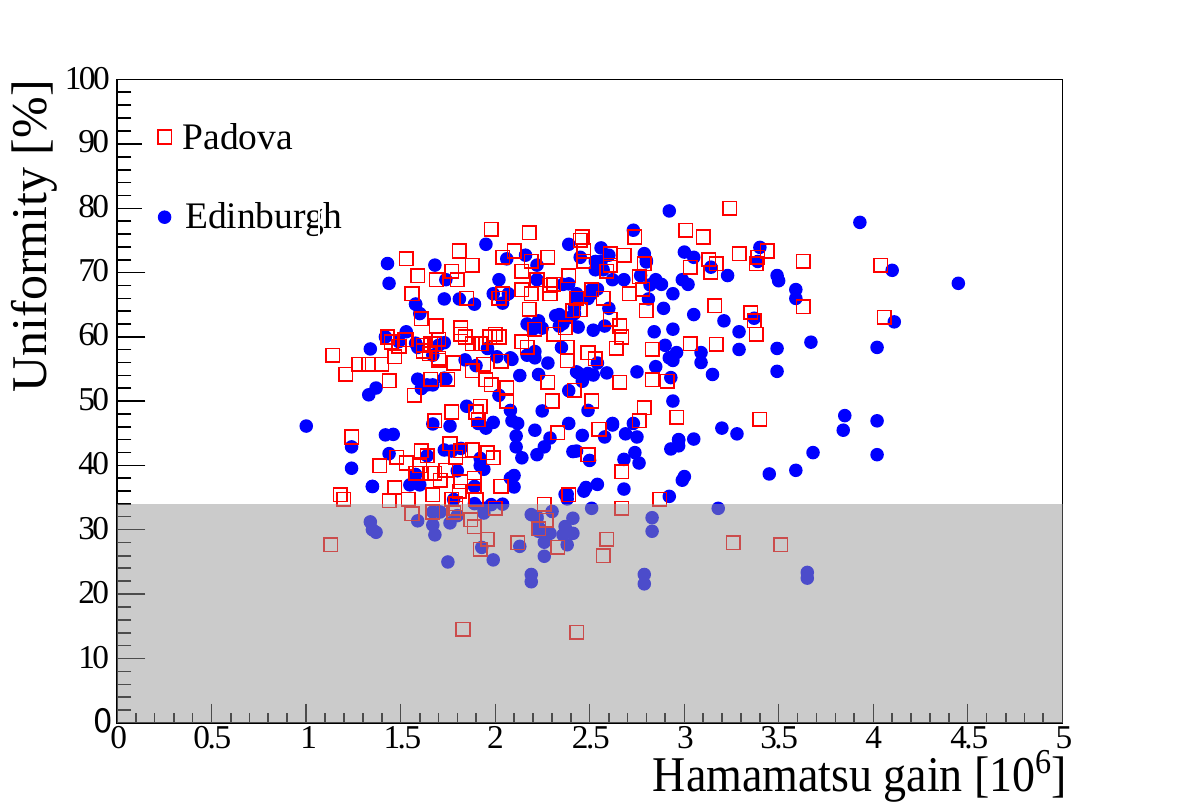}
    \caption{Overview of parameters measured for MaPMT production for the RICH Upgrade I programme. In each plot, 
    the red points represent the units tested in Padova while the blue points represent those tested in Edinburgh. 
    The shaded grey regions indicate values that do not comply with the contractual requirements and lead to rejection 
    of the unit. Left: average gain versus data-sheet gain for the R13742. Centre: total DCR versus gain for the R13742. 
    Right: uniformity versus gain for the R13743.}
    \label{fig:mapmts_qa}
\end{figure}

A total of 3100 R13742 units were procured, with an acceptance yield of 98\%, while 450 R13743 units were procured, 
with an acceptance yield of 92\%. Highlights of the PDQA results are shown in 
Fig.~\ref{fig:mapmts_qa} where the average gain of the R13742 is shown together with the main causes of rejection: 
the total DCR for the R13742 and the uniformity for the R13743.

The CLARO QA took place in Ferrara, where each ASIC was tested on an automated test station equipped with a pick-and-place machine. 
Acceptance required all channels and configuration bits to function correctly, with test-pulse injections used to 
verify the channel response and threshold settings. The final yield after QA was 95\%. The validated ASICs 
were mounted on FEBs, which were then connected to back-boards to perform a common QA process, in Ferrara, 
where the connectivity, functionality and threshold values were characterised. In parallel, the baseboards 
were tested in Genova, requiring correct functioning of all channels and connections.

\begin{figure}[tb]
    \centering
    \includegraphics[width=0.4\linewidth]{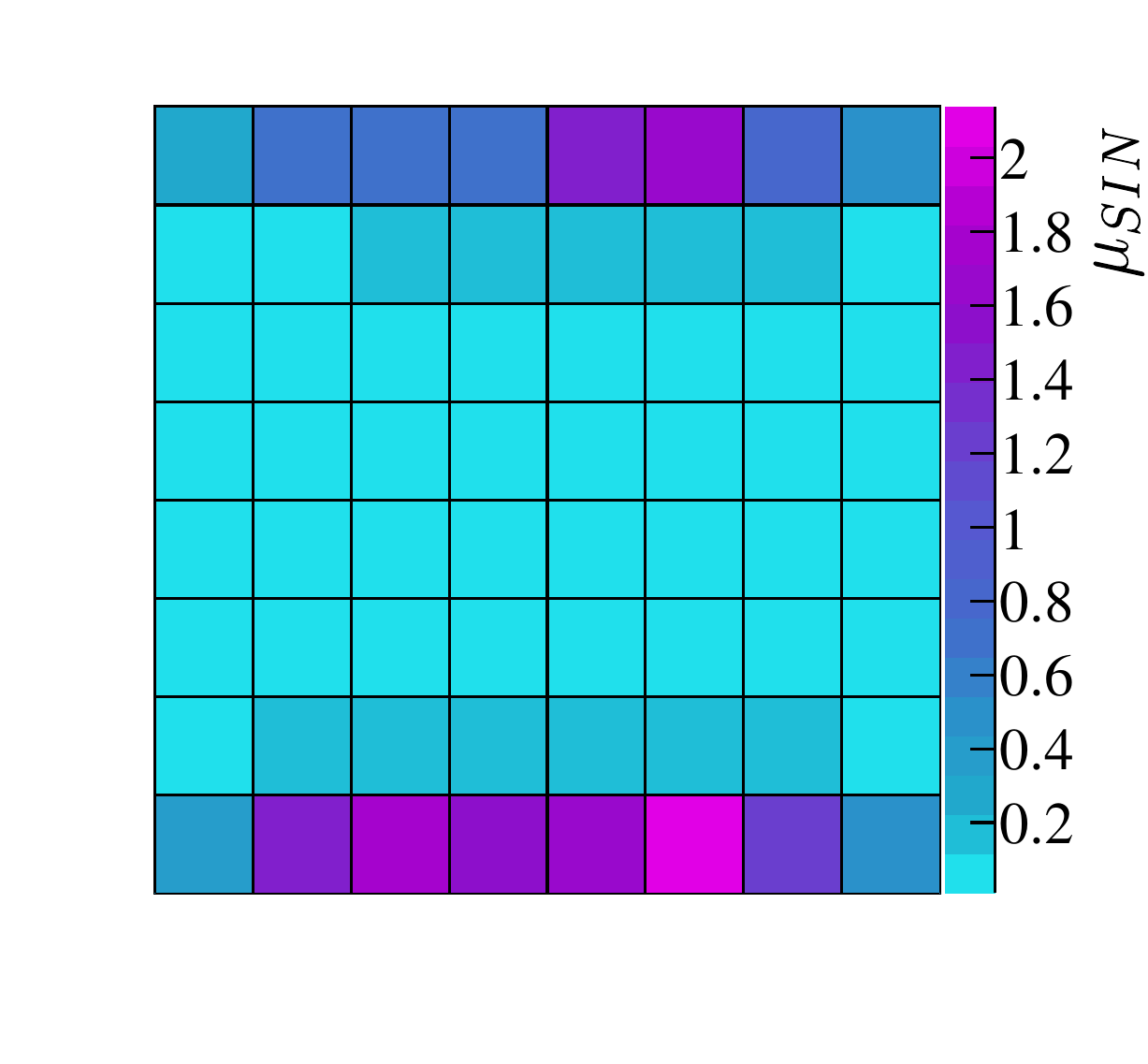}\hspace{0.3cm}
    \includegraphics[width=0.52\linewidth]{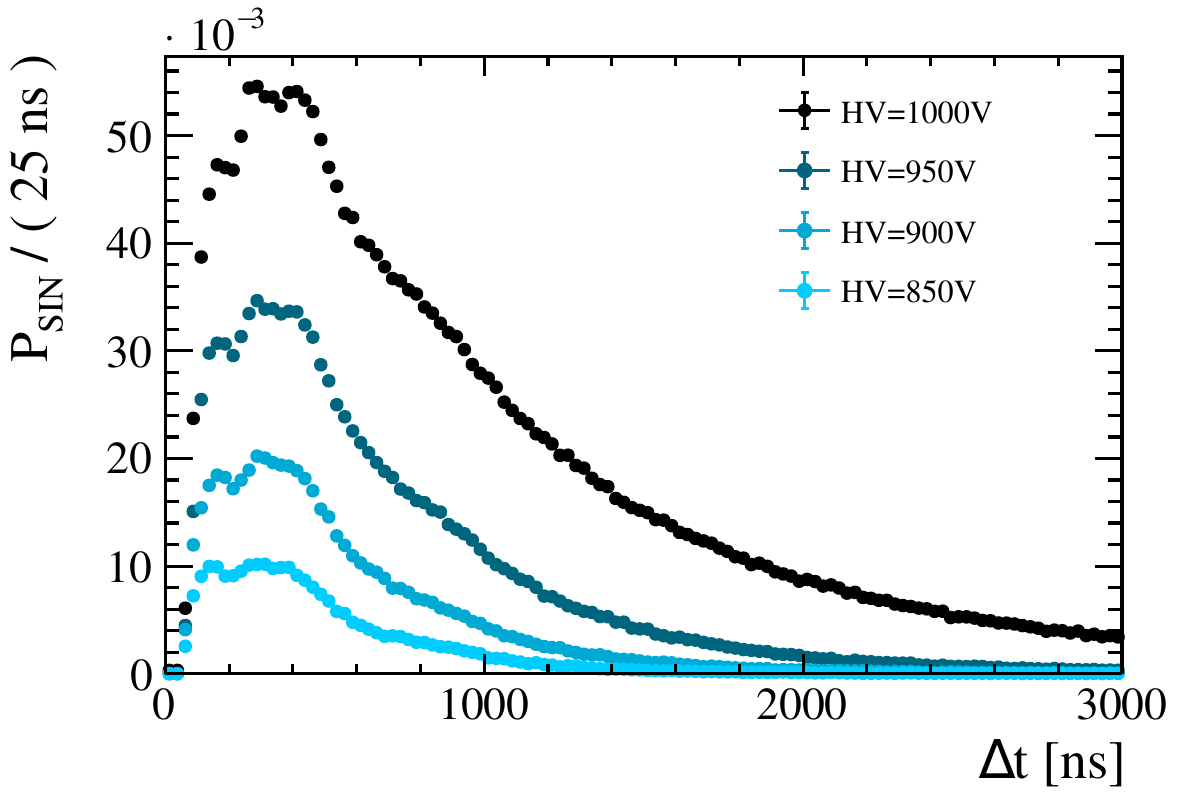}
    \caption{Characterisation of the SIN in the ECQA. Left: hit map depicting the average number of SIN events per primary photoelectron signal defined as the ratio of counts after the signal over the signal hits for each pixel. The typical pattern of SIN in the R13742 pixels is visible and consistent over the production. Right: SIN probability as a function of time and dependence on the HV for the most affected pixel, averaging the spectra of twenty units, where the probability is approximately given by $P_{SIN}\approx 1-e^{-\mu_{SIN}}$~\cite{LHCb:2021okg}.}
    \label{fig:sin_ecqa}
\end{figure}

All the components then converged in two Elementary-Cell Quality Assurance (ECQA) sites, Edinburgh and Ferrara, 
where the ECs were assembled and fully tested. In the case of the EC-R (R-type EC, housing four 1-inch R13742 MaPMTs; 
the EC-H houses one 2-inch R13743) the gain 
calibration from the PDQA was employed to group MaPMTs of similar gain in the same EC. The ECQA was designed to repeat 
some of the measurements done during the PDQA and FEB/back-board QA, such as the DCR and the test-pulse scans to calibrate 
the CLARO thresholds, and new measurements aimed to gather calibration values of the ECs. These included 
the determination of the optimal operating points, \eg the front-end thresholds for data-taking, and the characterisation 
of Signal-Induced-Noise (SIN)~\cite{LHCb:2021okg}. SIN was observed as an internal MaPMT background showing up to several microseconds after the single photoelectron response
signal and localised in specific pixels. The ECQA provided the large dataset used to characterise the SIN probability and to identify the underlying process. Figure~\ref{fig:sin_ecqa} shows 
an example of the typical output of this procedure. 

The plugins (DTMs and TCMs) were first qualified in Bucharest, then mounted on the PDMDBs and qualified again in 
Cambridge and Oxford.

\subsection{Commissioning and installation}
\label{sec:commissioning}

The commissioning of RICH photodetector columns was performed at \cern through a structured validation and calibration 
procedure designed to verify the correct assembly, functionality and performance of the photon detection system before 
installation in the detector. Each column was first assembled mechanically and cabled for low-voltage (LV), HV, and optical 
connections. After assembly, each column was installed in a dedicated test setup equipped with cooling (Novec 649 \ie the 
same coolant employed by the \rich detectors on the experiment) and pulsed laser providing uniform illumination, 
allowing controlled operation and monitoring of the front-end electronics and photodetectors.

The commissioning sequence began with a series of validation checks to ensure proper operation of the power distribution, optical links, and front-end electronics. 
The integrity of control and data links was verified through the slow-control system (which configures and monitors 
the detector hardware). Optical link quality was monitored via the Received Signal Strength Indicator (RSSI) and 
forward-error-correction (FEC) counters, while the approximately 100 temperature sensors distributed across 
the column were checked to validate their functioning and to ensure stable thermal conditions.

Following these preliminary checks, functional tests were performed to verify the correct configuration of 
the front-end electronics and the integrity of the EC assemblies. To cope with the per pixel gain variation, 
each CLARO channel has an individual threshold, configured through a 6-bit register, resulting in 64 threshold steps. 
Moreover, the amplifier gain can be tuned channel by channel through an attenuation setting, configured through a 2-bit 
register, 
resulting in 4 different values of gain. Finally the offset of the pedestal (the baseline output of a channel in the absence 
of signal) can be set to one of two coarse values. 
The CLARO ASICs were configured with specific threshold, attenuation, and offset settings, and short runs were taken 
to validate the response of all channels, to verify the channel connectivity and to perform automated timing alignment 
of the data links. Finally, operations with HV applied were used to confirm that all channels were able to detect signals 
from the MaPMTs.

\begin{figure}[tb]
    \centering
    \includegraphics[width=0.47\linewidth]{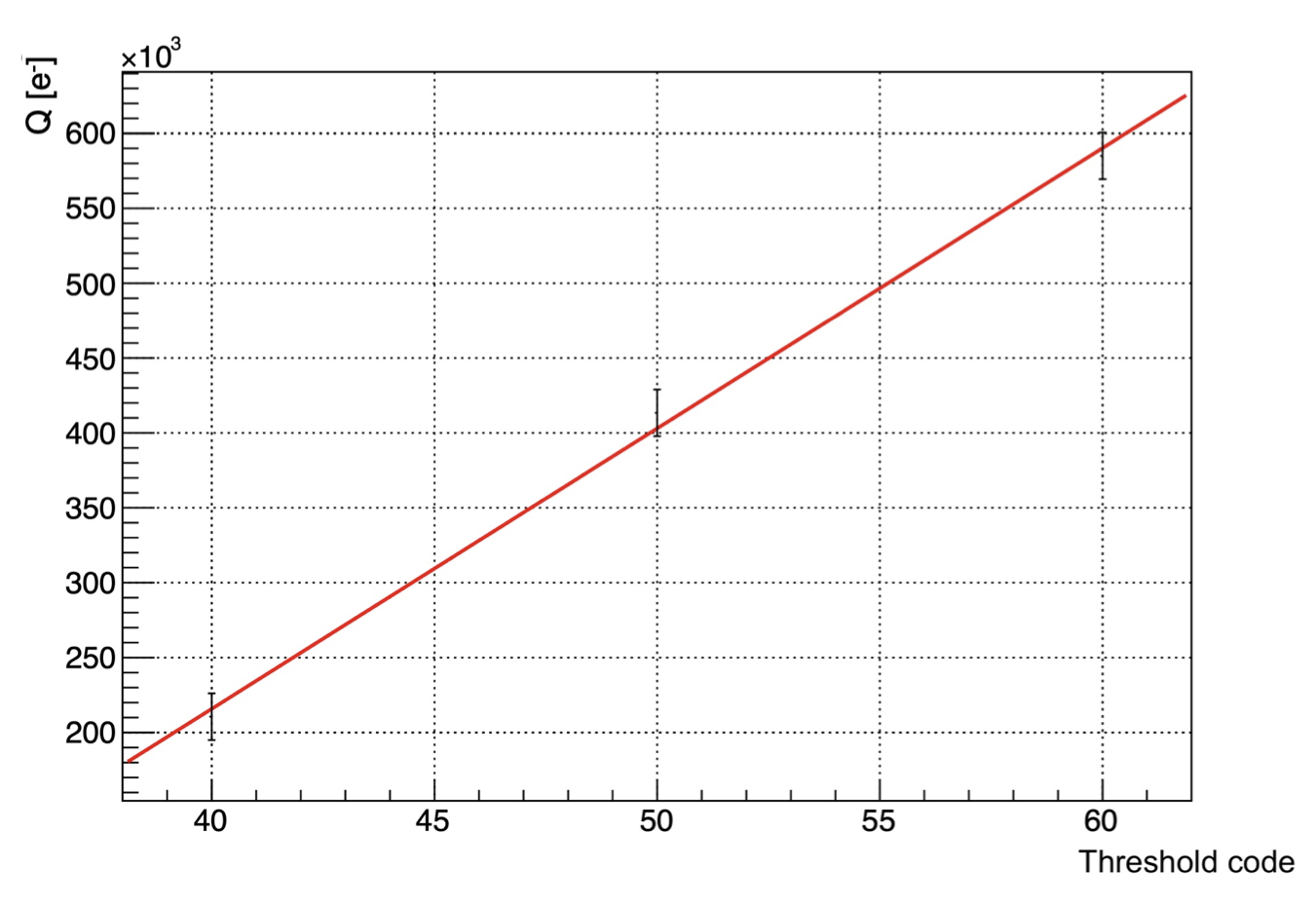}
    \includegraphics[width=0.44\linewidth]{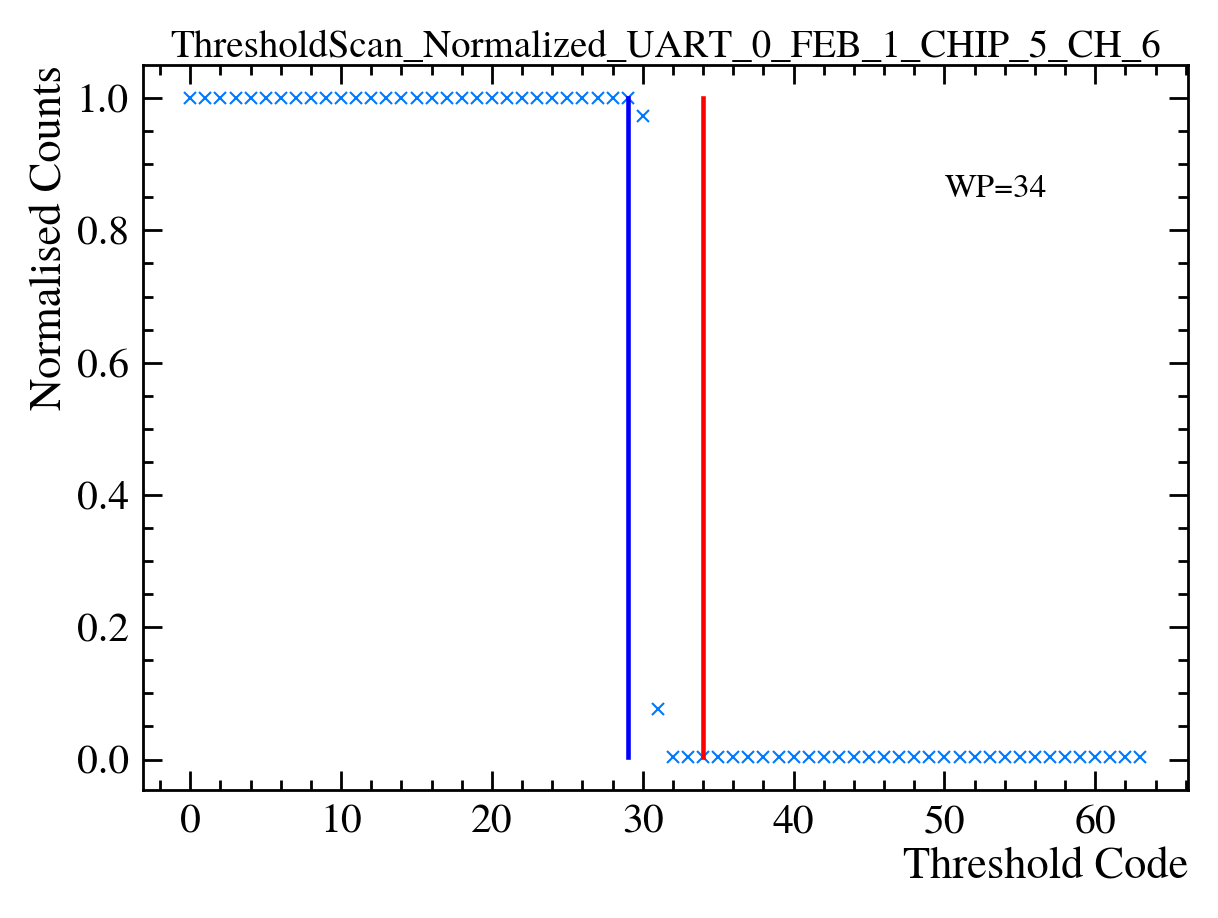}
    \caption{Left: calibration of the values of CLARO threshold via charge injection, for a given combination of 
    pedestal offset and attenuation. Right: threshold scan to identify the pedestal position (blue line) and 
    corresponding working point (red line). The CLARO threshold is configured through a 6-bit register resulting in threshold codes from 0 to 63.}
    \label{fig:thresholds}
\end{figure}

A series of fully automated calibration measurements was performed to characterise the electronic response 
of the read-out chain. Test-pulse scans, in which a known charge is injected at the input, were used to determine, 
for all attenuation and offset settings, the pedestal position in units of CLARO threshold code and the threshold step 
size in units of charge. Threshold scans were subsequently performed to determine the optimal operating point for each 
channel, defined relative to the pedestal position to suppress noise while maintaining detection efficiencies for 
single-photon signals well above 95\%, as described in Sec.~\ref{sec:thScans}. Examples of the typical 
calibration outputs are shown in Fig.~\ref{fig:thresholds}. 

\begin{figure}[tb]
  \begin{center}
    \includegraphics[width=0.45\columnwidth]{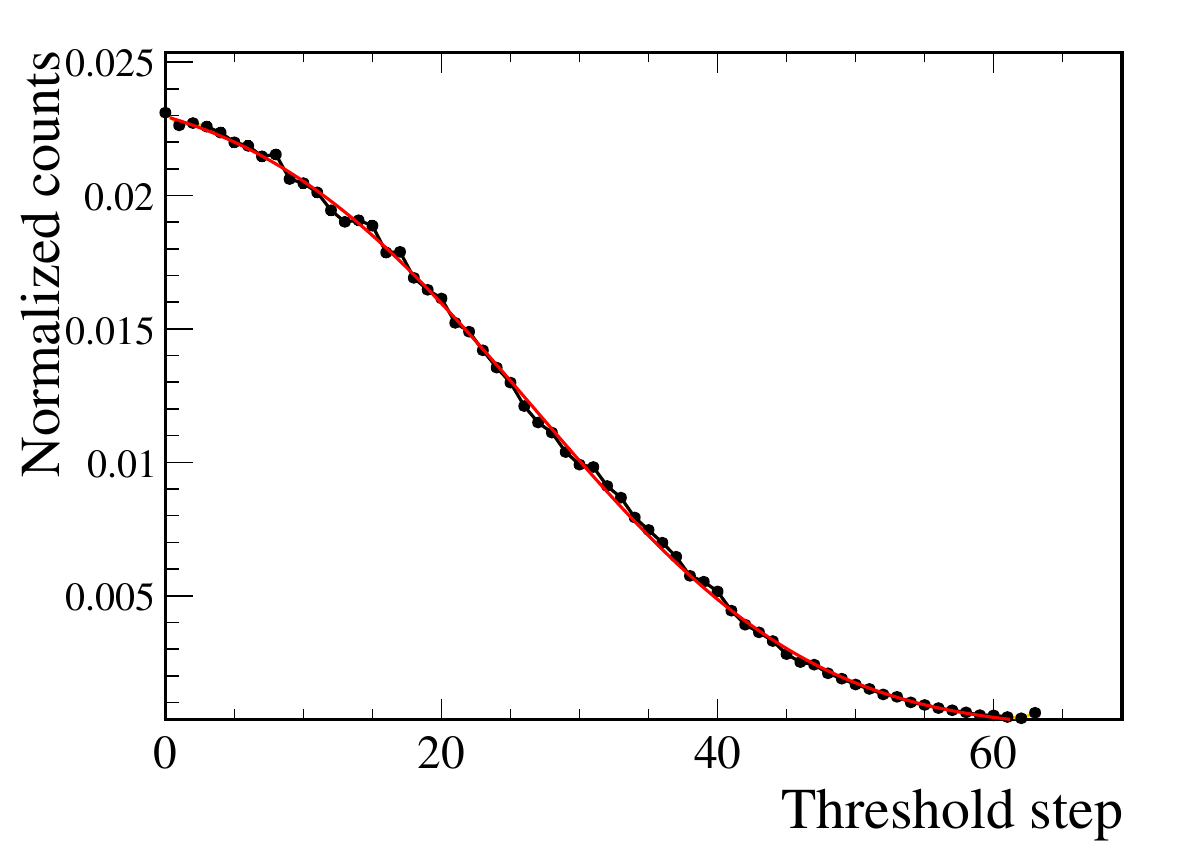}\put(-50,115){(a)}
    \includegraphics[width=0.44\columnwidth]{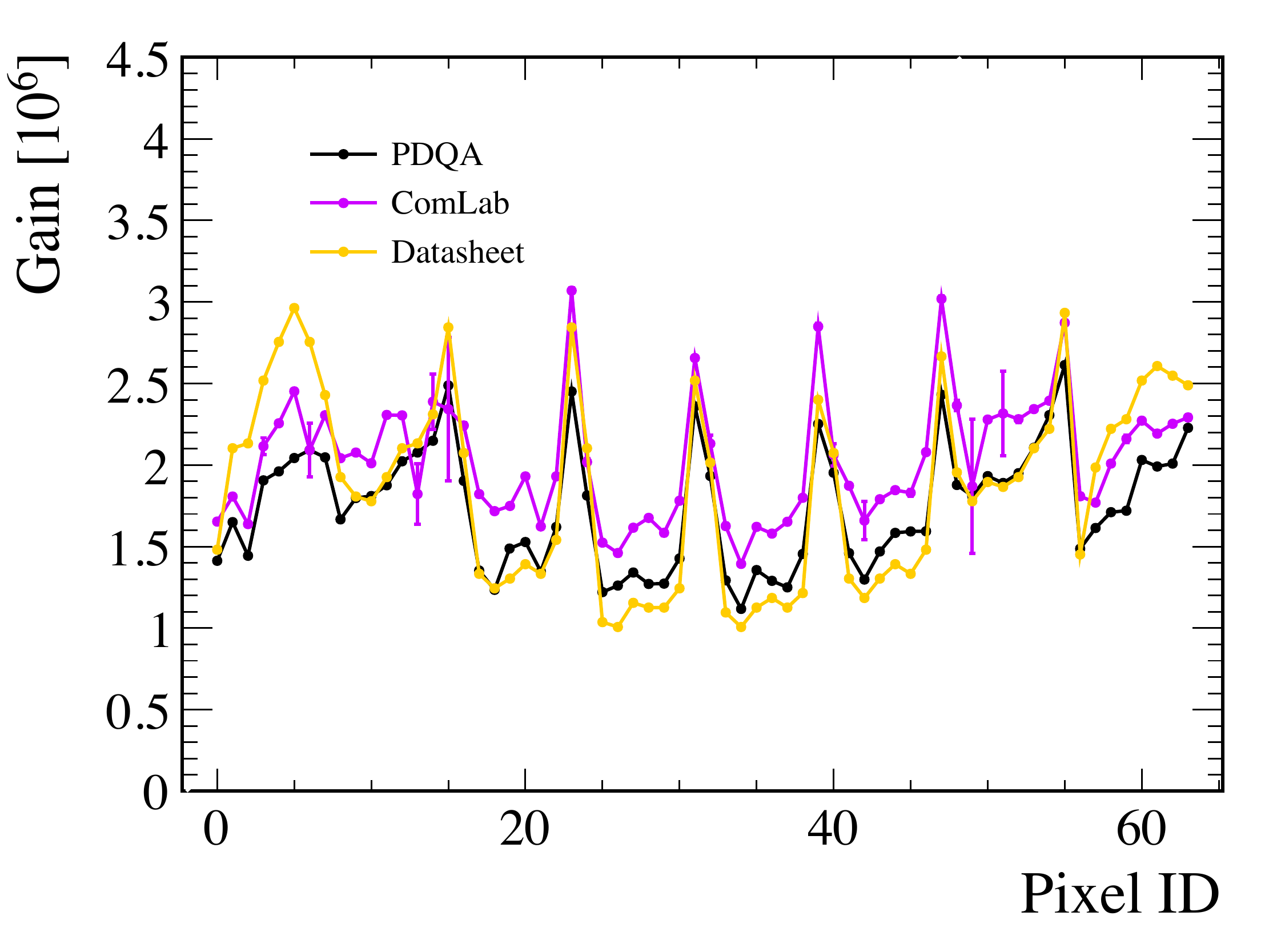}\put(-50,115){(b)}
    \vspace*{-0.5cm}
  \end{center}
  \caption{(a) Integral pulse height spectra for one \richone channel with a bias voltage of 1000~V, CLARO attenuation setting 2 (corresponding to a CLARO channel gain of four) and with no offset. The inflection point is identified by 
  the fit procedure as $33.7\pm0.1$ threshold steps.  (b) Measured gain for the 64 channels of one \richtwo MaPMT comparing the results from the Hamamatsu data-sheet, PDQA results and from the column commissioning procedure (ComLab).}
  \label{fig:spectrum_gain_vs_anode}
\end{figure}

Additional tests were carried out to assess the performance of the photon detectors. The HV system was operated at 
1100~V for eight hours to stabilise the photocathode of the MaPMTs. DCR measurements were then performed to verify that 
each pixel and each MaPMT still satisfied the acceptance criteria of Table~\ref{tab:pdqa}, in some cases several years 
after the initial procurement and validation. The gain of each pixel was determined from threshold scans performed at 
several HV settings, allowing the extraction of the single-photon gain and its dependence on the operating voltage. The 
output of the threshold scan is an ``S-curve'', corresponding to the integrated single-photon spectrum. The distributions 
are fitted with a complementary error function, whose characteristic inflection point corresponds to the single-photon peak 
position, from which the pixel gain is extracted in units of CLARO-threshold code. An example for a single channel is shown 
in Fig.~\ref{fig:spectrum_gain_vs_anode}. The same figure also shows the gain as a function of the pixel number within 
one MaPMT. The values reported in the Hamamatsu data-sheet, the values determined during the PDQA and those extracted 
from threshold scans performed during the columns commissioning, prior to the installation in the \lhcb cavern, 
are compared. A consistent gain pattern is observed across all datasets, despite the measurements being performed 
with different illumination conditions, different front-end electronics and with gradually increasing levels of integration 
with the final read-out chain. 

Finally, measurements of SIN were conducted to characterise correlated noise effects associated with photon detection. 
Data were acquired in four time windows relative to the laser signal in order to isolate delayed noise components and 
study their timing distributions. 

\begin{figure}[tb]
  \begin{center}
    \includegraphics[width=0.45\columnwidth]{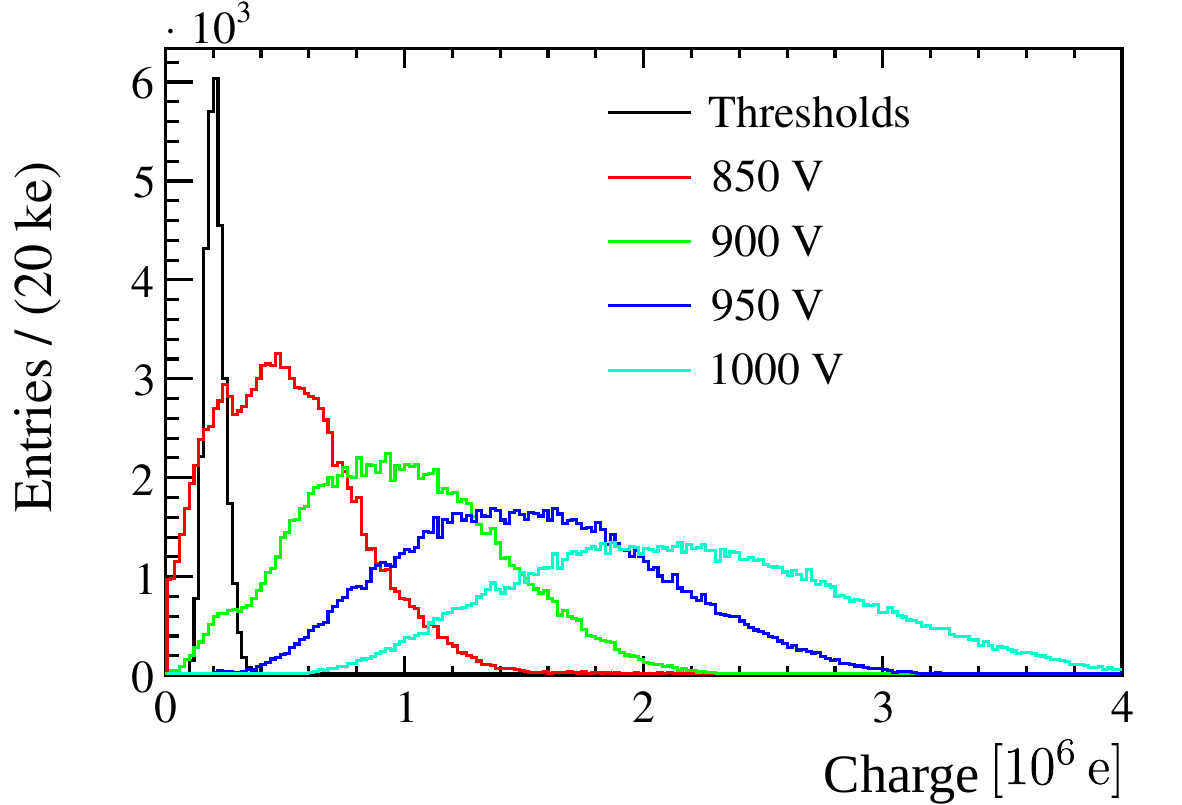}\put(-150,115){RICH1}
    \includegraphics[width=0.45\columnwidth]{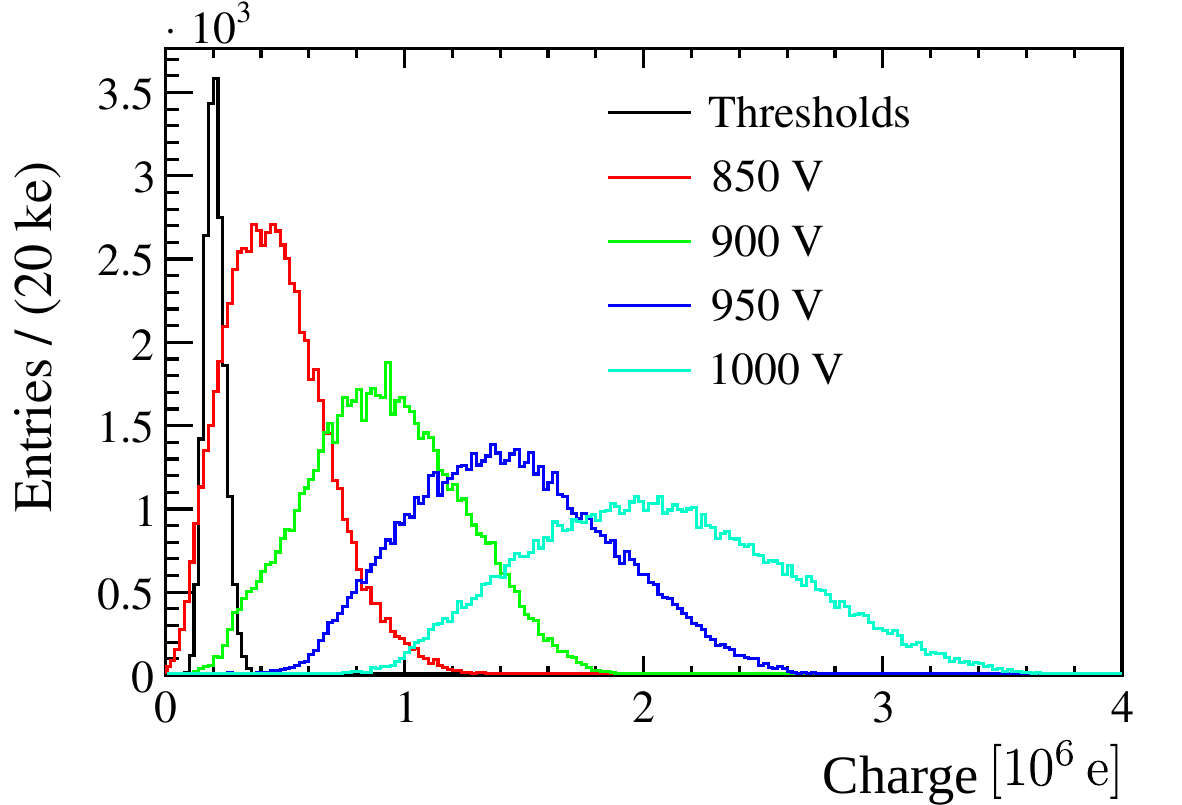}\put(-150,115){RICH2}
    \vspace*{-0.5cm}
  \end{center}
  \caption{Distributions of the threshold and gain values measured for all channels instrumenting the \rich detectors. The gain distributions are shown for bias voltages of 850, 900, 950 and 1000~V. The threshold distribution is scaled by a factor of $1/4$ so that it can be overlaid on the gain distributions.}
  \label{fig:gainsAndThresholds}
\end{figure}

All data collected during the commissioning procedure were automatically processed and summarised in diagnostic plots, 
including hit maps, threshold distributions, gain maps, DCR distributions, and SIN patterns. These results provided a 
comprehensive verification of the photodetector column performance and are stored in the \rich database. A summary of the 
characterisation of all installed channels is given in Fig.~\ref{fig:gainsAndThresholds}.

\begin{figure}
    \centering
    \includegraphics[width=0.9\linewidth]{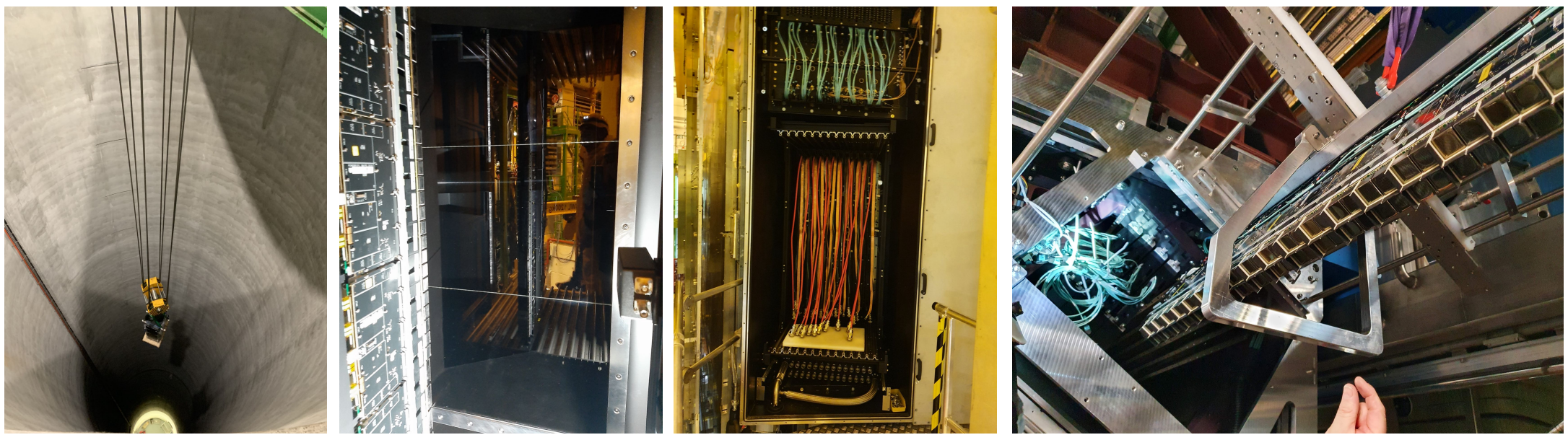}
    \caption{Installation of the RICH columns. Left: cabinet containing \richtwo columns being lowered into the \lhcb cavern. Middle-left: column insertion in one of the \richtwo sides and view of the quartz window separating the radiator gas from the photon detector enclosure. Middle-right: photon detector plane installed in \richtwo prior to the completion of cabling. Right: insertion of a column into the \richone upper box.}
    \label{fig:installation}
\end{figure}

\begin{figure}[tb]
  \begin{center}
    \includegraphics[width=0.42\columnwidth]{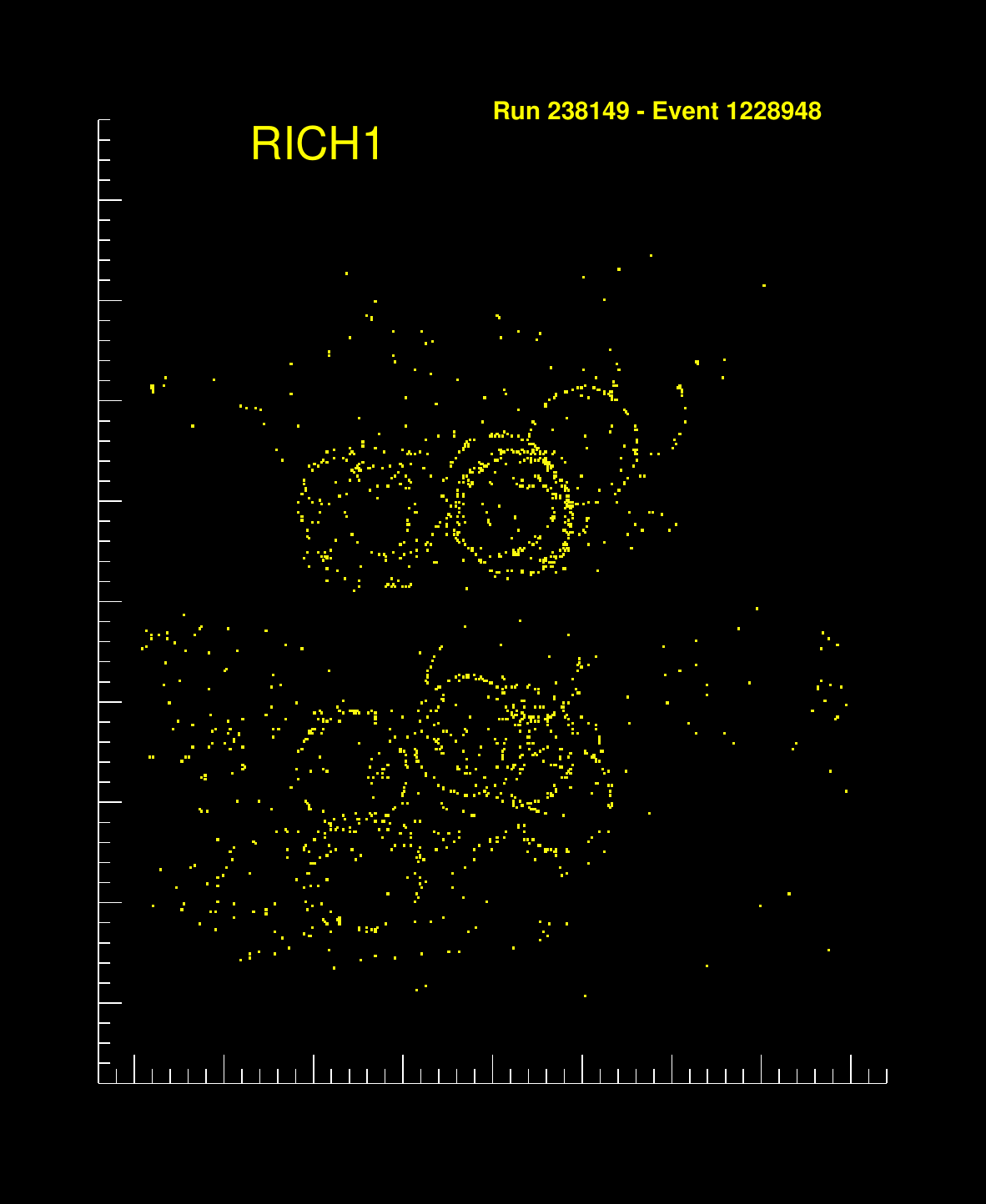}
    \includegraphics[width=0.5\columnwidth]{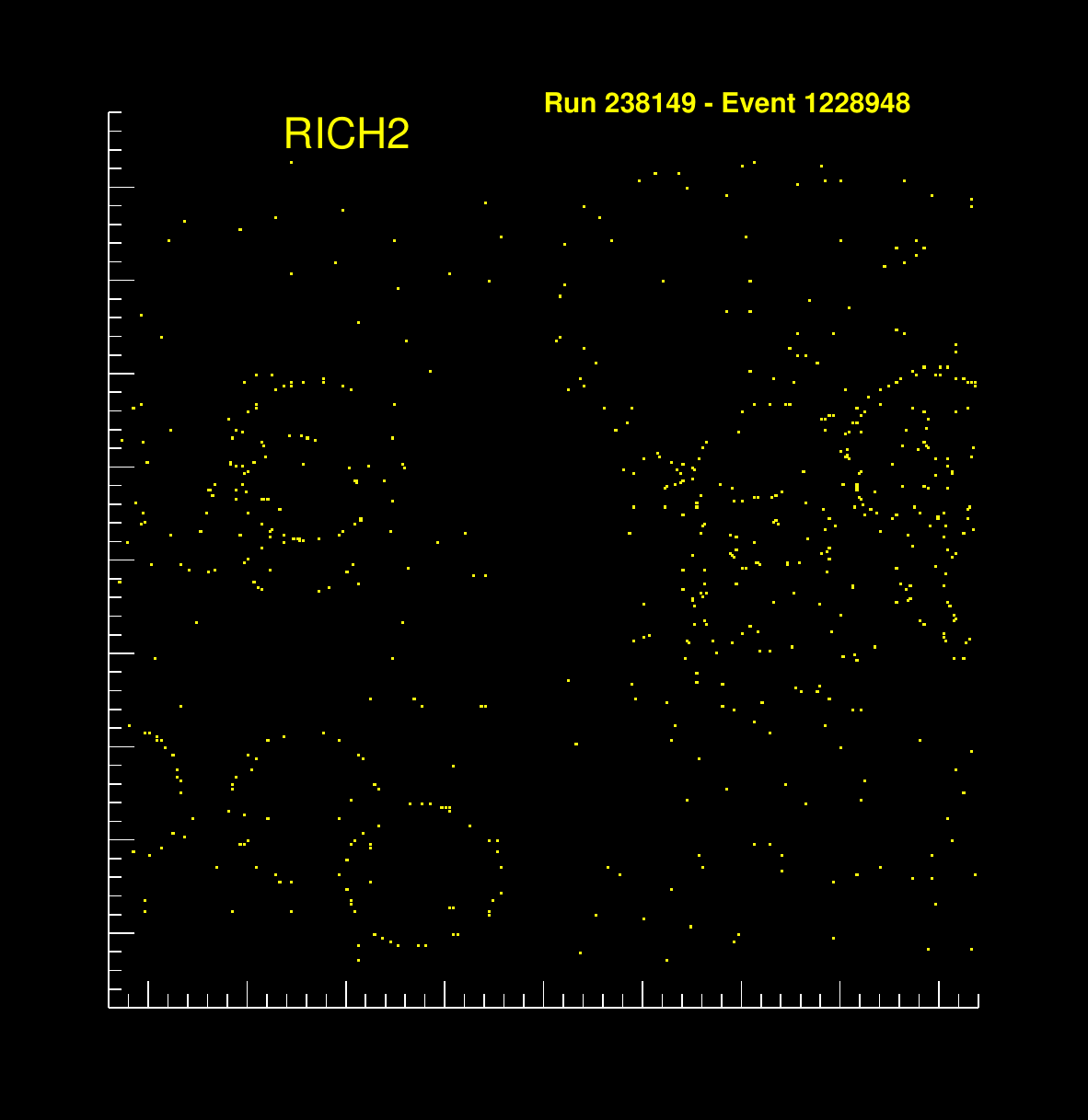}
    \vspace*{-0.5cm}
  \end{center}
  \caption{Single event display of hits recorded in early 2022 data.}
  \label{fig:rings}
\end{figure}

The installation of the \richtwo detector was completed in Spring 2021 whereas \richone was deployed by the beginning of 
2022. Photographs from the installation procedure are shown in Fig.~\ref{fig:installation}. Only five out of the approximately
$2\times10^5$ channels required their threshold to be raised by approximately
$200~\text{ke}^-$, demonstrating the quality of the calibration procedures and the on-experiment noise suppression. 
The installed \rich detectors were synchronised with the \lhc clock using the procedure developed during column 
commissioning and subsequently refined for beam operations with the complete system. The matching of \rich data 
with the \lhc bunch crossing identifiers (BXID) was achieved by adjusting the delays between the \lhcb 
control boards (SOL40)~\cite{LHCB-TDR-016} and the front-end electronics using a filling scheme (the pattern 
of filled and empty bunch slots in the LHC beams) consisting of a few 
isolated colliding bunches and recording randomly triggered events (no selection on event content) to locate the 
bunch crossings with signal. Each SOL40 controls up to 
48 digital boards.\footnote{A total of 448 digital boards are installed in the \rich detectors.} An additional 
coarse (25\ns) time alignment was performed link by link, utilising the adjustable delays on the
TELL40 read-out boards. Time-aligned events on isolated colliding bunches were used to verify that the
activity was detected in the same BXID by all links.\footnote{About 2500 data links are used to transmit 
data from the \rich detectors to the event-builder farm, each link grouping approximately 85 channels.}
An event display showing the first Cherenkov rings observed in \richone and \richtwo after this coarse time alignment
is shown in Fig.~\ref{fig:rings}.

The QA, assembly, commissioning and installation programme resulted in the successful deployment of 3040 photon sensors and 196608 read-out channels, with an operational fraction exceeding 99.7\% throughout Run~3. The detector was fully integrated into the LHCb read-out and control infrastructure and ready to begin operating with beam in 2022.

\section{Detector operations and online monitoring}
\label{sec:DetectorOperations}

Operations of the \rich detectors are driven by the \ecs. The upgrade of the \rich system was accompanied by a substantial evolution of the \ecs. As in Run~1 and~2, the operations are fully automated and integrated into the \lhcb online infrastructure, providing a homogeneous interface between operators and the experimental equipment. 

The safe operation of the detector is ensured through automated actions based on the monitoring of environmental parameters, such as the temperature and pressure of the cooling circuits, which must remain within predefined ranges for the detectors to stay in operation. Additional sensors connected to hardware interlocks provide redundancy. The interlocks act in case of anomalous values or major network disruptions. 

The LV remains continuously powered during data-taking periods, whereas the state of the HV supplying the MaPMTs depends on the status of the \lhc. The HV is automatically turned off during beam injection at Point 8 of the \lhc ring, where \lhcb is located, and restored afterwards to protect the MaPMTs from potential damage caused by particle showers. The higher illumination rate in \richone compared to \richtwo results in larger MaPMT anode currents. A separate HV channel is therefore used in \richone to bias the last dynode (one of the electron-multiplying electrodes of the photomultiplier) independently and preserve gain linearity at these higher rates. This channel also enables the measurement of the anode current, which provides an estimate of the instantaneous luminosity~\cite{LHCb:2025uci}.

\begin{figure}[tb]
  \begin{center}
    \includegraphics[width=0.45\columnwidth]{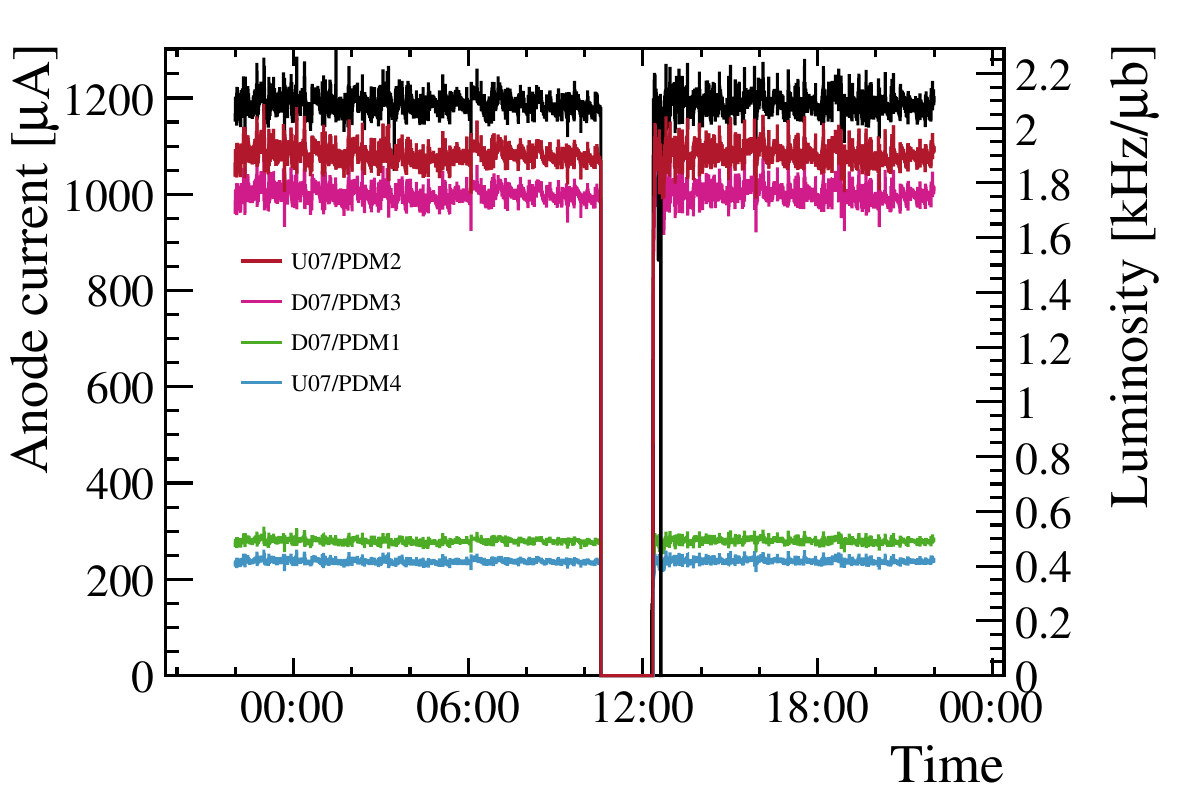}\put(-80,80){RICH1}\hfill
    \includegraphics[width=0.45\columnwidth]{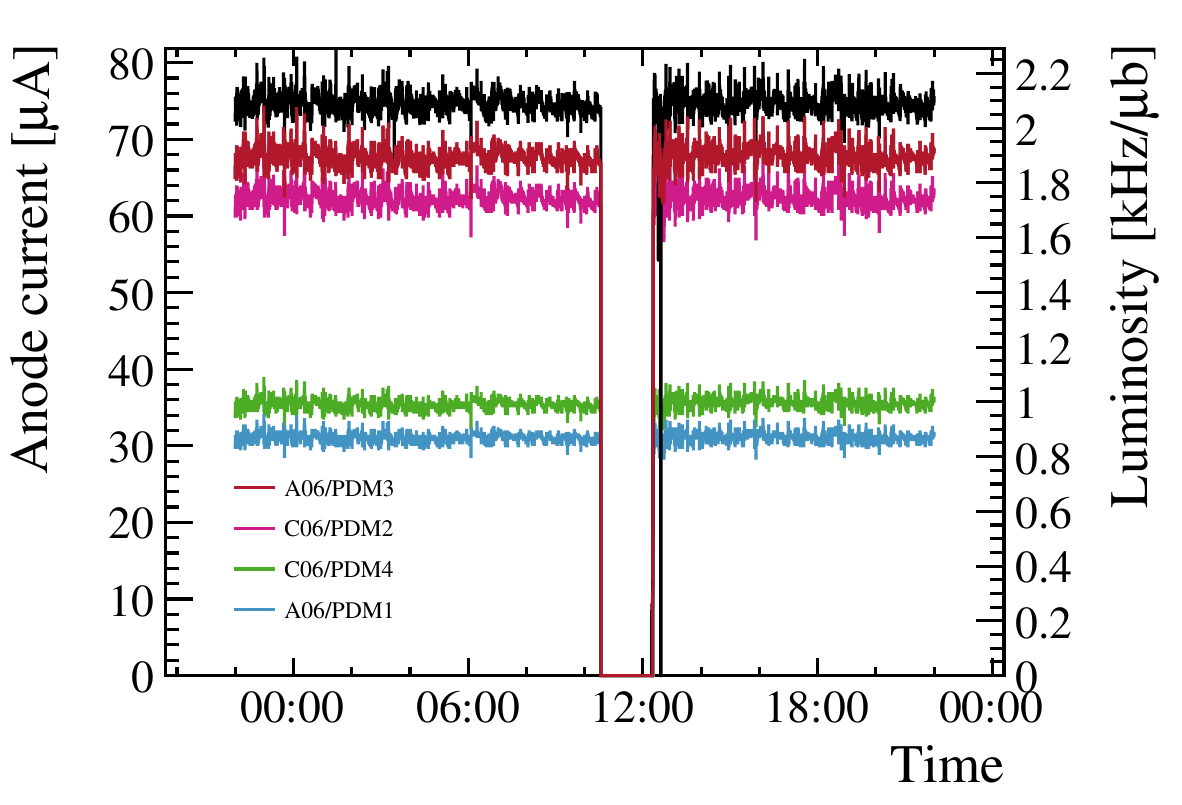}\put(-80,80){RICH2}
    \vspace*{-0.5cm}
  \end{center}
  \caption{Anode currents as a function of time for PDMs (4 ECs share the same HV supply) representative of different occupancy values in a \richone central column of the photon detector plane, number 7, in the Up and Down arrays (U07 and D07) and in a \richtwo central column, number 6, on either side of the beam pipe (A06 and C06). The instantaneous luminosity trend (top black line in both plots with corresponding y-axis on the right-hand side) is superimposed.}
  \label{fig:anodeCurrents}
\end{figure}

MaPMT anode currents are continuously monitored, providing values that are independent of the data-taking status and are used to check that anode currents are below the maximum ratings of $100~\mu\mathrm{A}$/MaPMT and, in the long-term, to evaluate possible degradation of the photon detection efficiency for every PDM. Examples of anode current trends are shown in Fig.~\ref{fig:anodeCurrents}.

 The configuration parameters such as HV settings, signal thresholds and timing constants are stored in a Configuration Database used to relay the settings to the hardware by means of \ecs actions. 

The \ecs continuously monitors quantities such as on-detector temperatures, the quality of the data and control links through RSSI values and FEC counters, and counters associated with Single Event Effects (SEE) induced by radiation in the electronics, providing a comprehensive overview of the detector status. In addition, automated actions are defined to recover from occasional misconfigurations and SEE, with no detector downtime and negligible impact on either data quality or hadron-identification performance. The continuous matching of \rich data to the correct BXIDs is ensured by dedicated low-level streams implemented in the TELL40 firmware.

The temperature and pressure of the gas radiators, continuously monitored by the \rich \ecs, are also used by the reconstruction software to apply first-order corrections to the refractive index $n$, required for the Cherenkov angle determination. For each run (a continuous period of data taking), the \ecs propagates these values to the new \lhcb Conditions Database for use by the PID algorithms. Other effects, related to conditions such as the purity of the fluorocarbon gases, are incorporated by applying correction factors determined using dedicated monitoring streams as described in Sec.~\ref{sec:performance}. 

Quantities that give a more detailed view of the detector status, such as hit maps and occupancy distributions, require the complete processing chain. Nanosecond-level time alignment of the front-end electronics improves the signal-to-background ratio by selecting hits within a time window centred on the expected arrival time of Cherenkov photons. Other tunings, such as HV adjustments to equalise the gain of MaPMTs, also affect the occupancy distributions and are described in Sec.~\ref{sec:Calibration}. 

The nanosecond-level time alignment can be employed to suppress background hits due to secondary particles travelling directly to the photon detector planes, scintillation photons produced in the radiator volumes and internal instrumental noise. Owing to the focusing optics, Cherenkov photons from above-threshold charged particles originating at all primary vertices (proton--proton interaction points) in a given bunch crossing reach the photon detection chain within a time span of approximately 1\ns, including the effects of chromatic dispersion and optical aberrations.

In addition to the coarse time alignment described in Sec.~\ref{sec:commissioning}, the nanosecond-level time alignment is essential to suppress background hits while preserving the full Cherenkov-photon yield, thereby maximising the purity of the photon candidates used for particle identification. Timing scans were performed employing an \lhc filling scheme with isolated colliding bunches at the beginning of each \lhc intensity ramp-up phase. The presence of the 160\mhz and 40\mhz clock lines in the digital boards makes it possible to shift the time acceptance window for the signal rising edge in steps of 3.125\ns. Read-out delays are configured in the Kintex-7 FPGAs on the PDMDBs to align the channels with the mean arrival time of Cherenkov photons on the photon detector planes. Each FPGA serves two optical data links, so a common delay is applied to each pair, corresponding to approximately 170 channels. Gating windows of 6.25\ns, 9.375\ns and 12.5\ns can be chosen to optimise background rejection while retaining the Cherenkov-photon signal. 

\begin{figure}[tb]
  \begin{center}
    \includegraphics[width=0.45\columnwidth]{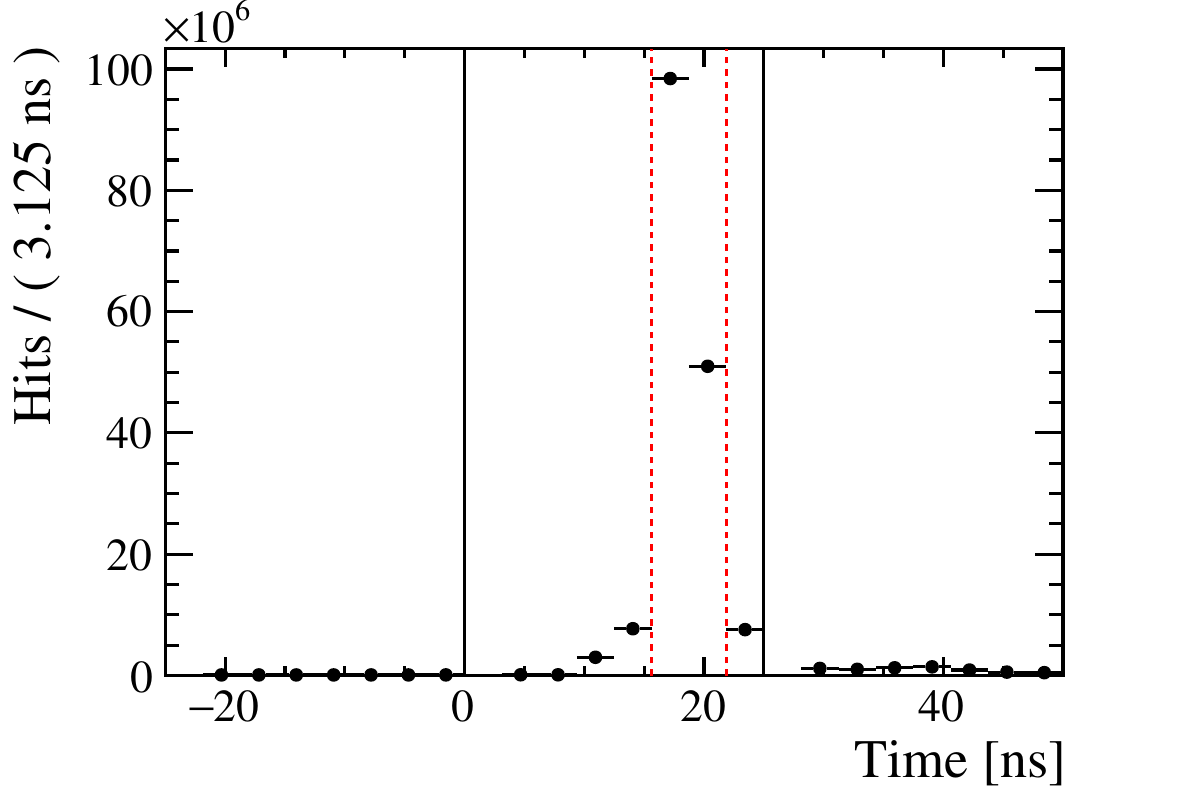}\put(-170,110){RICH1}
    \includegraphics[width=0.45\columnwidth]{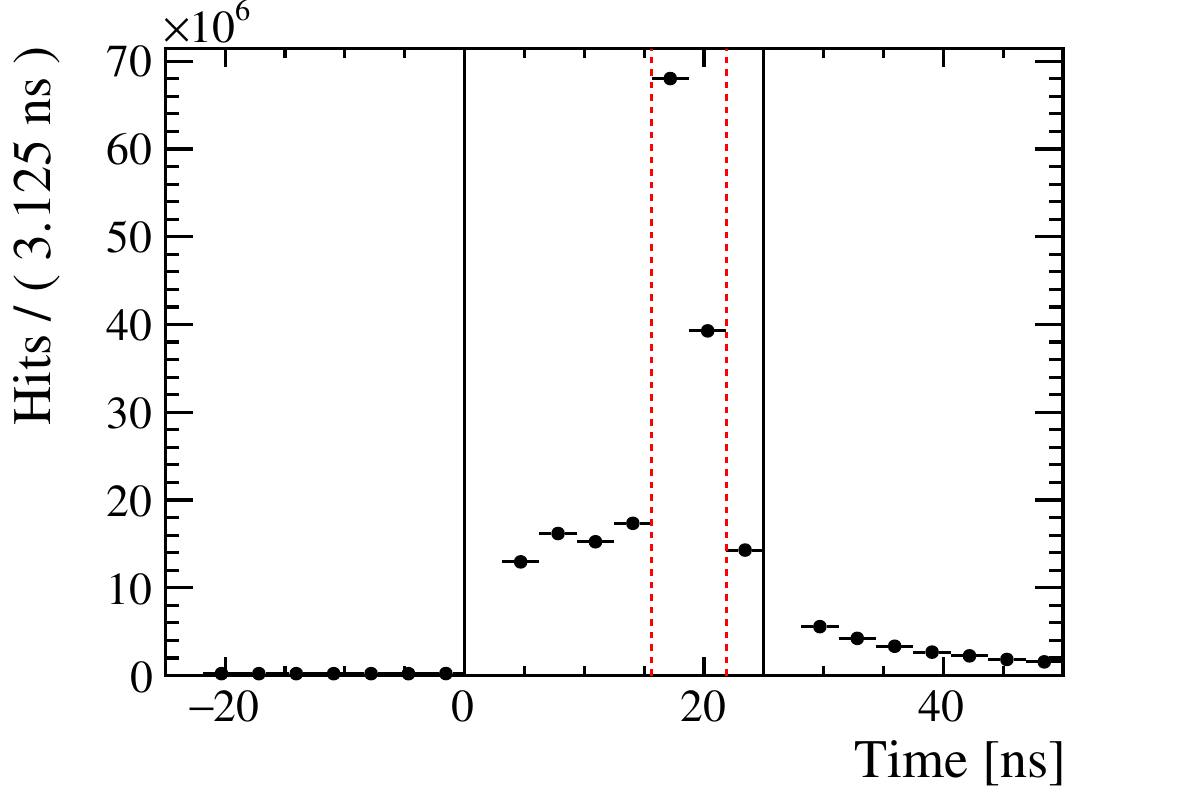}\put(-170,110){RICH2}
    \vspace*{-0.5cm}
  \end{center}
  \caption{Number of hits recorded while scanning a 3.125\ns read-out window in time by varying the read-out delays. Each point corresponds to the number of hits recorded within the window for $10^6$ colliding bunch crossings. The vertical black lines highlight the hits corresponding to the isolated BXID, while the vertical red dashed lines highlight the 6.25\ns read-out window used during the data-taking.}
  \label{fig:richtiming}
\end{figure}

Typical results of the timing scans are shown in Fig.~\ref{fig:richtiming}. During physics-production runs a 6.25\ns window was used to align all channels in time, retaining the Cherenkov-photon signal peaks while rejecting out-of-time background. This choice is consistent with the CLARO ASIC time resolution of 3--4\ns. Hits before the selected time window are associated with charged particles travelling directly to the photon detector planes. In \richtwo, a later component arises due to scintillation in the \cffour radiator~\cite{Blake:2015wia}, with an exponentially decaying time distribution. Another smaller component, associated to dark counts or to SIN events, is present in both \rich detectors.

\begin{figure}[tb]
  \begin{center}
    \includegraphics[width=0.45\columnwidth]{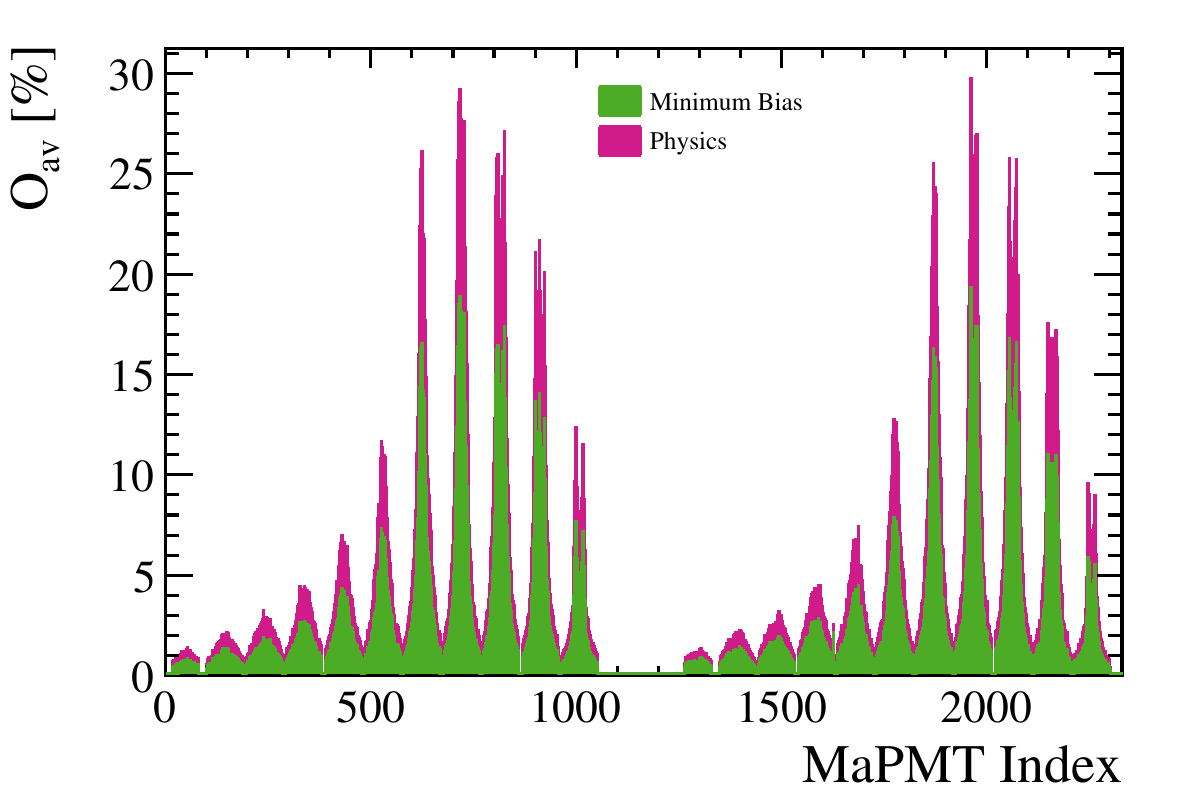}\put(-170,118){\small{\richone}}\hfill
    \includegraphics[width=0.45\columnwidth]{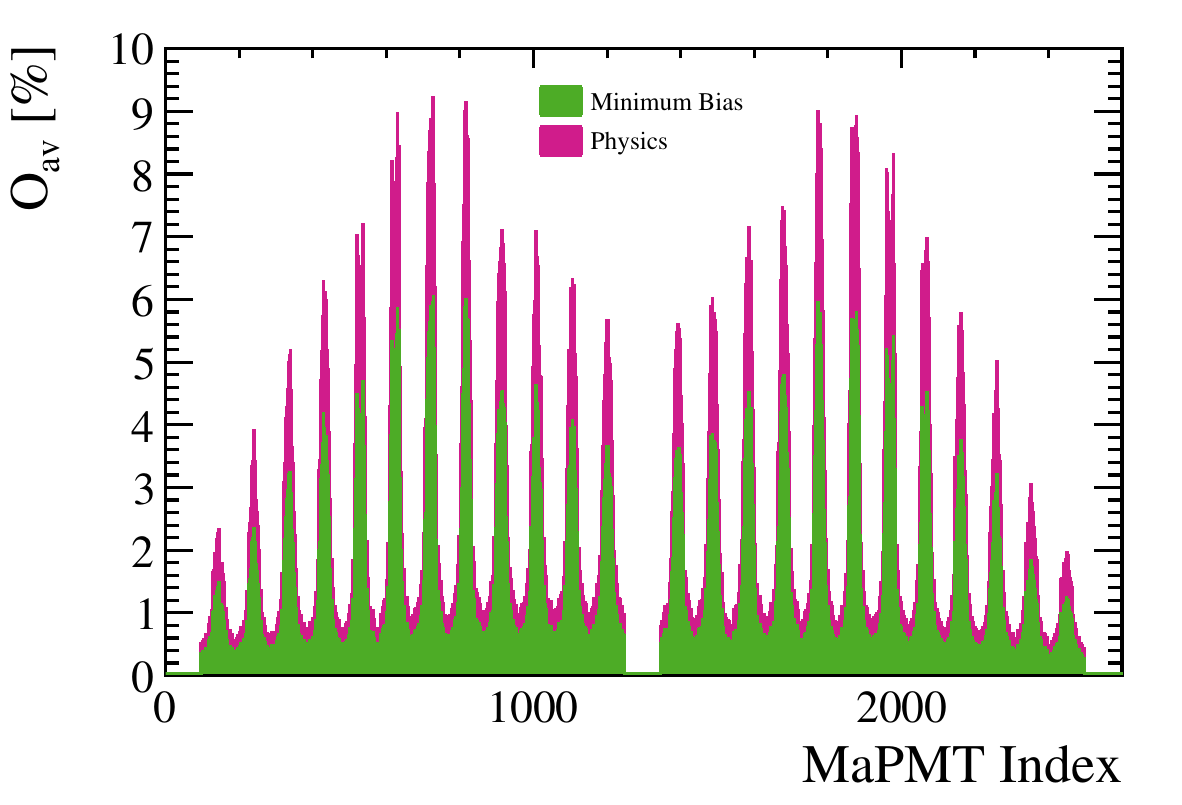}\put(-170,118){\small{\richtwo}}
    \vspace*{-0.5cm}
  \end{center}
  \caption{Average occupancies per event for minimum-bias and physics events as a function of the MaPMT index.}
  \label{fig:occupancy}
\end{figure}

\begin{figure}[tb]
  \begin{center}
    \includegraphics[width=0.45\columnwidth]{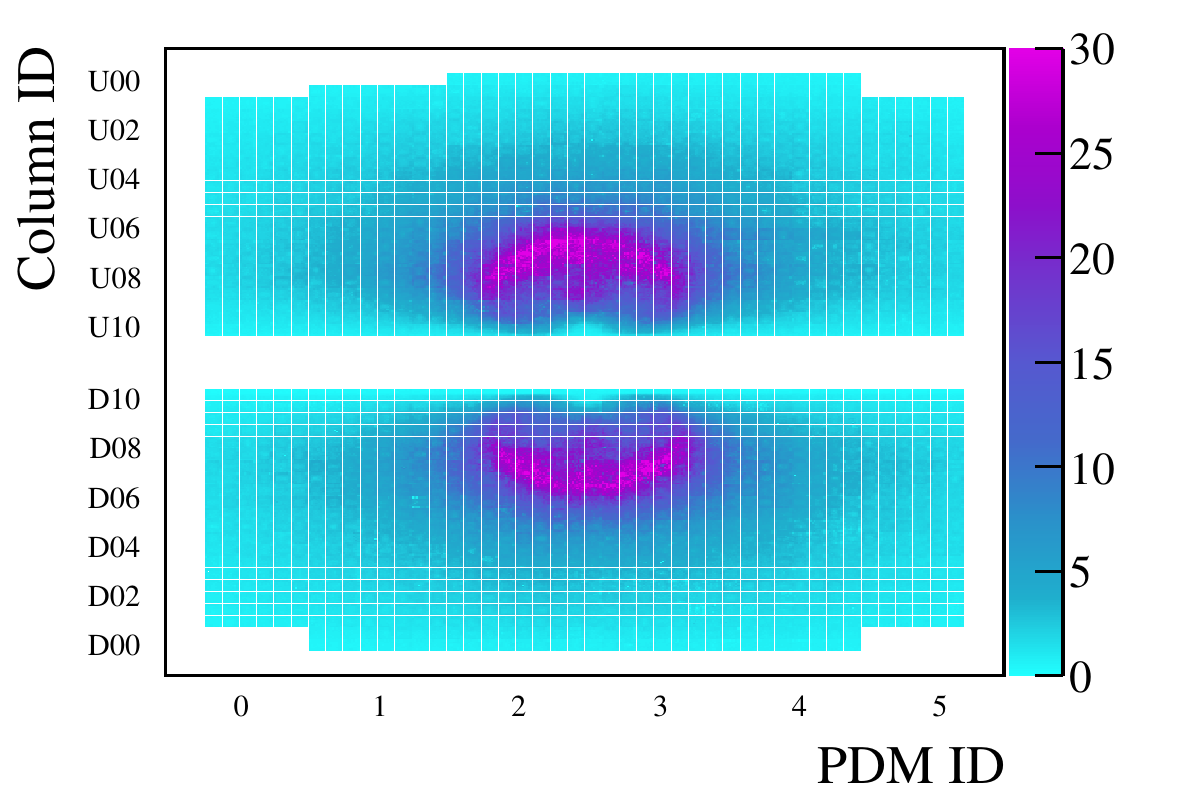}\put(-3,129){\rotatebox{90}{\makebox[0pt][r]{\fontfamily{ptm}\fontsize{9}{11}\selectfont Occupancy [\%]}}}\hfill
    \includegraphics[width=0.45\columnwidth]{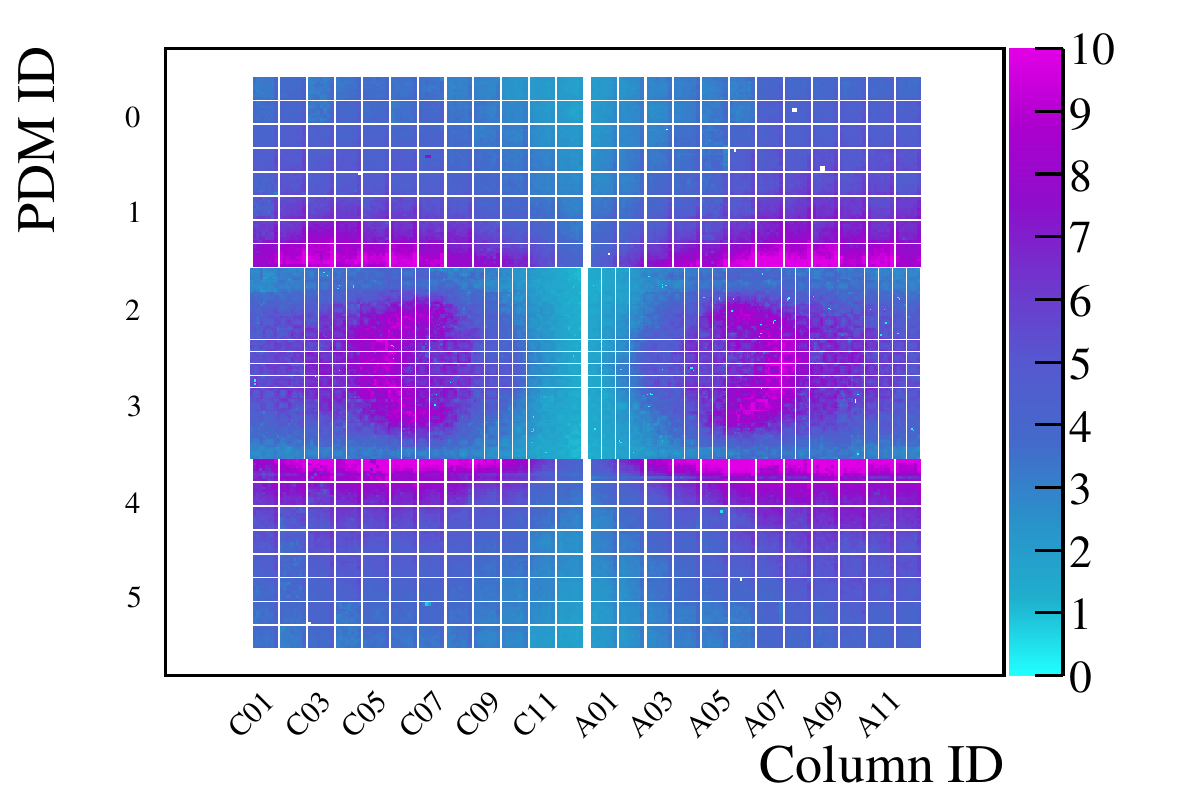}\put(-3,129){\rotatebox{90}{\makebox[0pt][r]{\fontfamily{ptm}\fontsize{9}{11}\selectfont Occupancy [\%]}}}
    \vspace*{-0.5cm}
  \end{center}
  \caption{Hit maps for physics events for (left) \richone and (right) \richtwo. The colour scale represents the occupancy in percent.}
  \label{fig:hitmaps}
\end{figure}

Occupancy values are monitored during data taking and depend on the event type. Two classes of events are considered: minimum-bias and physics events. Minimum-bias events are filled-bunch crossings selected by the \lhcb Timing and Fast Control system and recorded without selection on their content. These events are sampled at a low rate of order \khz for online monitoring. They are representative of the average activity inside the \lhcb acceptance at the maximum 40\mhz collision rate within \lhc batches, each typically consisting of 144 consecutive bunches spaced by 25\ns. Physics events satisfy the requirements of the first stage of the software trigger (HLT1). The physics sample is enriched in events containing a $b$- or $c$-quark in the final state of the hard collision and exhibits significantly higher activity in \lhcb than the minimum-bias sample at the Run~3 pile-up values of approximately 5.5.\footnote{Pile-up is defined as the average number of visible interactions inside the \lhcb acceptance.} These events are used in physics analyses and are therefore relevant to hadron-identification performance. Figure~\ref{fig:occupancy} compares the average occupancy per event in each MaPMT for minimum-bias and physics events, illustrating the higher occupancy in the physics sample. The MaPMT index identifies individual tubes, allowing a direct comparison of the two samples for each tube. The detector hit maps corresponding to physics events are shown in Fig.~\ref{fig:hitmaps}. The semicircular patterns reflect the track density and the mapping of Cherenkov photons onto the photon detector planes by the RICH optical systems. The occupancy values, defined here as the fraction of above-threshold pixels over the 64 channels of an MaPMT, are below the design limit of 30\% established from pattern-recognition studies and from experience gained during Run~1 and~2.

\begin{figure}[tb]
  \begin{center}
    \includegraphics[width=0.45\columnwidth]{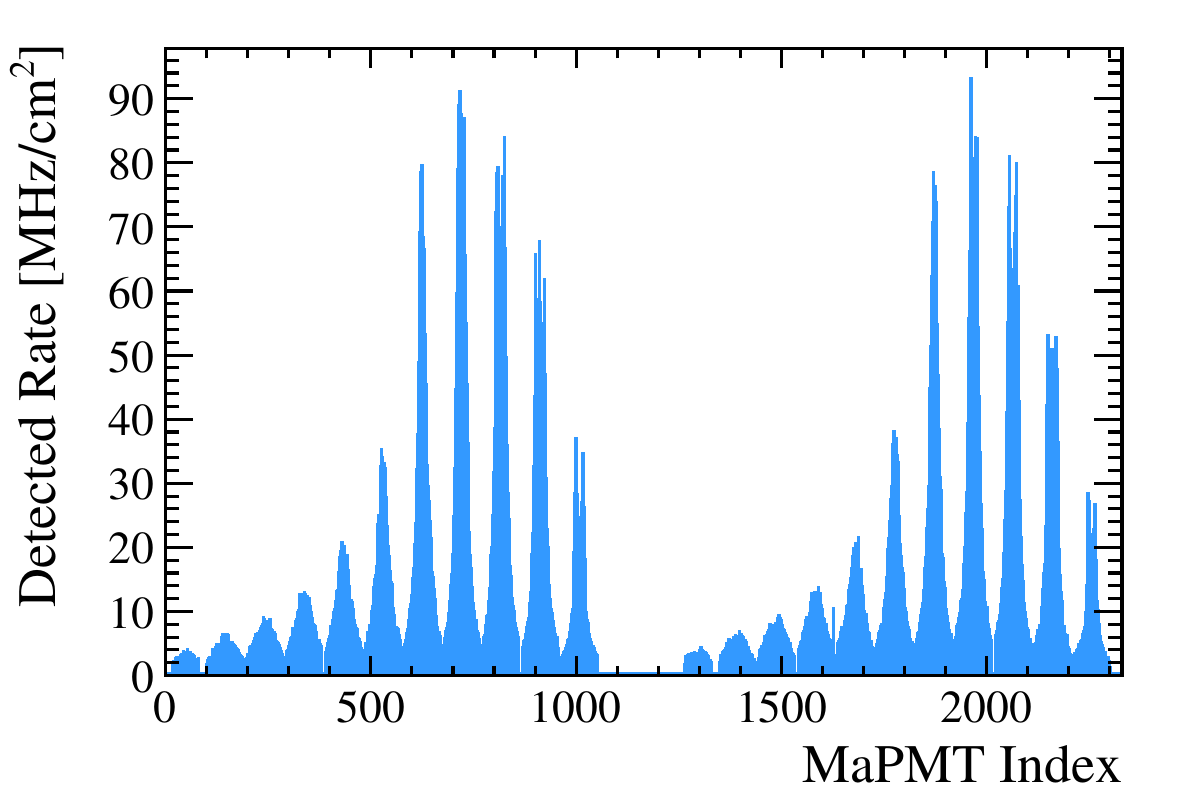}\put(-170,118){\small{\richone}}\hfill
    \includegraphics[width=0.45\columnwidth]{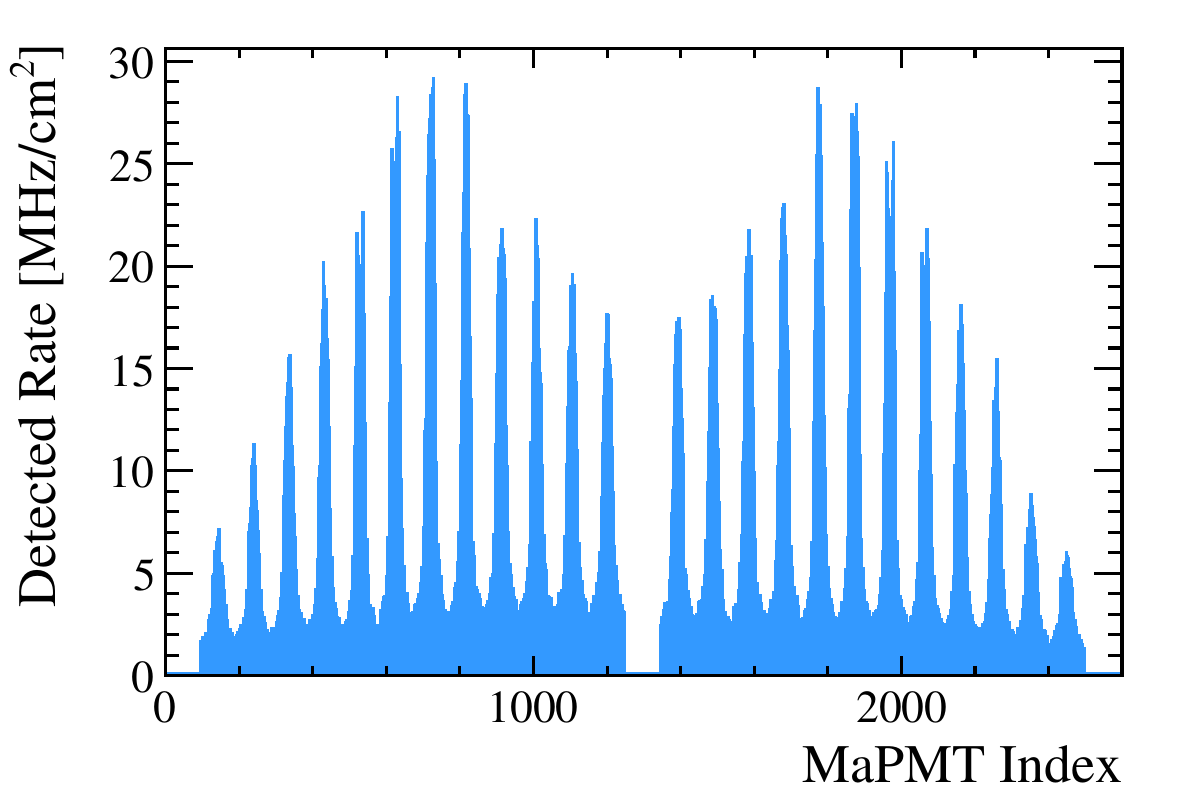}\put(-170,118){\small{\richtwo}}
    \vspace*{-0.5cm}
  \end{center}
  \caption{Detected hit rates in minimum-bias events as a function of the MaPMT index. The data are measured over two \lhc fills.}
  \label{fig:detectedRates}
\end{figure}

The detected occupancy in minimum-bias events can be converted into a hit rate per unit area. Even if the average rate of colliding bunches in \lhcb is of the order of 25\mhz, the presence of 144 consecutive bunches in a typical sequence of the \lhc filling scheme requires the \rich detectors to sustain the occupancy measured in minimum-bias events at 40\mhz. In addition, the average number of hits per pixel is normalised to the pixel area, about 8.3\mma for R-type MaPMTs and 36\mma for H-type MaPMTs. Under these assumptions, the detected rates range from approximately 5 to 100\mhz/\cma, as shown in Fig.~\ref{fig:detectedRates}.

The high degree of automation implemented in the \rich \ecs, together with the monitoring and automated recovery from misconfigurations and SEE described above, allowed the combined data-taking and data-quality efficiency of the \rich detectors to remain above 99\% during Run~3, 
while reducing operator intervention to a minimum.\footnote{The data-quality efficiency is defined as the fraction 
of the luminosity recorded by the \rich system and certified as good for physics analysis.}

\section{Opto-electronics chain optimisation}
\label{sec:Calibration}

The calibration procedures described in this section are designed to maintain stable detector performance throughout Run~3. Dedicated measurements are performed periodically during an \lhc Technical Stop (TS) or intensity ramp-up phases to monitor the gain of the photon sensors, optimise the detector working point, and characterise background sources such as dark counts and SIN. 

The detector efficiency depends on the operating gain of the MaPMTs and can be increased by raising the applied high voltage. In practice, the detector working point must balance several competing requirements, including the maximum rated anode current of $100~\mu\mathrm{A}$ per MaPMT, the increase in noise at higher gain, the uniformity of the response across the photon-detection planes, and the need to maximise the single-photon detection efficiency. The gain characteristics of the MaPMTs are therefore monitored regularly using threshold scans, which are employed both to determine the optimal high-voltage settings and to track the ageing of the photon sensors throughout detector operation.

\subsection{MaPMT gain equalisation and ageing measurement}
Threshold scans are performed with beam during the \lhc intensity ramp-up phases after each TS. During the threshold scan procedure an integrated pulse-height spectrum is obtained for each anode of the RICH photodetectors by changing the CLARO threshold in steps between 0 and 63 and acquiring $10^6$ events per step. The scan is repeated for all CLARO attenuation settings to cover the range of gains within each MaPMT, and for several HV values. The settings are buffered at the beginning of each scan and applied through actions implemented in the SOL40 firmware. Filling schemes resulting in collision rates of a few 100\khz are employed, resulting in lower occupancy than under nominal conditions and thereby avoiding gain saturation. Threshold scans are the main tool used to study possible ageing effects and perform calibration runs for gain equalisation.

\begin{figure}[tb]
  \begin{center}
    \includegraphics[width=0.45\columnwidth]{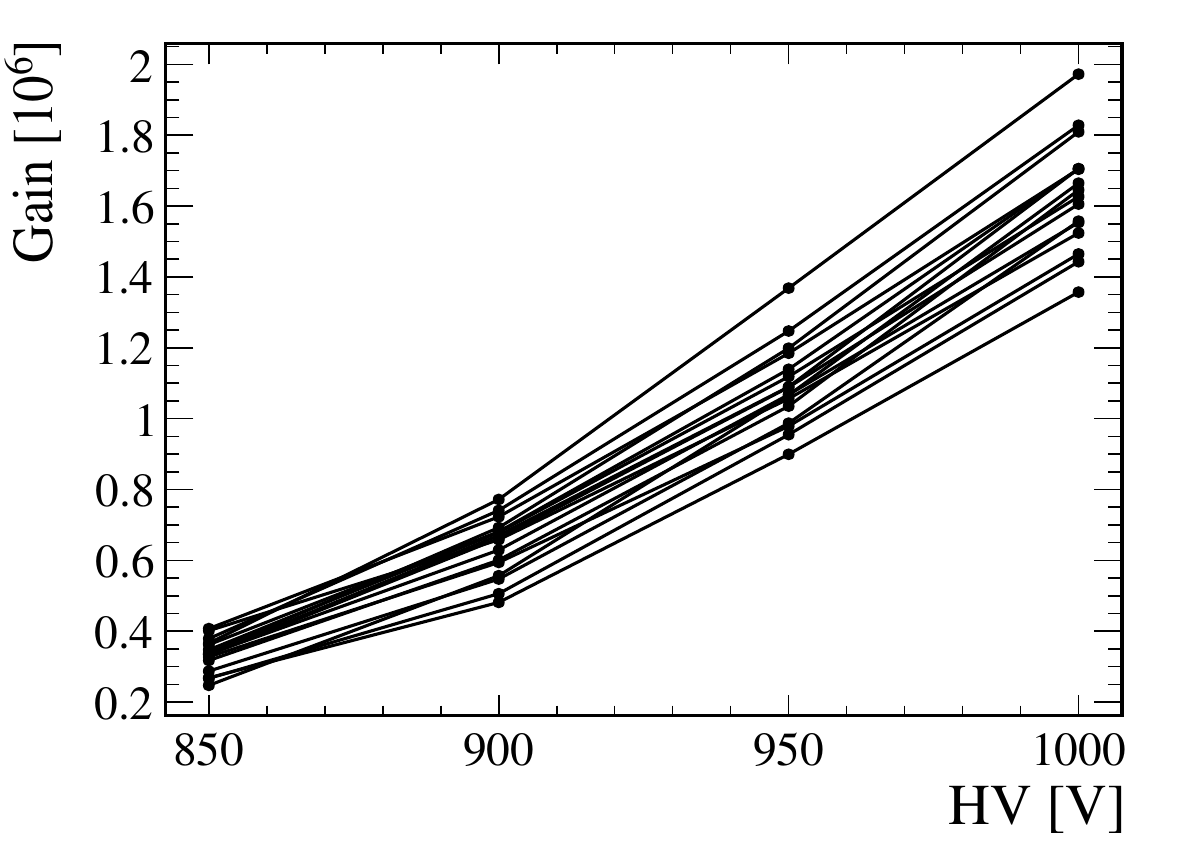}\put(-150,120){(a)}
    \includegraphics[width=0.45\columnwidth]{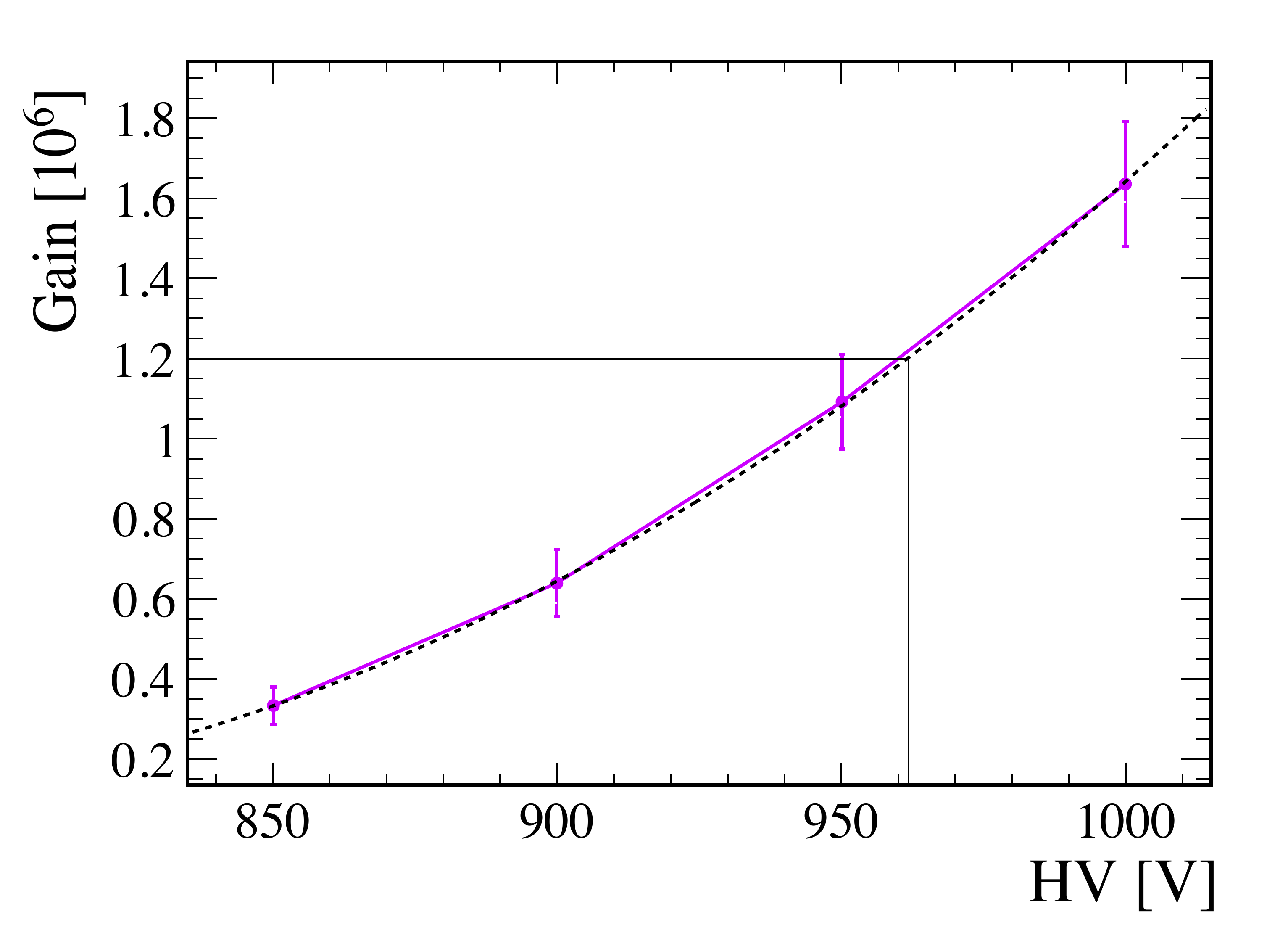}\put(-150,120){(b)}
    \vspace*{-0.5cm}
  \end{center}
  \caption{(a) Family of the \emph{k}-factor curves corresponding to the 16 MaPMTs of one \richone PDM. (b) The PDM gain curve is obtained by averaging the curves of its 16 MaPMTs. For each PDM this curve is used to extract the HV setting required to operate at a chosen average gain.}
  \label{fig:kfactors}
\end{figure}

To determine the HV settings required to equalise the gain across the photon-detection planes, the dependence of the MaPMT gain on the applied HV is studied through so-called $k$-factor curves. Measurements are performed at several HV values to determine the gain-voltage dependence and interpolate the voltage required to reach a predefined target gain. The gain of each pixel ($G$) follows a power-law dependence on the supply voltage, expressed as $G=A\cdot(\mathrm{HV})^{kn}$, where $A$ is a constant depending on the type of PMT and the ratio of voltage supplied at different dynode stages, $k$ is a constant determined by the dynode structure and material (typically 0.7--0.8), and $n$ is the number of dynode stages (12 for R-type MaPMTs and 10 for H-type MaPMTs).\\
The $k$-factor is evaluated for each pixel and the curves are averaged to obtain the average dependence of the MaPMT gain on the operating voltage, the main input to the gain equalisation procedure. An example is shown in Fig.~\ref{fig:kfactors} (a), where the average gain vs HV curves for the 16 MaPMTs (black lines) contained in a single \richone PDM are displayed; the resulting average trend of the full PDM is shown in Fig.~\ref{fig:kfactors} (b). For each PDM, the resulting curve is fitted with a quadratic function, to describe the mean gain across the 1024 pixels of the PDM. The inverse relation is then used to determine the HV value corresponding to a target gain. 

The target gain is chosen to maximise the single-photon detection efficiency while respecting the operational constraints of the detector. The most important limitation is the maximum rated anode current of the MaPMTs, particularly in the highest-occupancy regions of \richone. Conversely, the gain must be sufficiently large compared to the front-end threshold to ensure efficient detection of single photons despite channel-to-channel gain variations. The target gain adopted for physics operation is $1.2 \cdot 10^6$, chosen so that the single-photon peak lies approximately three times its intrinsic width above the average front-end threshold of $200~\mathrm{ke}^-$. The gain values across the photon-detection planes are equalised by applying the corresponding HV value to each PDM. 

\begin{figure}
    \centering
        \includegraphics[width=0.45\columnwidth]{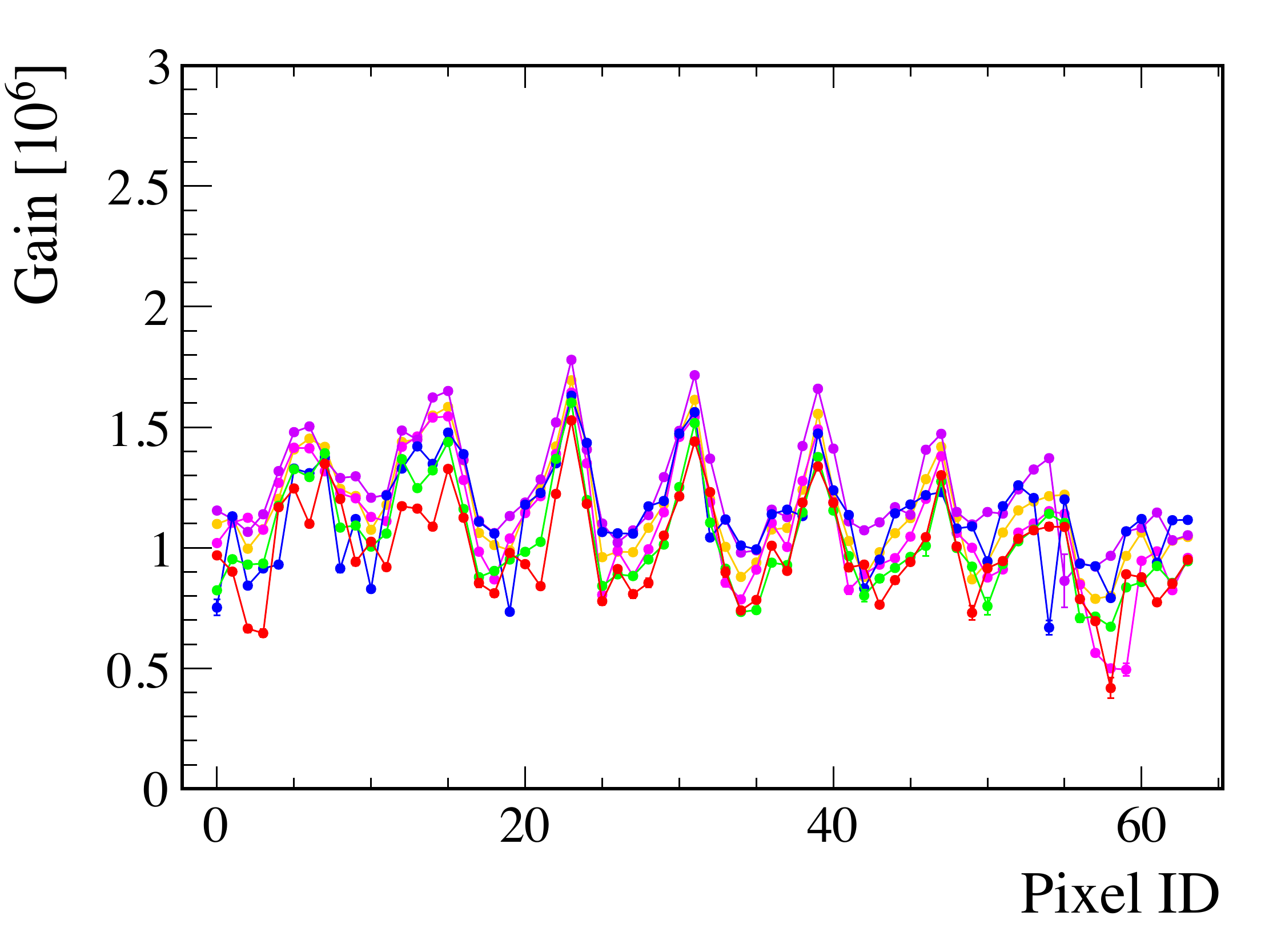}\put(-50,110){(a)}
          \includegraphics[width=0.45\columnwidth]{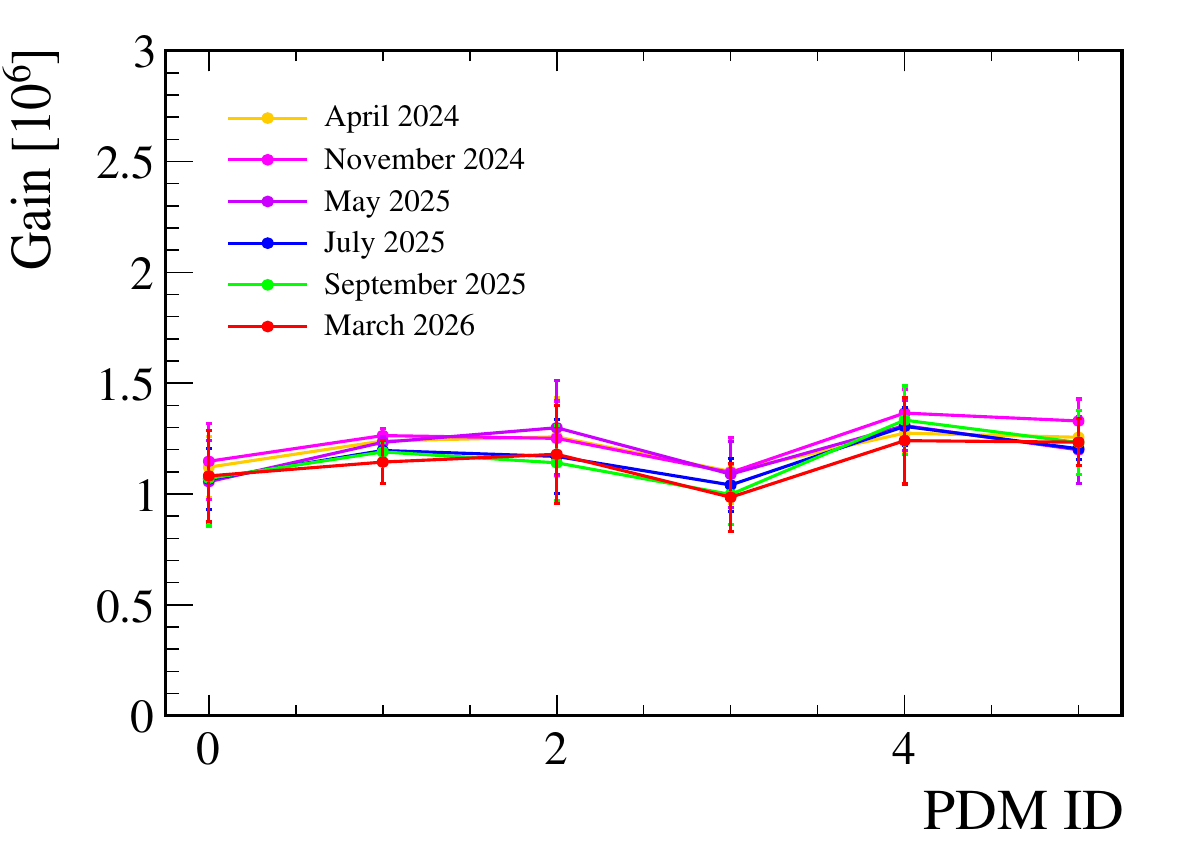}\put(-50,110){(b)}
    
    \caption{Comparison of gain measurements extracted with different threshold scan datasets acquired during Run~3, where different colours indicate calibration sets acquired in specific periods, for (a) single pixels as a function of the anode position for one MaPMT and (b) average PDM gain as a function of its position inside a column; this comparison is for one \richtwo column, comprising a total of 3072 pixels. The gain patterns remain remarkably stable over time, with only small variations observed between successive threshold-scan campaigns.}
    \label{fig:gaincfr_RICH2}
\end{figure}

\begin{figure}
    \centering
        \includegraphics[width=0.47\columnwidth]{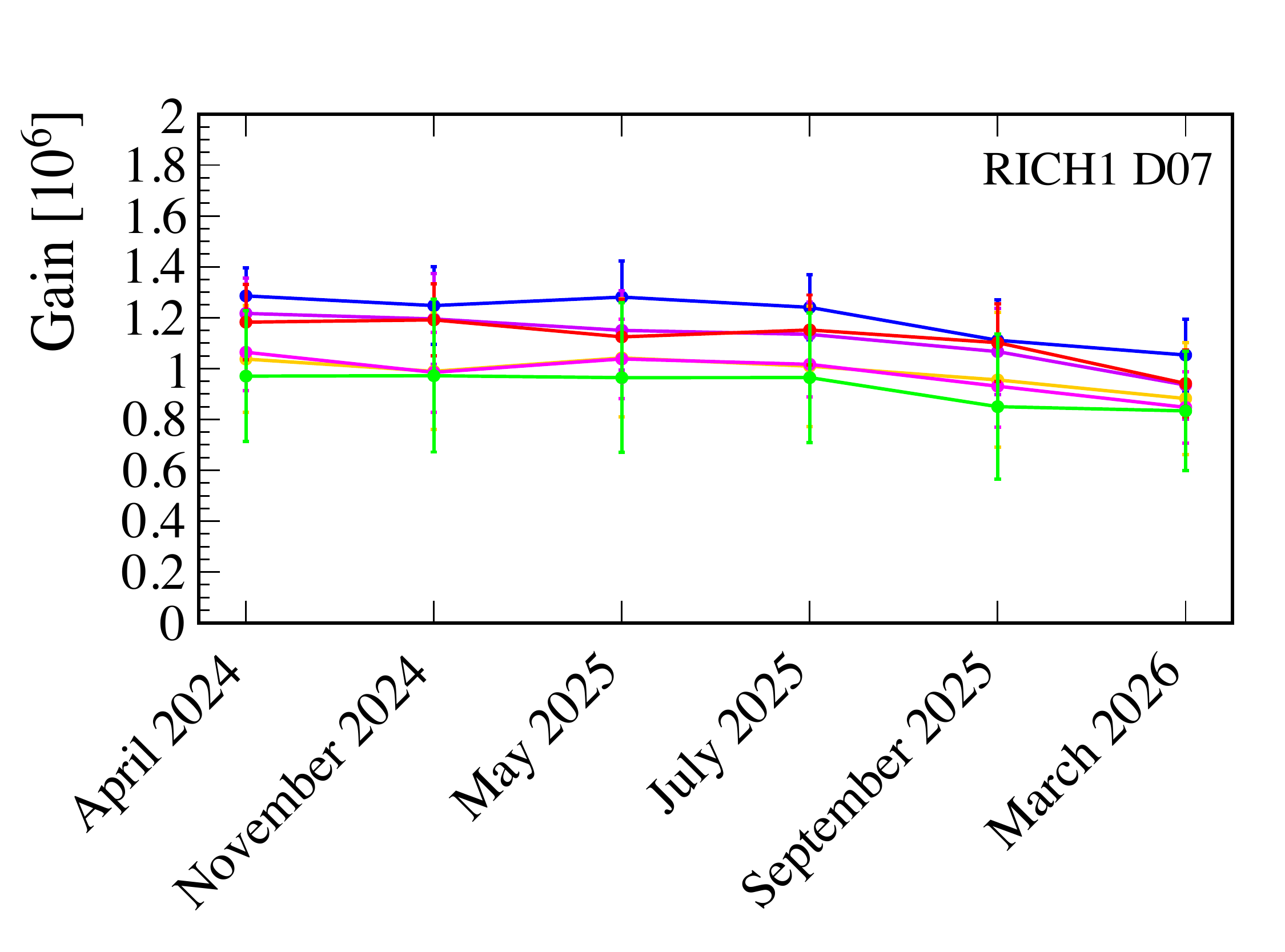}%
        \includegraphics[width=0.47\columnwidth]{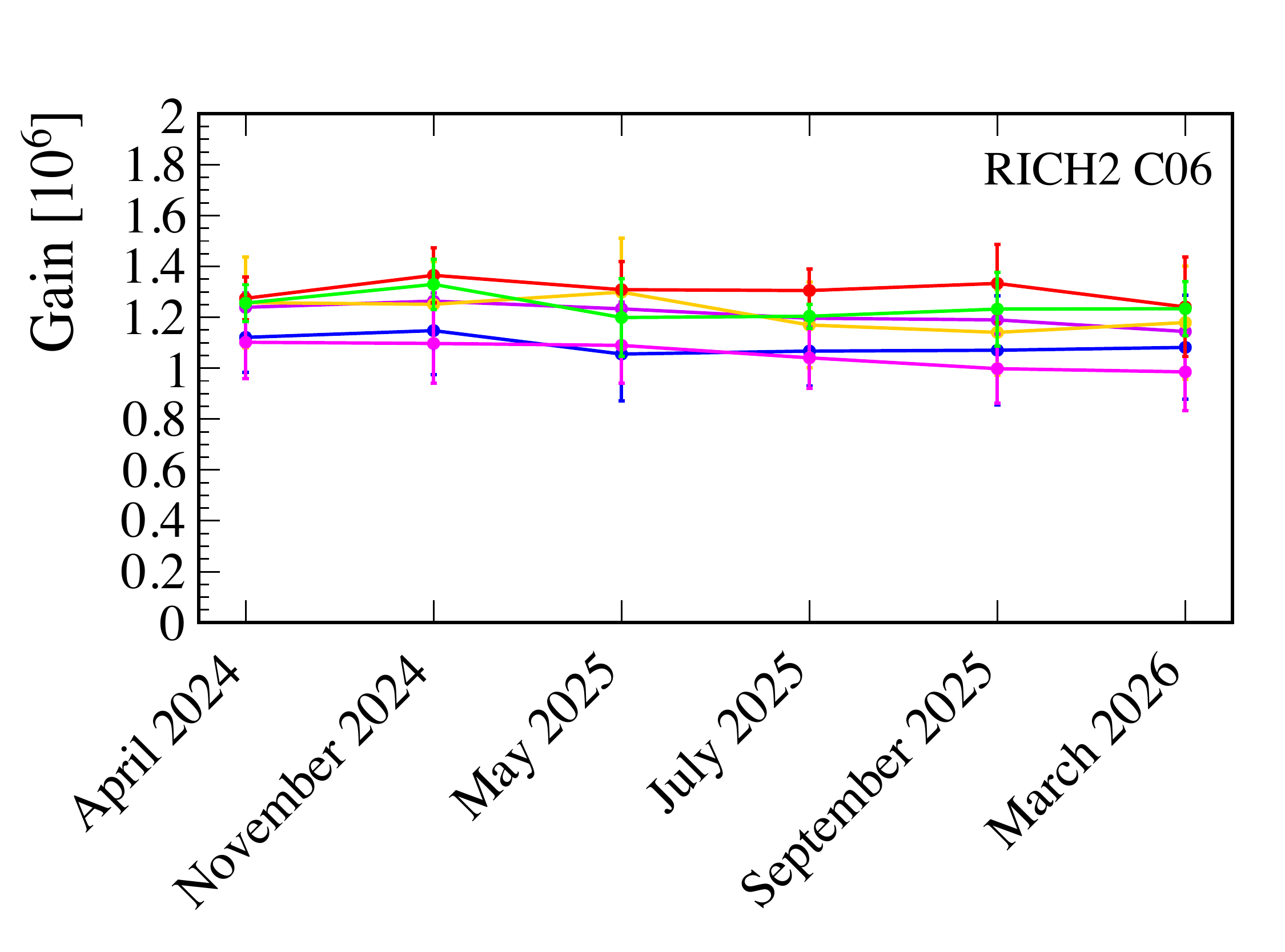}%
    \par\smallskip
    \includegraphics[width=0.105\columnwidth,trim=18bp 321bp 100bp 81bp,clip]{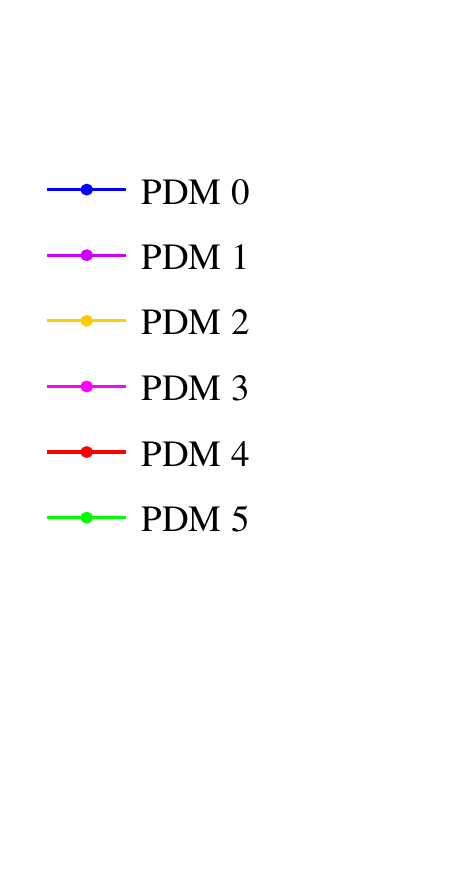}
    \includegraphics[width=0.105\columnwidth,trim=18bp 290bp 100bp 112bp,clip]{Fig17legend.pdf}
    \includegraphics[width=0.105\columnwidth,trim=18bp 259bp 100bp 143bp,clip]{Fig17legend.pdf}
    \includegraphics[width=0.105\columnwidth,trim=18bp 227bp 100bp 175bp,clip]{Fig17legend.pdf}
    \includegraphics[width=0.105\columnwidth,trim=18bp 196bp 100bp 206bp,clip]{Fig17legend.pdf}
    \includegraphics[width=0.105\columnwidth,trim=18bp 164bp 100bp 238bp,clip]{Fig17legend.pdf}
    \caption{Average PDM gain variations over time for two representative columns. In both cases the average behaviour of the gain in the column is very stable over time.}
    \label{fig:gainvstime}
\end{figure}

Threshold scans taken at these physics HV settings are repeated periodically to measure the ageing of the photon sensors, as shown in Figs.~\ref{fig:gaincfr_RICH2} and \ref{fig:gainvstime}.

\begin{figure}
    \centering
    \newcommand{\rightgainticks}{%
        \begingroup
        \setlength{\unitlength}{\dimexpr 0.45\columnwidth/567\relax}%
        \begin{picture}(0,0)
            \linethickness{0.16pt}
            \multiput(-28,71.58)(0,10.08){29}{\line(-1,0){7}}
            \multiput(-28,111.9)(0,50.4){5}{\line(-1,0){14}}
        \end{picture}%
        \endgroup
    }
    \includegraphics[width=0.45\columnwidth]{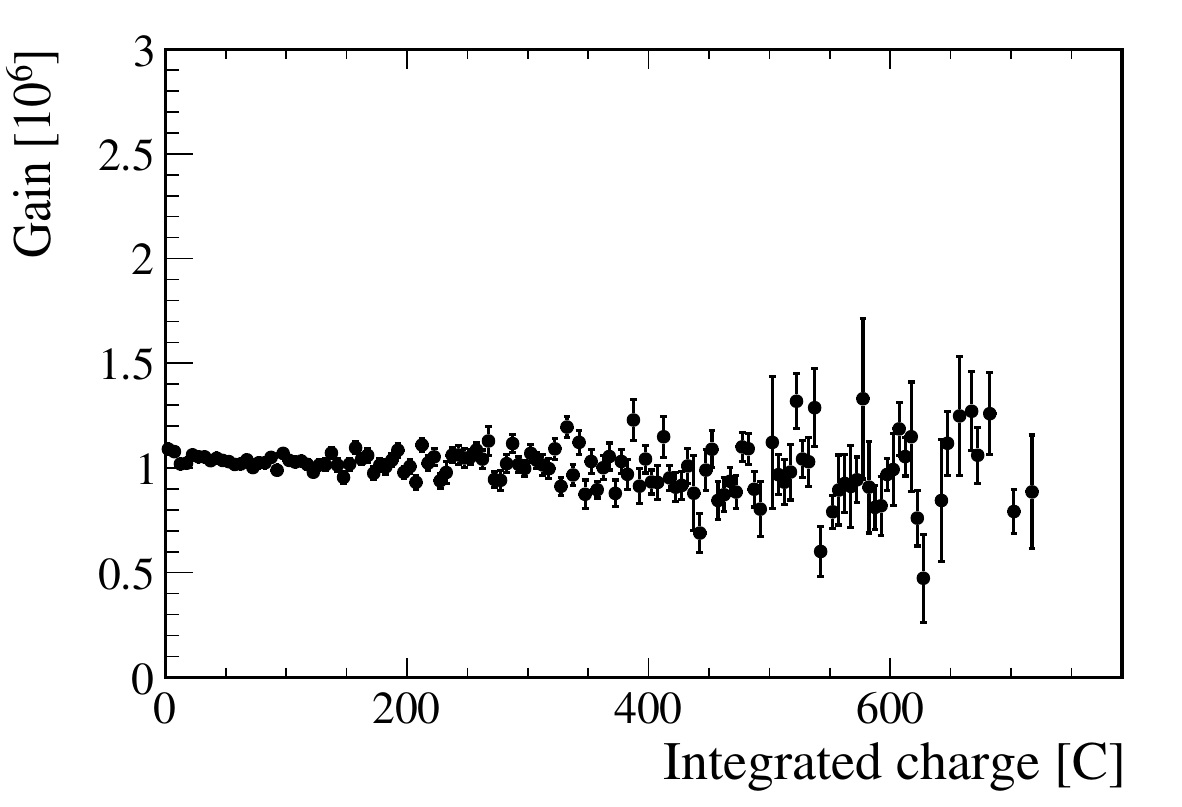}\rightgainticks\put(-150,110){\richone}
    \includegraphics[width=0.45\columnwidth]{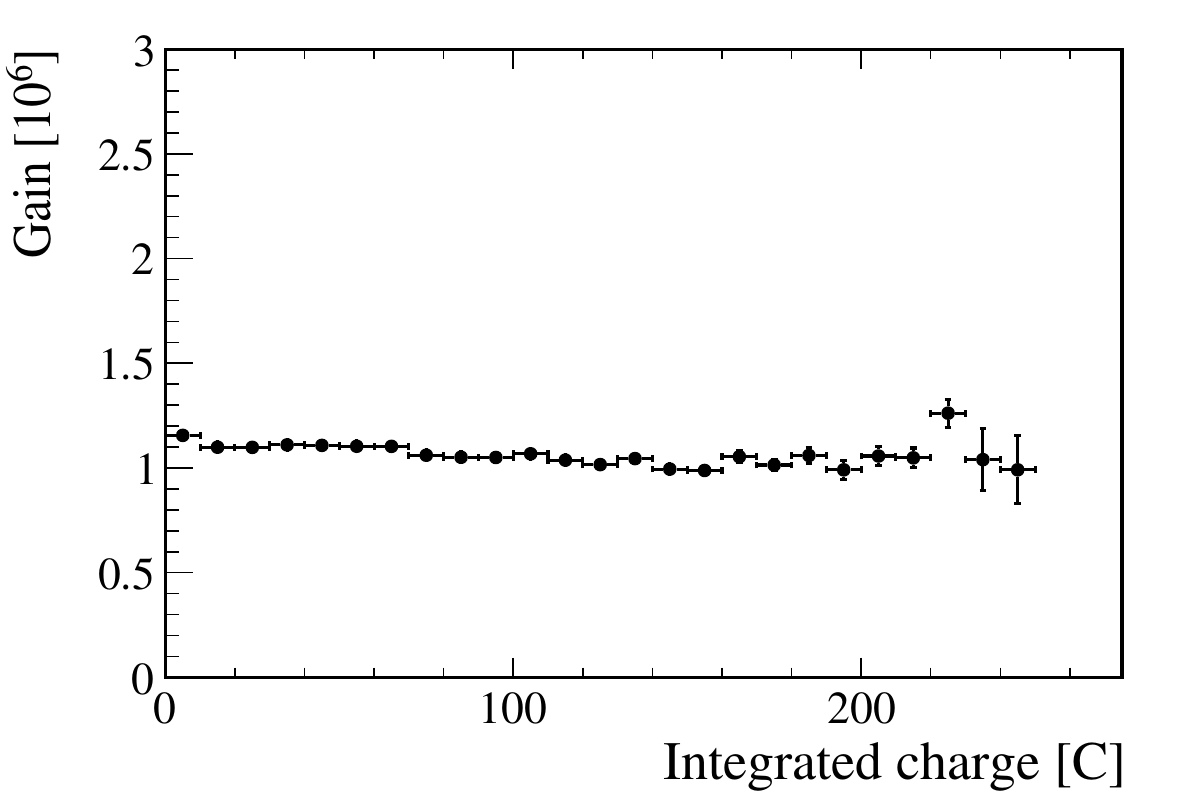}\rightgainticks\put(-150,110){\richtwo}
    
    \caption{Gain as a function of the integrated charge for all MaPMTs. The gains are averaged in bins of 5~C and 10~C for \richone and \richtwo, respectively. The average gain of each MaPMT was measured six times between April 2024 and March 2026. A slight decrease is visible, within the tolerance limits.}
    \label{fig:gainvscharge}
\end{figure}
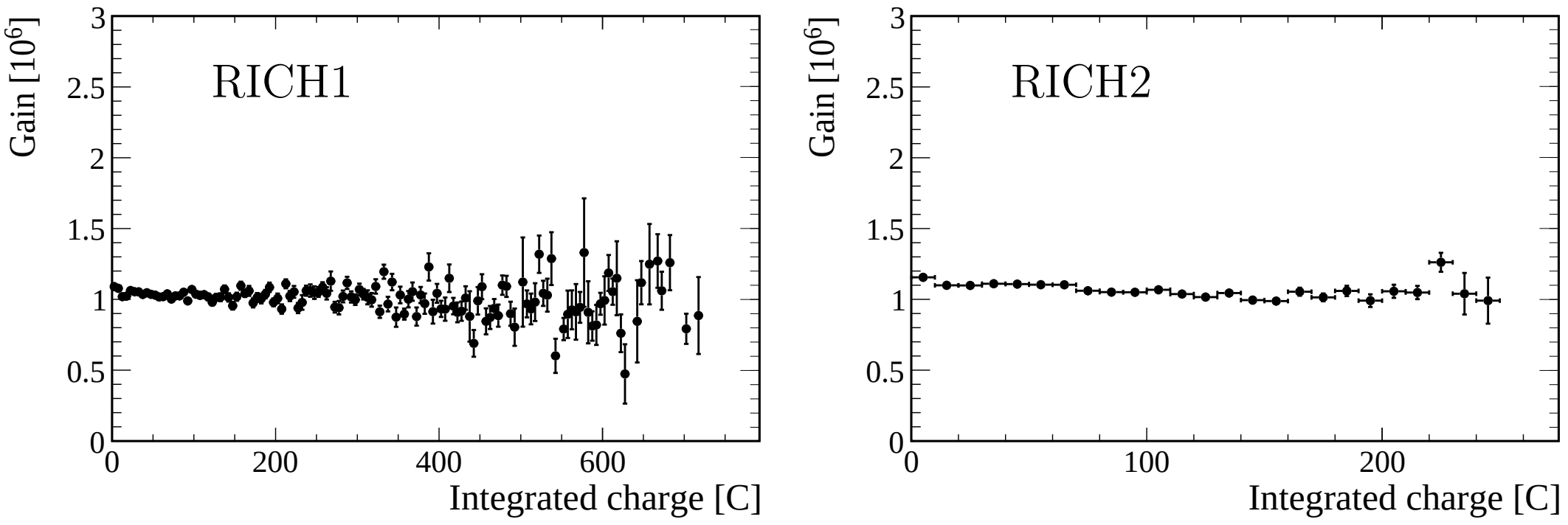

Each MaPMT has 64 anodes, so multiplying the average occupancy per anode, $O_{\text{av}}$, by 64 gives the expected number of hits per MaPMT per colliding bunch crossing. An estimate of the integrated charge $Q$ accumulated by a single MaPMT is then given by

\begin{equation}
    Q = 64 \cdot G \cdot e \cdot O_{\text{av}} \cdot N_{bb} \cdot  \nu_{\text{LHC}} \cdot T,
\end{equation}

where $G\sim 1.2 \cdot 10^6$ is the average gain (assumed constant), $e$ is the electron charge, $O_{\text{av}}$ is the minimum-bias occupancy described in Sec.~\ref{sec:DetectorOperations} and shown in Fig.~\ref{fig:occupancy}, $N_{bb}=2227$ is the number of colliding bunch pairs in \lhcb during physics production, $\nu_{\text{LHC}}=11.245~\mathrm{kHz}$ is the \lhc revolution frequency and $T$ is the operations period. The latter can be computed as $T=L/\mathcal{L}$ where $L$ is the integrated luminosity and $\mathcal{L}=2.1\times10^{33}\,\mathrm{cm}^{-2}\,\mathrm{s}^{-1}$ is the target instantaneous luminosity corresponding to $N_{bb}$ and resulting in $O_{\text{av}}$. At the end of the Run~3 data-taking period about 27\invfb was delivered to \lhcb, corresponding to about 3500 hours of operations. The average gain variation of all MaPMTs as a function of such integrated charge is shown in Fig.~\ref{fig:gainvscharge}. After an initial gain reduction of approximately 10\%, consistent with the behaviour reported in Ref.~\cite{Cadamuro:2014hza}, the observed gain variations remain within the expected tolerance limits and do not require corrective actions beyond the HV equalisation procedure described above.

The threshold-scan programme provides both the calibration constants required for gain equalisation and a sensitive probe of MaPMT ageing, demonstrating stable detector performance throughout the Run~3 data-taking period.
\label{sec:thScans}

\subsection{Background characterisation}
\label{sec:backgrounds}

Two detector-intrinsic background sources are associated with the MaPMTs: dark counts and SIN, both of which depend on the detector operating voltage. Owing to the optimisation of the working point described in the previous section, their contribution during physics data taking is negligible.

Dark counts are monitored during \lhc TS when no
beams are circulating in the machine. After on-detector interventions
during Year-End Technical Stops (YETS) a period of several hours of operation at 1000~V is used to reduce the DCR to the nominal regime.

\begin{figure}[tb]
    \centering
        \includegraphics[width=0.49\columnwidth]{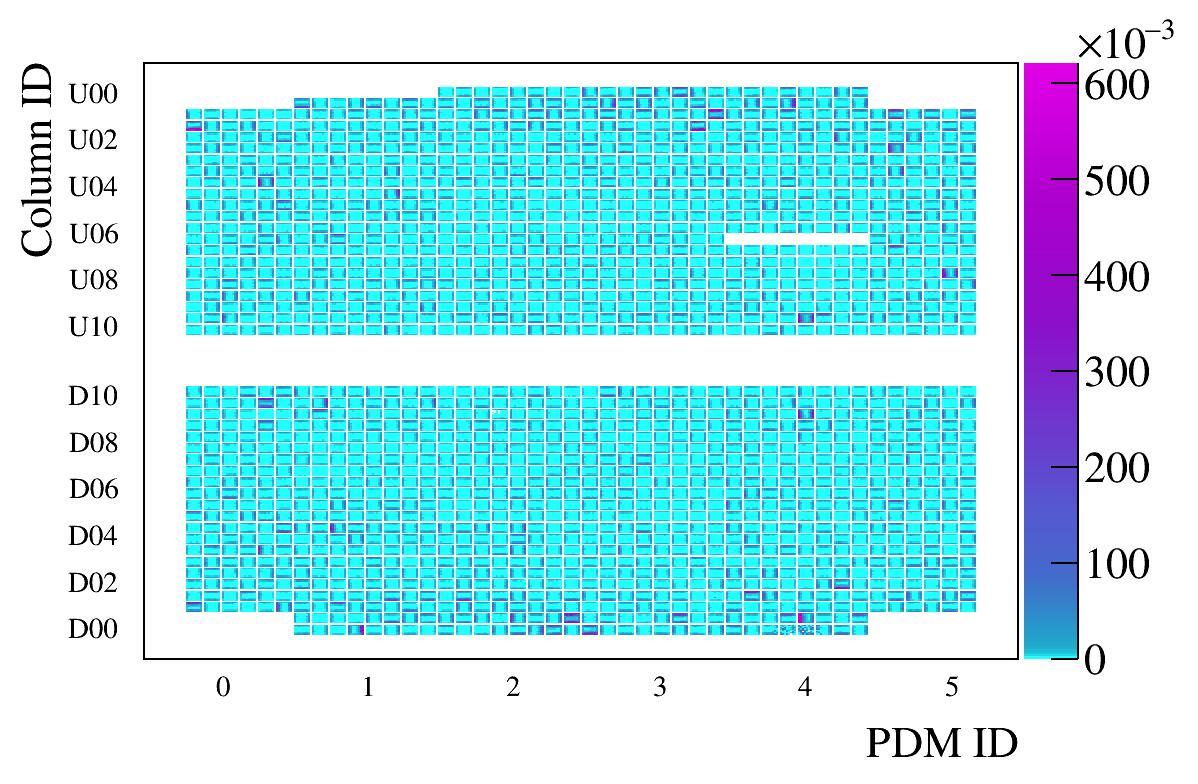}
        \includegraphics[width=0.49\columnwidth]{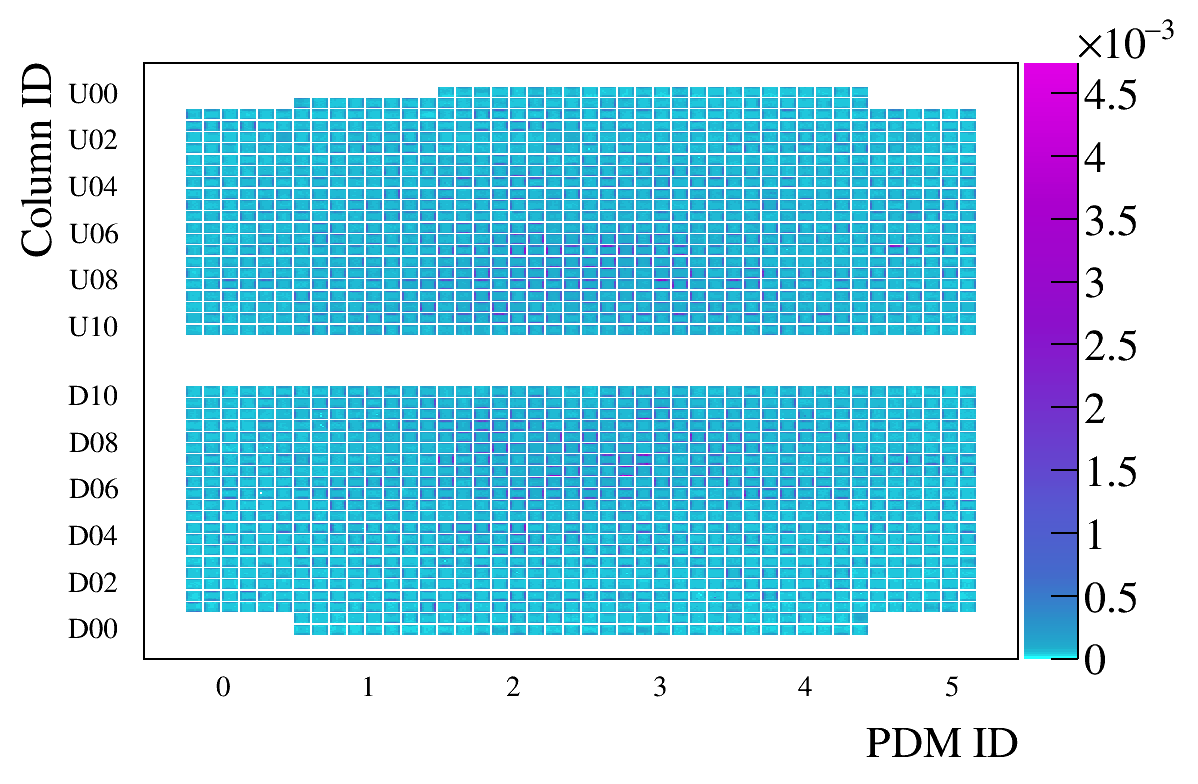}
    \caption{\richone SIN probability with (left) a 1000~V bias and a 25~ns gating window in April 2024 and (right) nominal physics-running HV and 6.25~ns gating in May 2025. The inefficiency visible in the left-hand plot in U06/PDM4 is due to a failure of a digital component that was replaced before the physics-production period.}
    \label{fig:R1_SIN_HitMaps}
\end{figure}

\begin{figure}[tb]
    \centering
        \includegraphics[width=0.49\columnwidth]{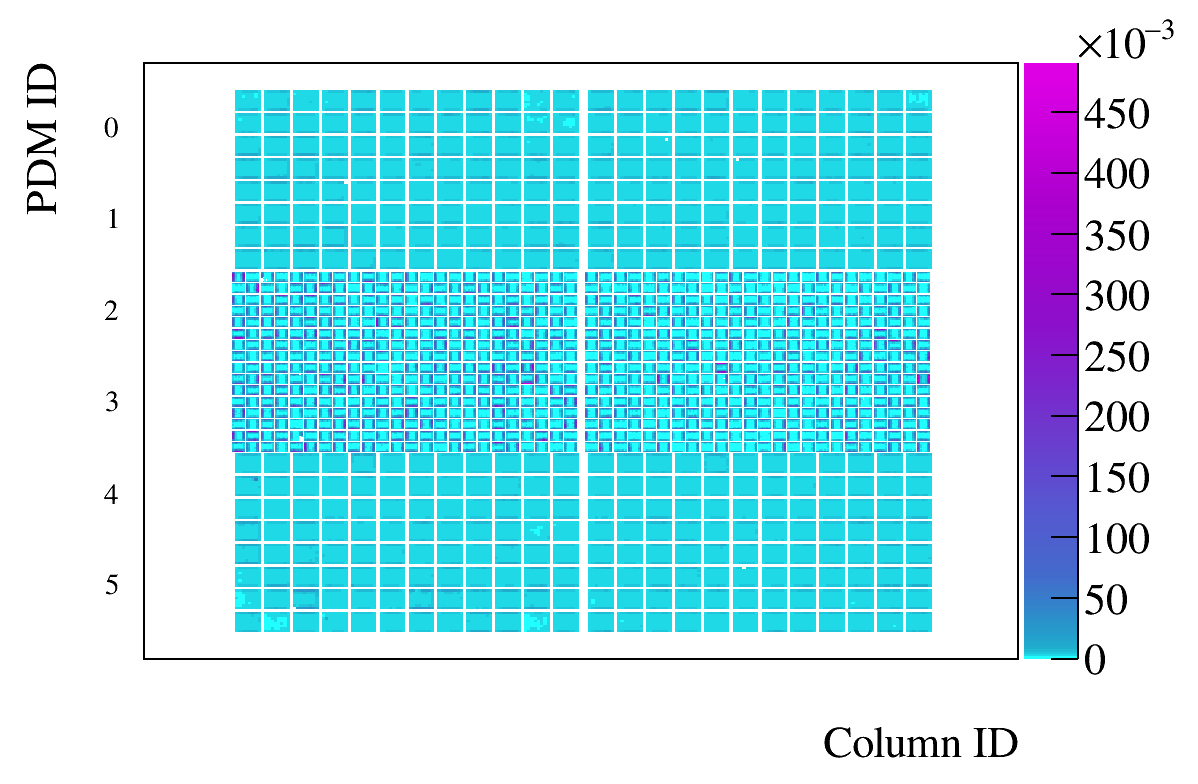}
        \includegraphics[width=0.49\columnwidth]{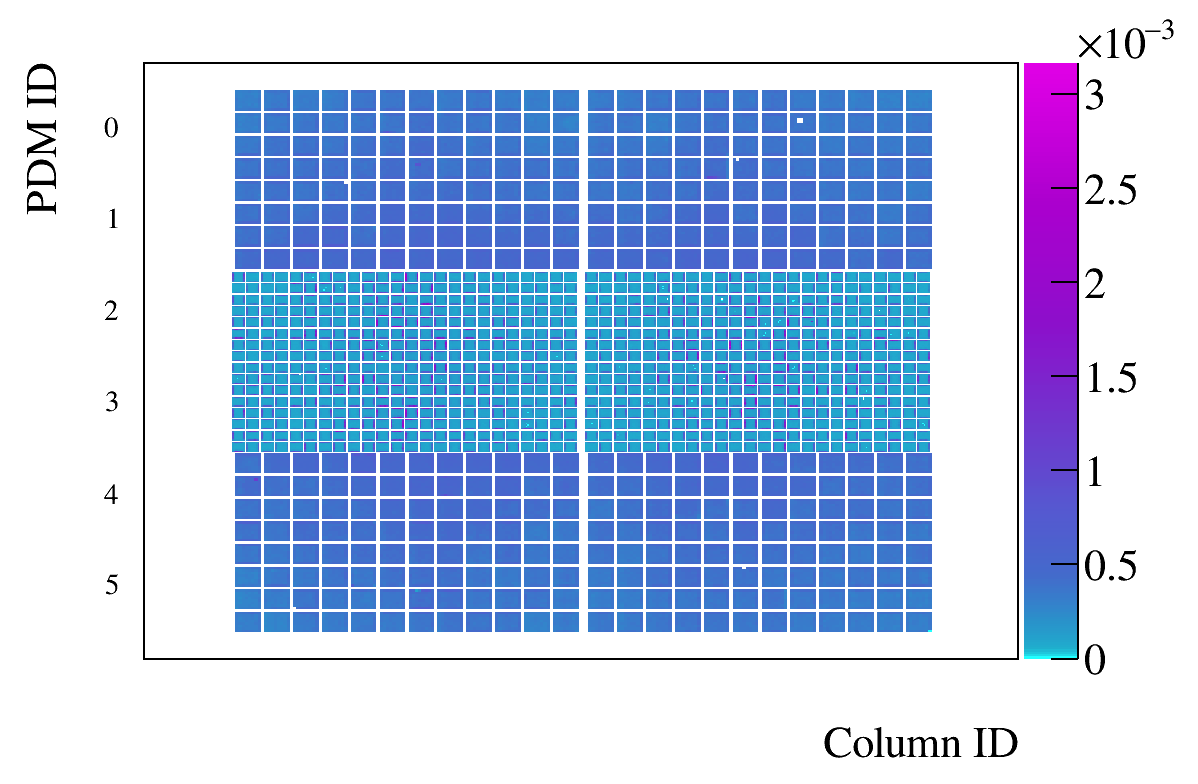}
    \caption{\richtwo SIN probability with (left) a 1000~V bias and a 25~ns gating window in April 2024 and (right) nominal physics-running HV and 6.25~ns gating in May 2025.}
    \label{fig:R2_SIN_HitMaps}
\end{figure}

The SIN rates are measured by means of dedicated
\rich-only data-taking during \lhc intensity ramp-up phases after each
TS, before the start of luminosity production. Special \lhc filling schemes containing two isolated colliding bunches are used to minimise spill-over from neighbouring bunch crossings and to provide a clean environment for the measurement of delayed SIN pulses. Data are acquired over a 3.75\mus window starting at the signal BXID to detect hits resembling afterpulses (delayed spurious pulses following a genuine signal). The probability to detect a SIN pulse can be determined by measuring the number of detected Cherenkov photons $S$ in the signal BXID and the number of background hits $B$ in the later BXIDs~\cite{LHCb:2021okg}. The SIN probability is therefore computed as 

\begin{equation}
    P_{\text{SIN}} = (1-P_{\text{ck}})(1-e^{-\mu_{\text{SIN}}P_{\text{ck}}}),
\end{equation}

where $P_{\rm SIN}$ represents the probability of observing a SIN pulse following a genuine Cherenkov signal $S$, hence induced by the photon, $P_{\text{ck}}=S/N$, $\mu_{\text{SIN}}=B/S$ and $N=5\cdot10^6$ is the number of acquired events per BXID. 
Maps of the measured SIN probability are shown in Figs.~\ref{fig:R1_SIN_HitMaps} and~\ref{fig:R2_SIN_HitMaps} for different configurations.

\begin{figure}[tb]
    \centering
        \includegraphics[width=0.45\columnwidth]{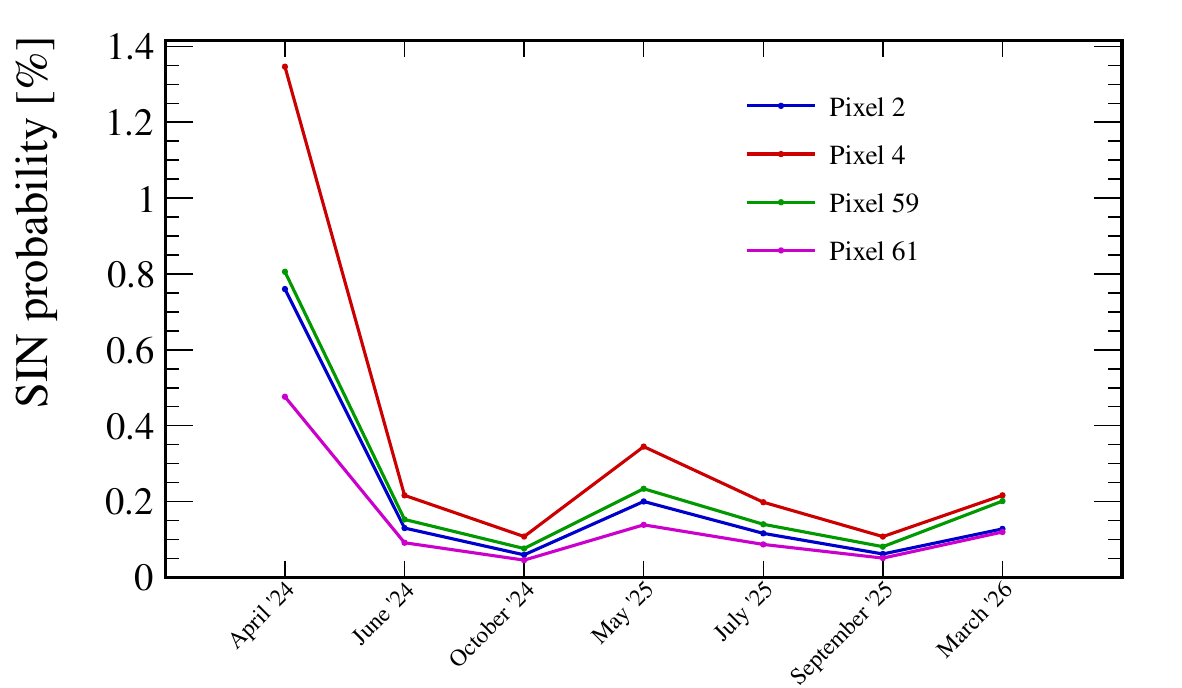}\put(-130,90){(a)}
        \includegraphics[width=0.45\columnwidth]{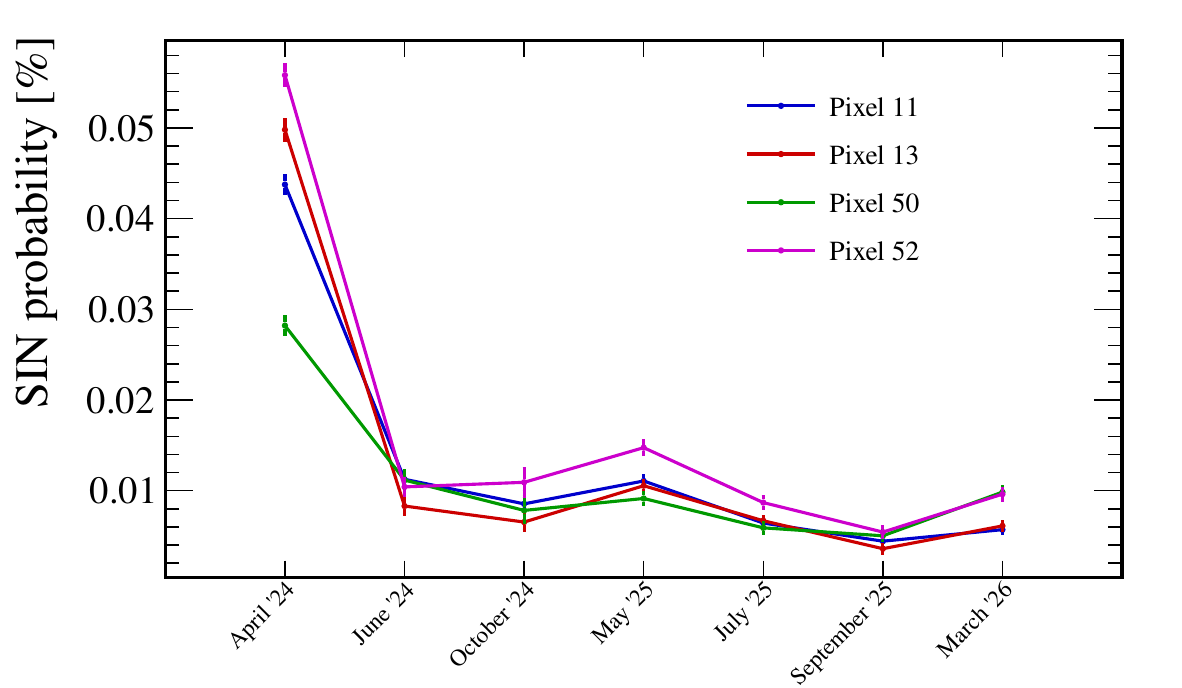}\put(-130,90){(b)}
    \caption{Probability of spurious background counts in one MaPMT installed in \richone for (a) peripheral pixels affected by SIN and (b) central pixels only affected by ion feedback. Ion (\eg $\text{CH}_4^+$) feedback between the photocathode and the first dynode is present in all pixels at about an order of magnitude lower intensity with respect to SIN.}
    \label{fig:SIN_vs_time_R1_prob}
\end{figure}

The probability to detect a SIN pulse is shown
in Fig.~\ref{fig:SIN_vs_time_R1_prob} for an MaPMT in \richone as a
function of time between 2024 and 2026: SIN is clearly visible in peripheral pixels (Fig.~\ref{fig:SIN_vs_time_R1_prob}(a)), while in central pixel only a low rate of ion feedback can be measured (Fig.~\ref{fig:SIN_vs_time_R1_prob}(b)). A clear trend can be observed, with the SIN probability
decreasing when MaPMTs are powered and illuminated for the period
corresponding to the physics production phase (approximately five
months per year), with a slight increase after the YETS period (where
MaPMTs are not illuminated). This behaviour is consistent with the results reported in Ref.~\cite{Morita:2026fuq}. The observed evolution is beneficial for detector performance and contributes to a progressive reduction of the background level during operation.

\begin{figure}[tb]
    \centering
        \includegraphics[width=0.4\columnwidth]{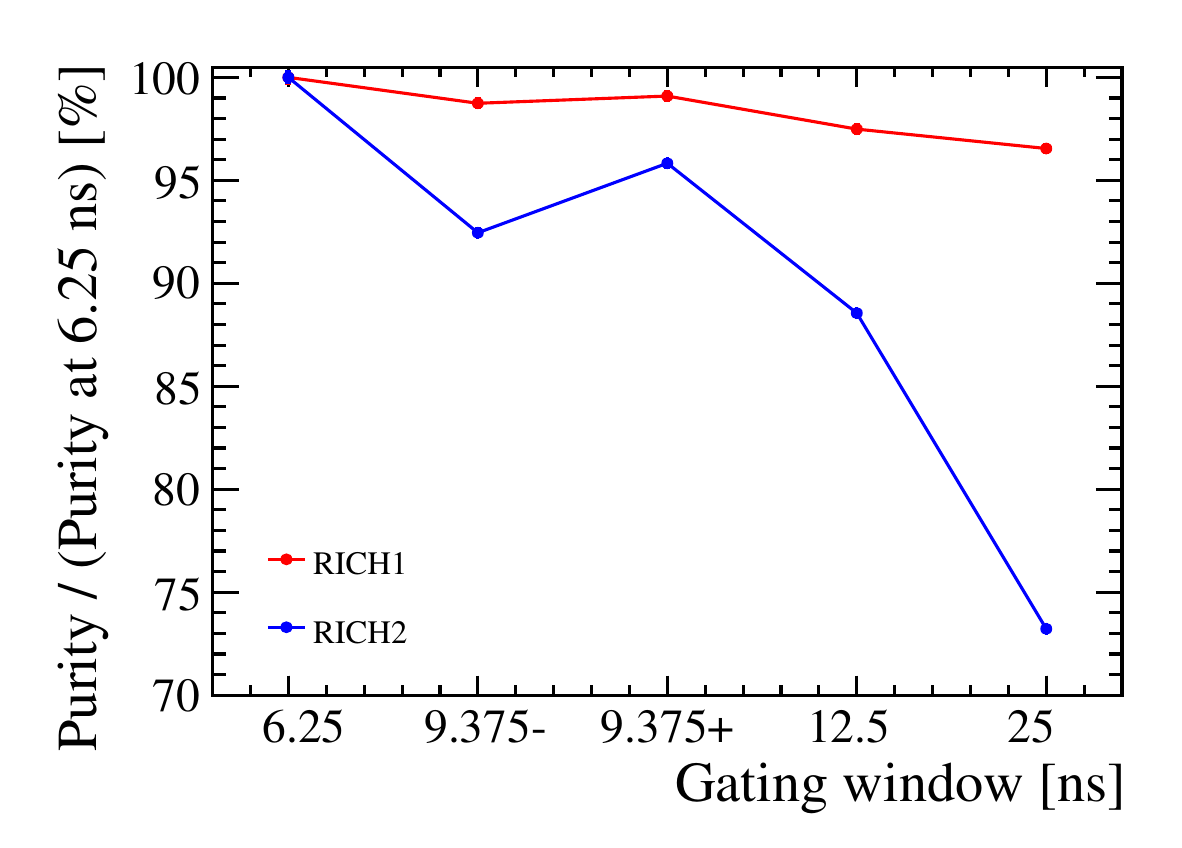}
        \includegraphics[width=0.45\columnwidth]{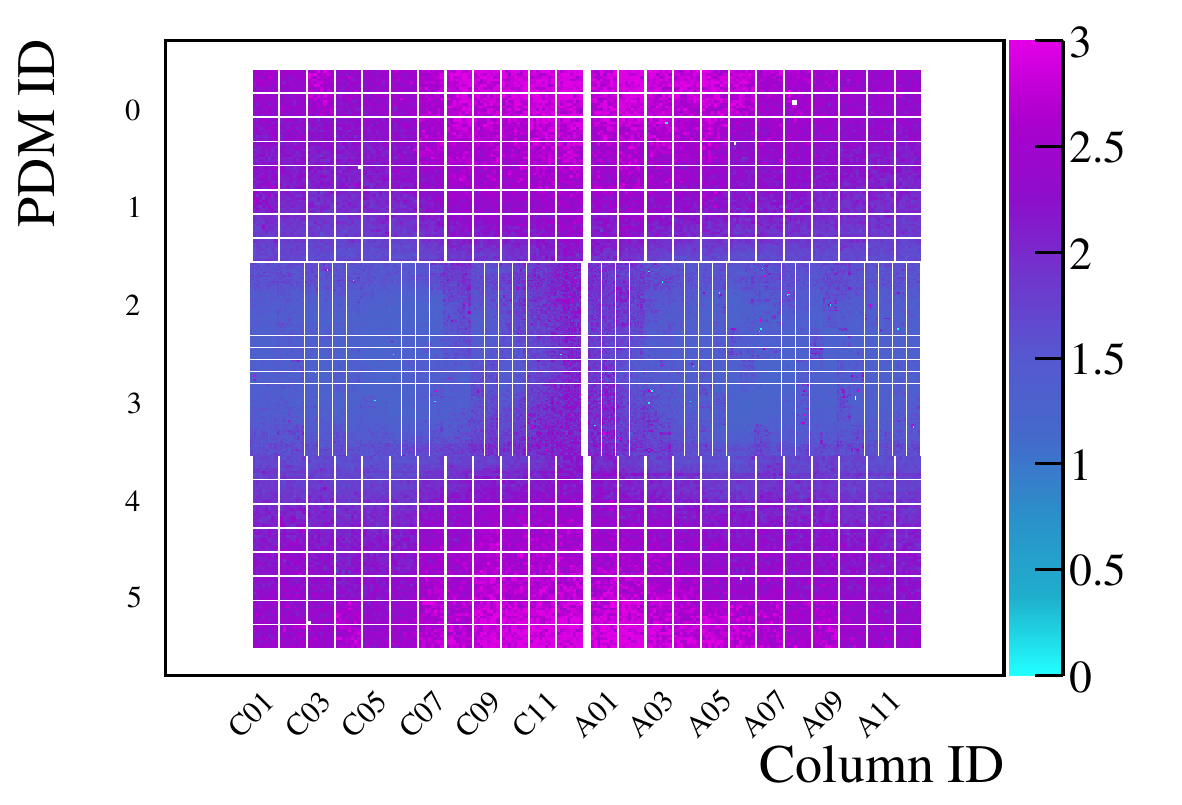}\put(1,132){\rotatebox{90}{\makebox[0pt][r]{\fontfamily{ptm}\fontsize{9}{11}\selectfont Occupancy ratio}}}
    \caption{Left: purity relative to the 6.25\ns window as a function of the front-end gating window for \richone and \richtwo: 6.25~ns corresponds to the smallest window centred around the signal; the gate is enlarged in steps of 3.125~ns before (9.375-) and after (9.375+) the photon time of arrival, up to the full BXID size of 25~ns. Right: ratio of the occupancies of the \richtwo hit maps at 25 and 6.25~ns gating windows.}
    \label{fig:richtimingBackground}
\end{figure}

The effects of the time gating on the suppression of background can be illustrated by measuring the purity relative to the 6.25\ns window as a function of the gating window. The purity is determined using the procedure described in the next section, with hits that cannot be assigned to signal tracks counted as background. Data are taken by applying different gating windows around the expected time-of-arrival of Cherenkov photons to evaluate the signal efficiency and the background rejection. The signal efficiency is found to be independent of the gating window within uncertainties, whereas the background level in \richtwo increases by up to 25\% when the nanosecond-level timing selection is not applied. This is due to the amount of material upstream of \richtwo, leading to a larger amount of secondary particles and it is shown in Fig.~\ref{fig:richtimingBackground}. The adopted 6.25\ns gating window therefore provides efficient background suppression with no measurable loss of Cherenkov-photon signal.

Due to the timing calibration and the optimisation of the detector working point, the DCR is maintained below 1~\khz/\cma, while the probability of observing a SIN pulse during physics operation is approximately $10^{-3}$ in the most affected channels. Both background contributions are therefore negligible with respect to the Cherenkov-photon signal rate.

\section{Detector calibration and performance}
\label{sec:performance}
Two complementary approaches are used to calibrate the \rich detectors, assess their performance, and monitor their stability throughout Run~3. The refractive-index calibration and the determination of the single-photon Cherenkov-angle resolution are performed using tracks with momentum greater than 30\gevc, for which the Cherenkov angle is close to its saturation value (the asymptotic angle as the particle speed approaches $c$) and therefore largely independent of the particle species. The photon yield and the hadron identification performance are instead determined by using control samples of particles that can be identified using purely kinematic constraints, \ie without relying on information from the \rich detectors and therefore avoiding any bias in the performance determination. Samples of charged pions and kaons are obtained from the decay products of the $\Dz$ meson in the $\Dstarp \to \Dz (\to \Km \pip) \pip$ decay chain.\footnote{The inclusion of charge-conjugate processes is implied throughout.} Samples of protons are obtained from $\Lambdares
\to \proton \pim$ decays. 

The calibration and performance-evaluation procedures closely follow those used in previous \lhcb \rich performance studies~\cite{LHCb-DP-2012-003,Calabrese:2022eju}, with several refinements introduced for Run~3. The quantities used to characterise the detector performance are the refractive-index stability, the single-photon Cherenkov-angle resolution, the photon yield, and the charged-hadron identification efficiencies.

\subsection{Refractive index calibration and single-photon resolution}
\label{sec:refIndexCal}

The difference between the reconstructed and expected Cherenkov angles is used both to calibrate the refractive index of the radiator and to determine the single-photon Cherenkov-angle resolution. Correctly associated photons produce a peak centred around zero, while photons originating from unrelated tracks or detector backgrounds contribute to a smooth underlying distribution~\cite{LHCb-DP-2012-003, Calabrese:2022eju}. The residual distribution is fitted with an asymmetric Gaussian function to describe the signal component and a second-order polynomial to model the background. The position of the Gaussian peak provides the refractive-index correction, while its width defines the single-photon resolution.

Continuous monitoring of the relative variation of these parameters is important to assess the interdependence between the response of the \rich detectors and the other \lhcb subsystems. These measurements also depend on the input from the tracking system and the relative spatial alignment between \lhcb sub-detectors. 

\begin{figure}[h!]
    \centering
    \includegraphics[width=0.5\columnwidth]{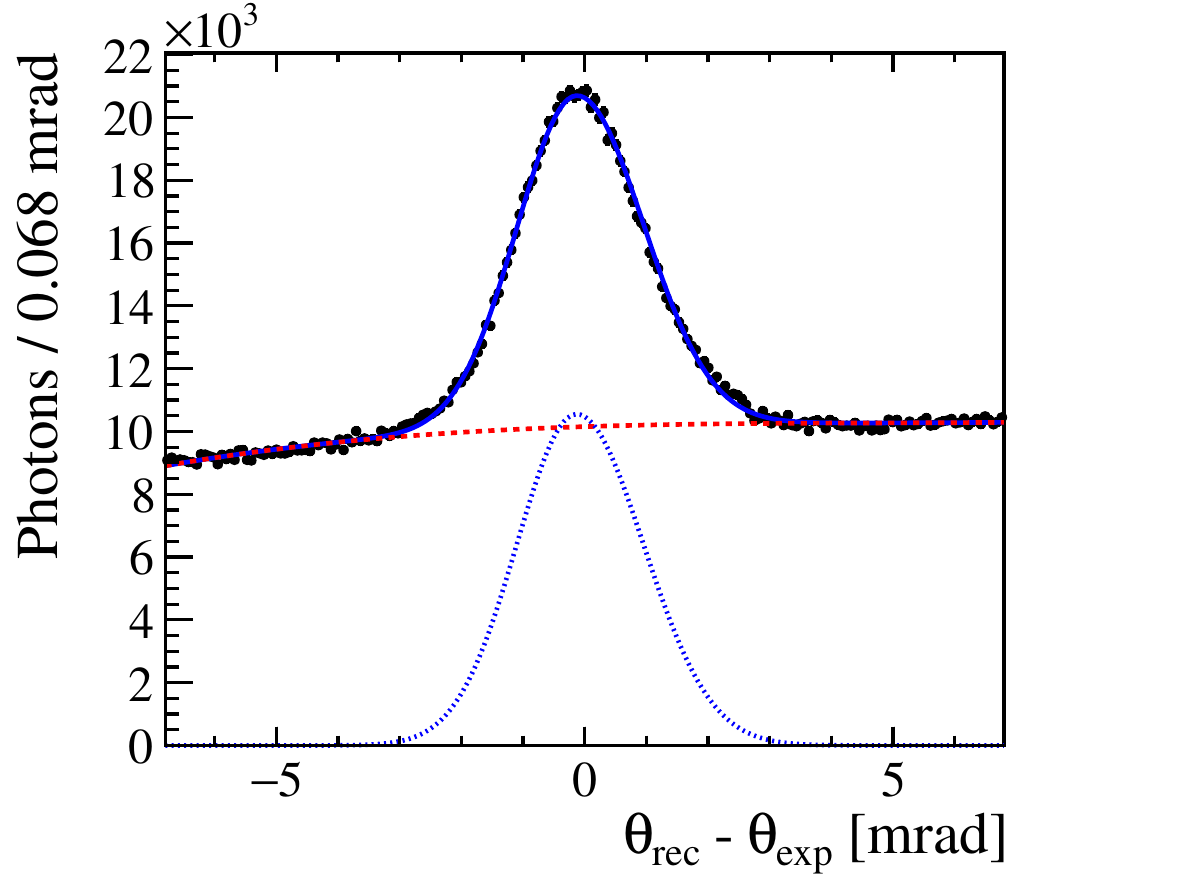}\put(-180,120){\richone}\hfill
    \includegraphics[width=0.5\columnwidth]{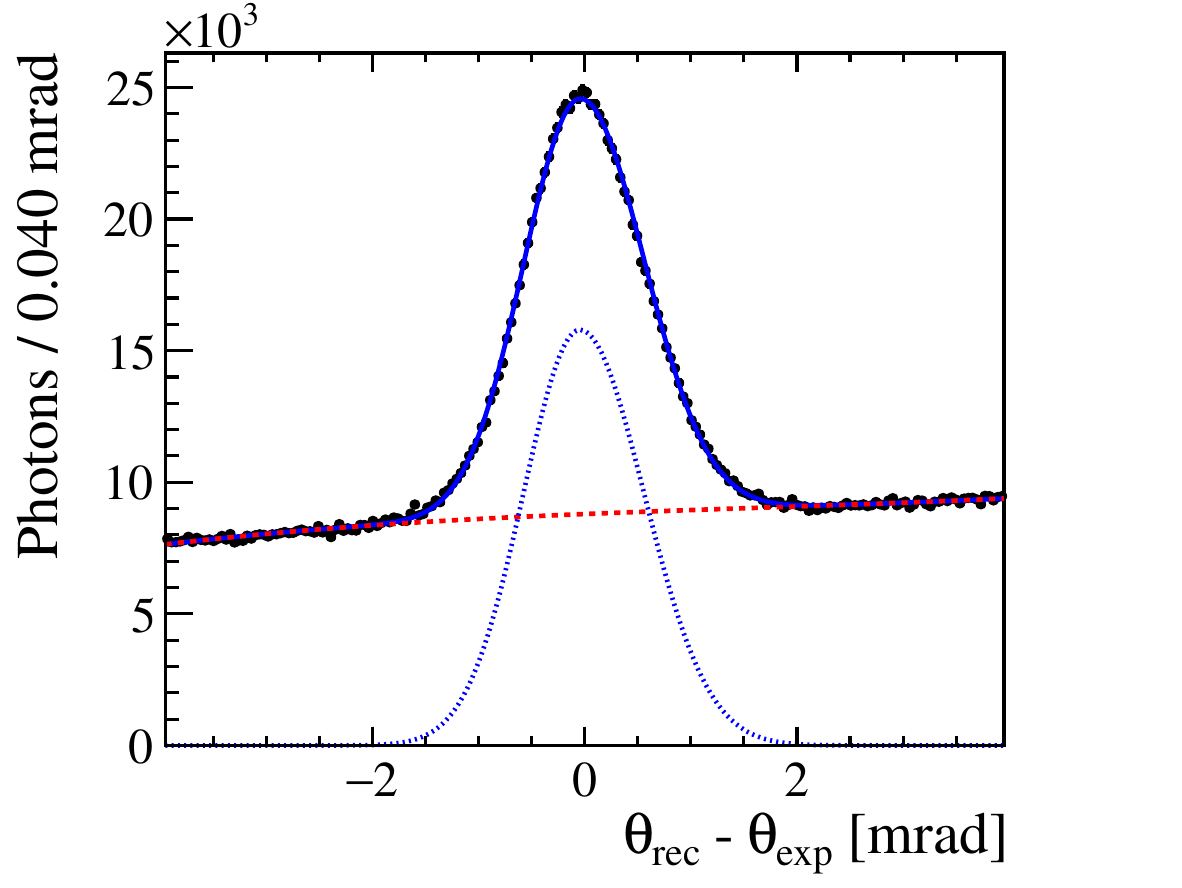}\put(-180,120){\richtwo}
    \caption{Single-photon resolutions for tracks with momentum larger than 30\gevc.}
    \label{fig:resolutions}
\end{figure}

The optimal single-photon resolution is obtained by aligning the photon-detector enclosures and then performing online mirror alignment~\cite{LHCB-FIGURE-2026-006} to minimise the width of the Cherenkov angle residual distribution. A representative example of the resolution measurement is shown in Fig.~\ref{fig:resolutions}. These combined alignment procedures improve the single-photon resolution by up to 20\% with respect to the uncorrected detector geometry. 

The benchmark single-photon resolutions for high-momentum tracks are 1.03\mrad and 0.57\mrad for \richone and \richtwo, where the statistical uncertainty is negligible. Relative to Run~2, the \richone resolution improves by approximately a factor of 1.7, while the \richtwo resolution improves by about 10\%. The systematic uncertainty is estimated by making different assumptions on the parametrisation of the background, resulting in resolutions of $1.028\pm0.034$\mrad for \richone and $0.568\pm0.024$\mrad for \richtwo. The measured resolution is consistent with the simulation for \richtwo. For \richone, the measured resolution is about 20\% larger than the simulated value, indicating worse resolution in data, a discrepancy observed also in the previous generation of the \richone detector~\cite{Calabrese:2022eju}. 

\begin{figure}[tb]
  \begin{center}
    \includegraphics[width=0.45\columnwidth]{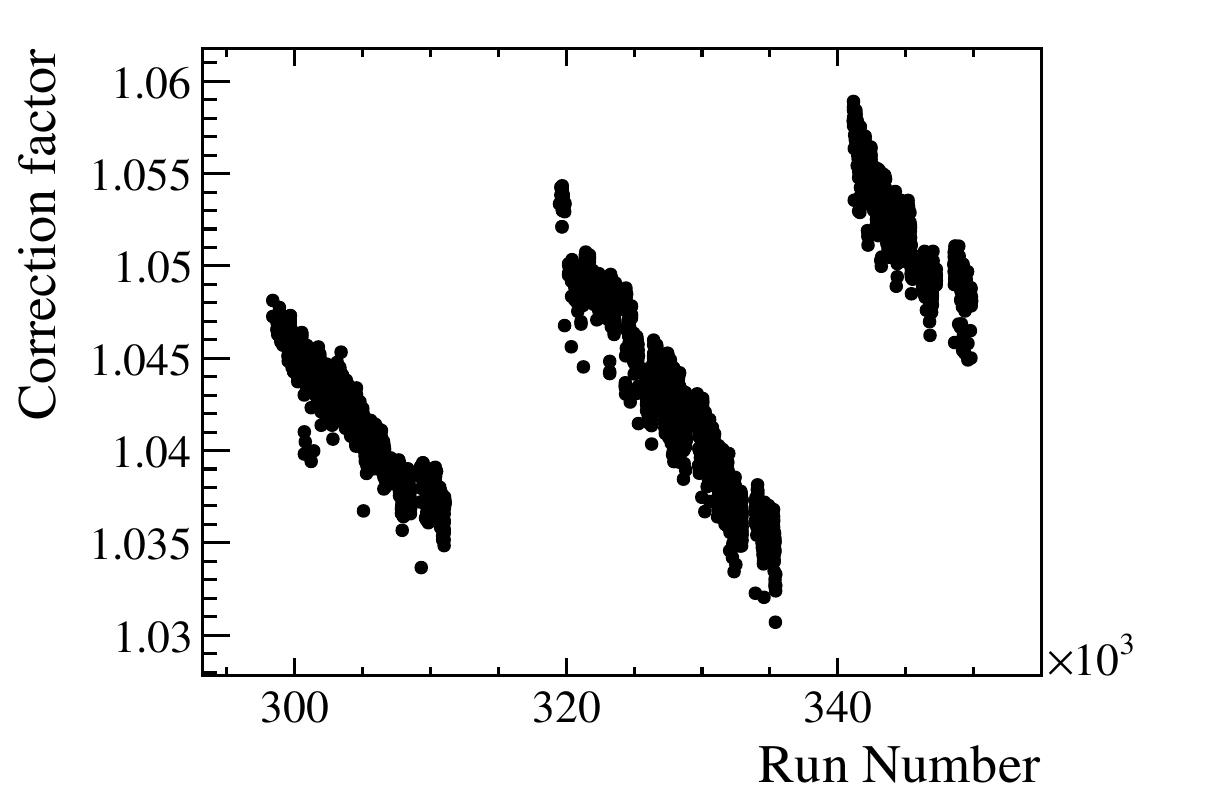}\put(-160,110){\richone}\hfill
    \includegraphics[width=0.45\columnwidth]{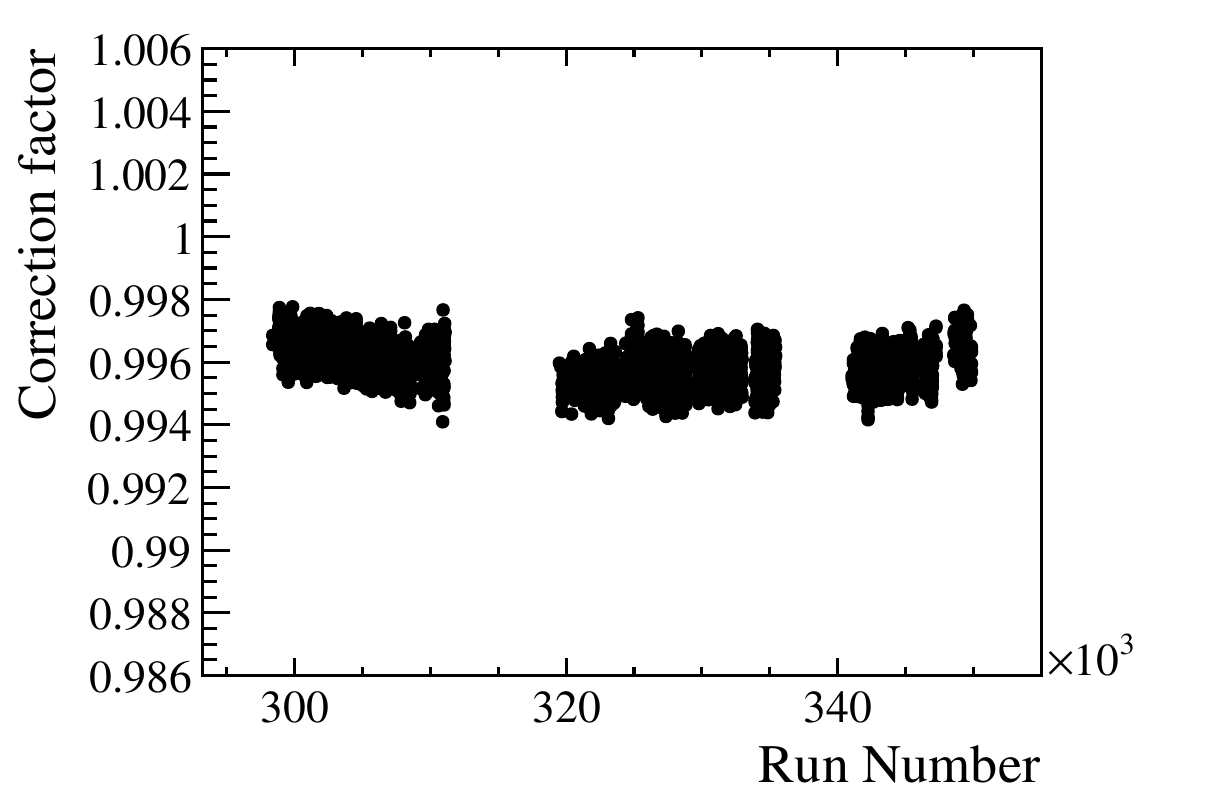}\put(-160,110){\richtwo}
    \vspace*{-0.5cm}
  \end{center}
  \caption{Trends of the correction factors for the refractive index of the gas radiators as a function of the run number throughout 2024, 2025 and 2026. Runs taken during commissioning periods are excluded because they are unrepresentative of physics data taking. The larger intervals between datapoints correspond to commissioning runs between physics production data-taking.}
  \label{fig:scaleFactors}
\end{figure}

The correction factors to the central values of the refractive indices are monitored run-by-run concurrently with data taking. The results for the physics production data-taking years are shown in Fig.~\ref{fig:scaleFactors}. Runs with at least $2\cdot10^5$ signal events are analysed to ensure a relative statistical uncertainty below 1\% on each correction factor. The time-range includes runs taken at different instantaneous luminosity values as well as runs with other collision systems such as proton-gas collisions (where different gases are injected into the SMOG2 cell, a gas-target storage cell upstream of the interaction point~\cite{LHCb-TDR-020}) and ion physics runs, such as PbPb, pO, OO, NeNe collisions. The observed variations in \richone are attributed to a small air intake into the \cfourften radiator volume, corresponding to a contamination rate below one percent per month. While this is corrected in the reconstruction software, periodic gas cleaning procedures are performed during the Year-End Technical Stop to recover the purity of the radiator. The \cffour purity in \richtwo is very stable. 

\begin{figure}[tb]
  \begin{center}
    \includegraphics[width=0.45\columnwidth]{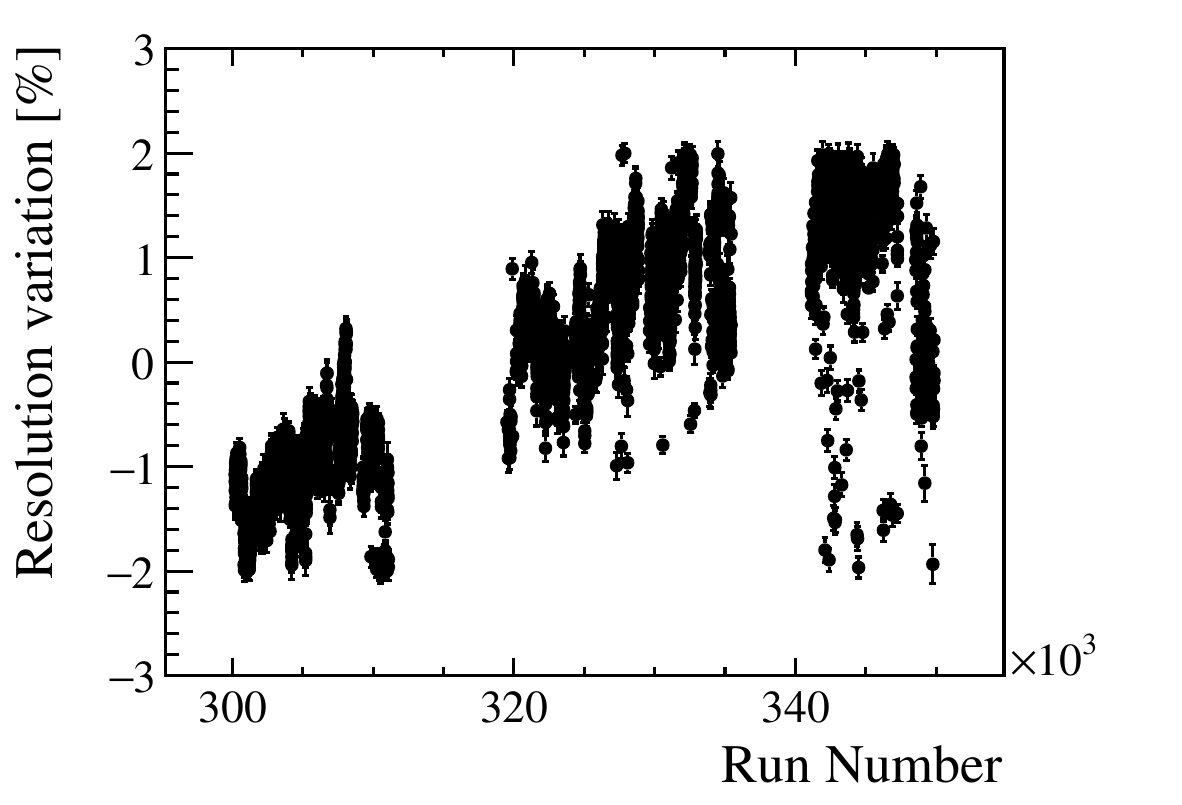}\put(-170,115){\richone}\hfill
    \includegraphics[width=0.45\columnwidth]{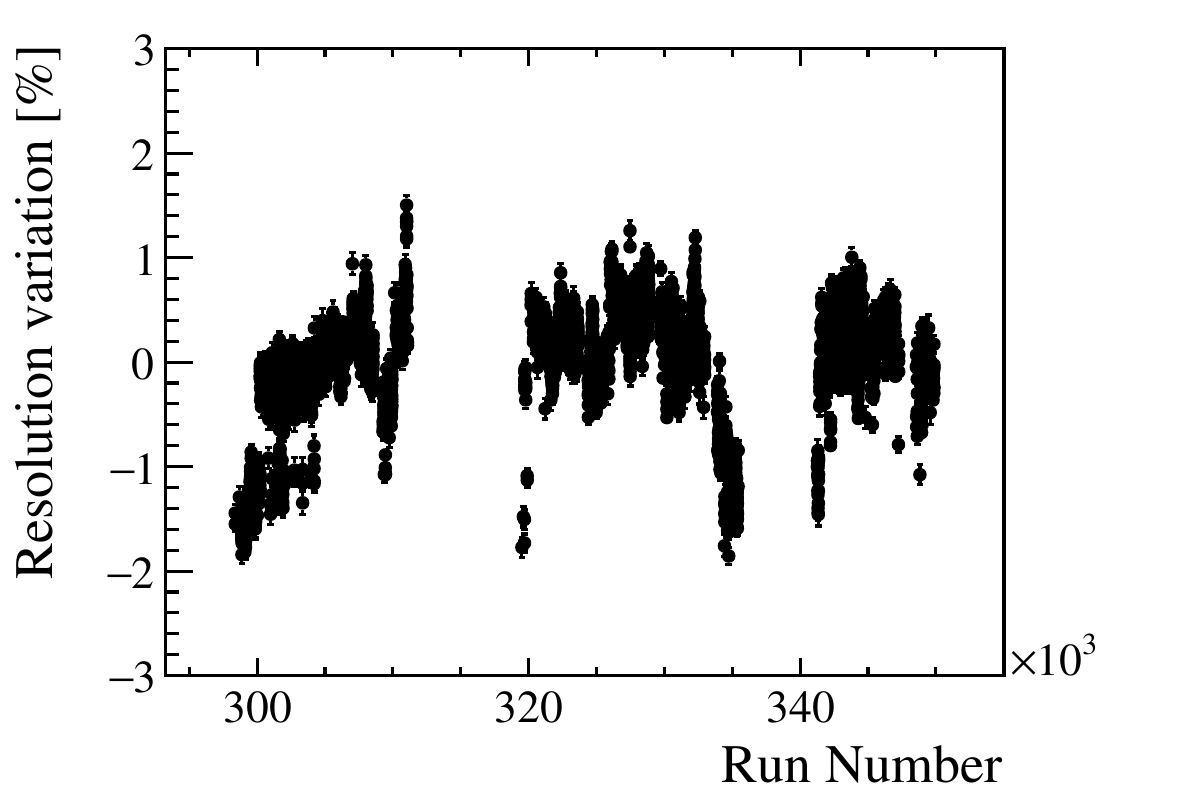}\put(-170,115){\richtwo}
    \vspace*{-0.5cm}
  \end{center}
  \caption{Trends of the relative variation of the Cherenkov angle resolutions as a function of the run number throughout 2024, 2025 and 2026. Runs taken during commissioning periods are excluded because they are unrepresentative of physics data taking. The larger intervals between datapoints correspond to commissioning runs between physics production data-taking.}
  \label{fig:resTrends}
\end{figure}

Cherenkov angle resolutions are also monitored per run during data taking. The results for the same time period described above are shown in Fig.~\ref{fig:resTrends}. As before, runs with at least $2\cdot10^5$ signal events are considered. Despite the variety of data-taking conditions, no significant drift is observed throughout Run~3 that could affect the hadron identification performance. 

\begin{figure}[h!]
    \centering
    \includegraphics[width=0.5\columnwidth]{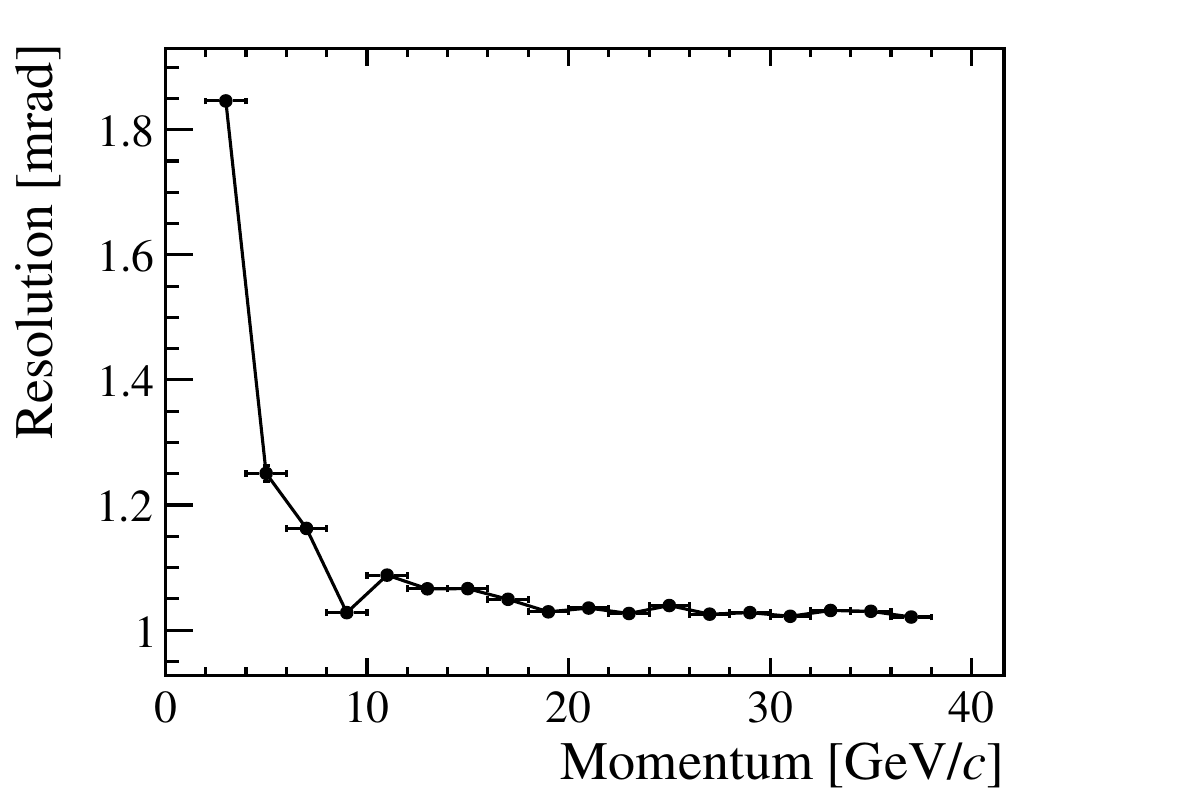}\put(-100,110){\richone}\hfill\includegraphics[width=0.5\columnwidth]{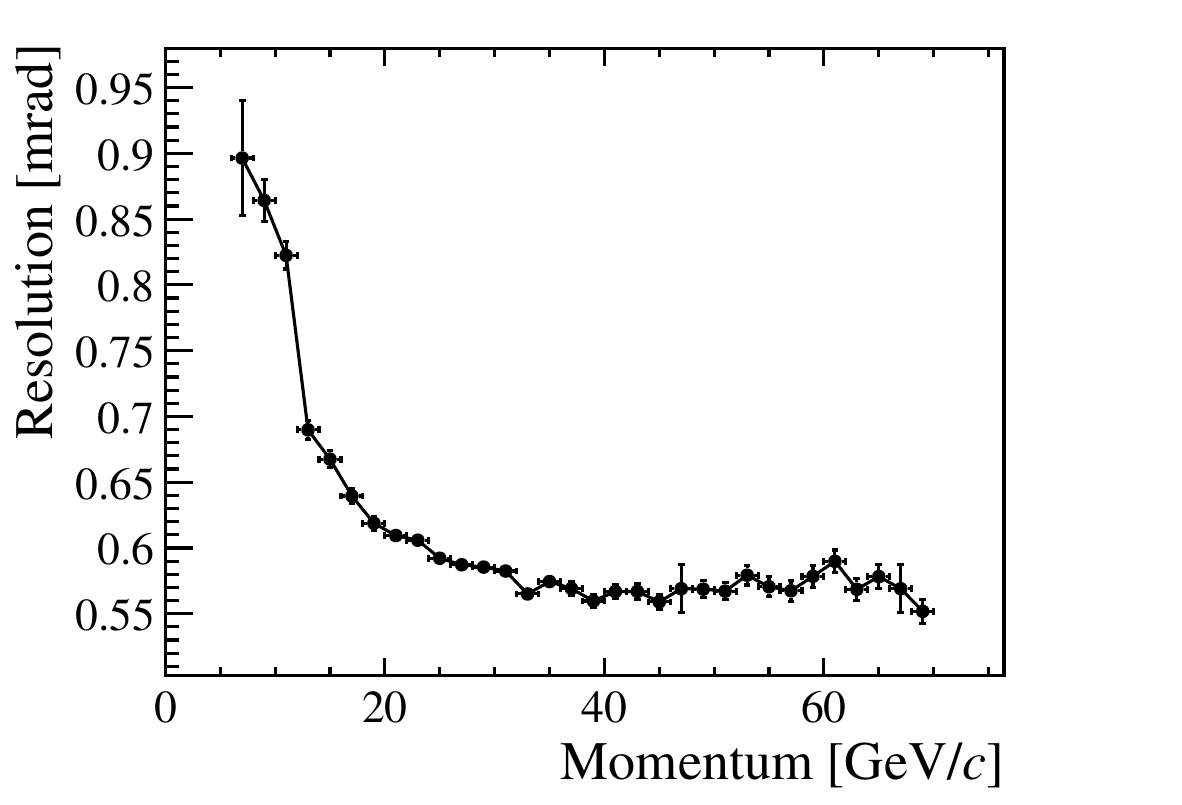}\put(-100,110){\richtwo}
    \caption{Single-photon resolutions as a function of the pion momentum.}
    \label{fig:resVsMom}
\end{figure}

 A more comprehensive description of the single-photon resolution is given by the evaluation of the momentum dependence of the resolution using tracks identified as pions. For each momentum interval, the Cherenkov-angle residual distribution is fitted using the procedure described above and shown in Fig.~\ref{fig:resVsMom}. The increase at low momenta is due to the dominant uncertainty in the determination of the track trajectory inside the \rich volumes. Above approximately 15\gevc, the tracking contribution becomes of the same order as the other intrinsic \rich contributions, namely the chromatic, emission point and pixel size uncertainties~\cite{LHCb-TDR-014}. 

\subsection{Photon yield}
\label{sec:photonYield}

Given the track multiplicity in the \lhcb acceptance and the geometry of the \rich detectors, Cherenkov rings originating from different charged particles frequently overlap. The determination of the photon yield therefore relies on an accurate association of detected photons to the corresponding tracks. A dedicated reconstruction procedure stores additional information for offline analysis on photons associated with charged hadrons from the calibration decays. Since the particle identity is determined from purely kinematic constraints, requirements can be imposed on the consistency between the detected photons and the expected Cherenkov angle for the corresponding mass hypothesis.

\begin{figure}[tb]
    \centering
    \includegraphics[width=0.45\columnwidth]{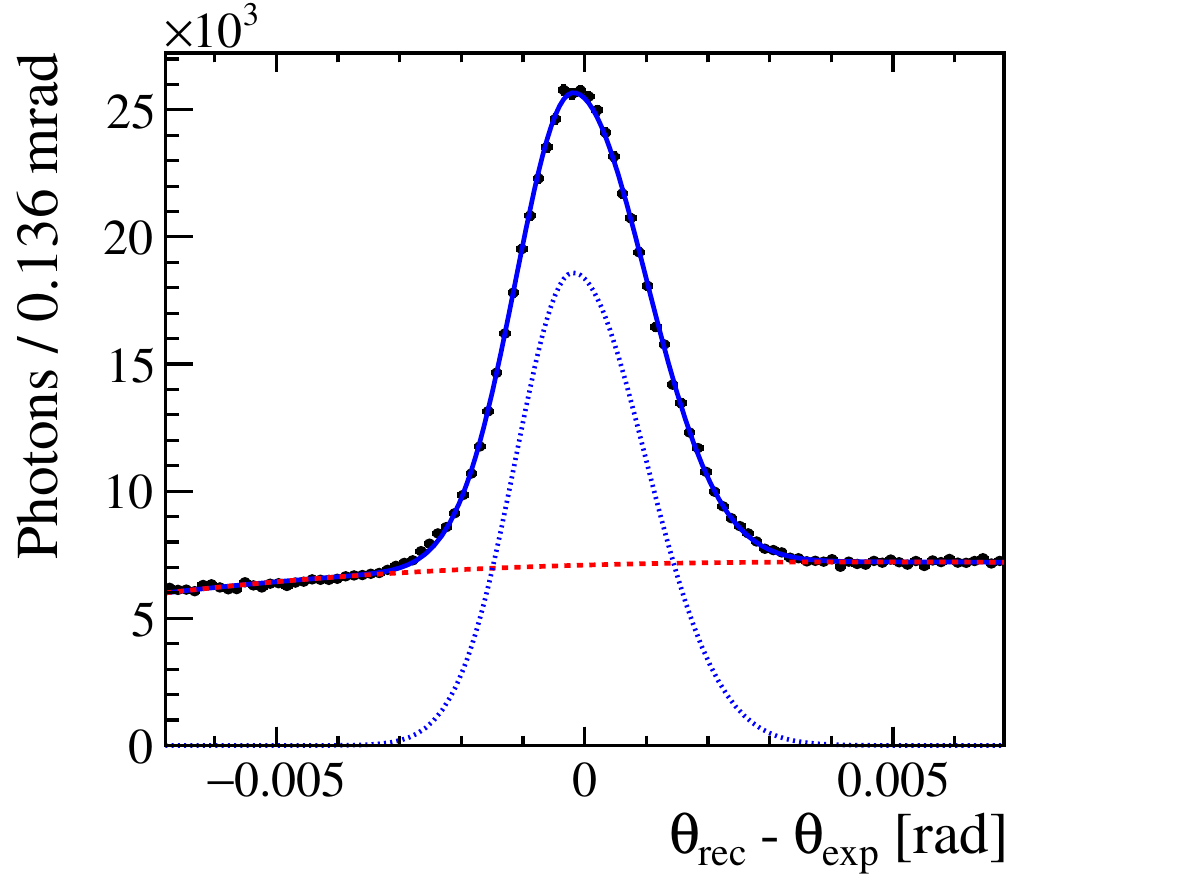}\put(-160,110){\richone}   \includegraphics[width=0.45\columnwidth]{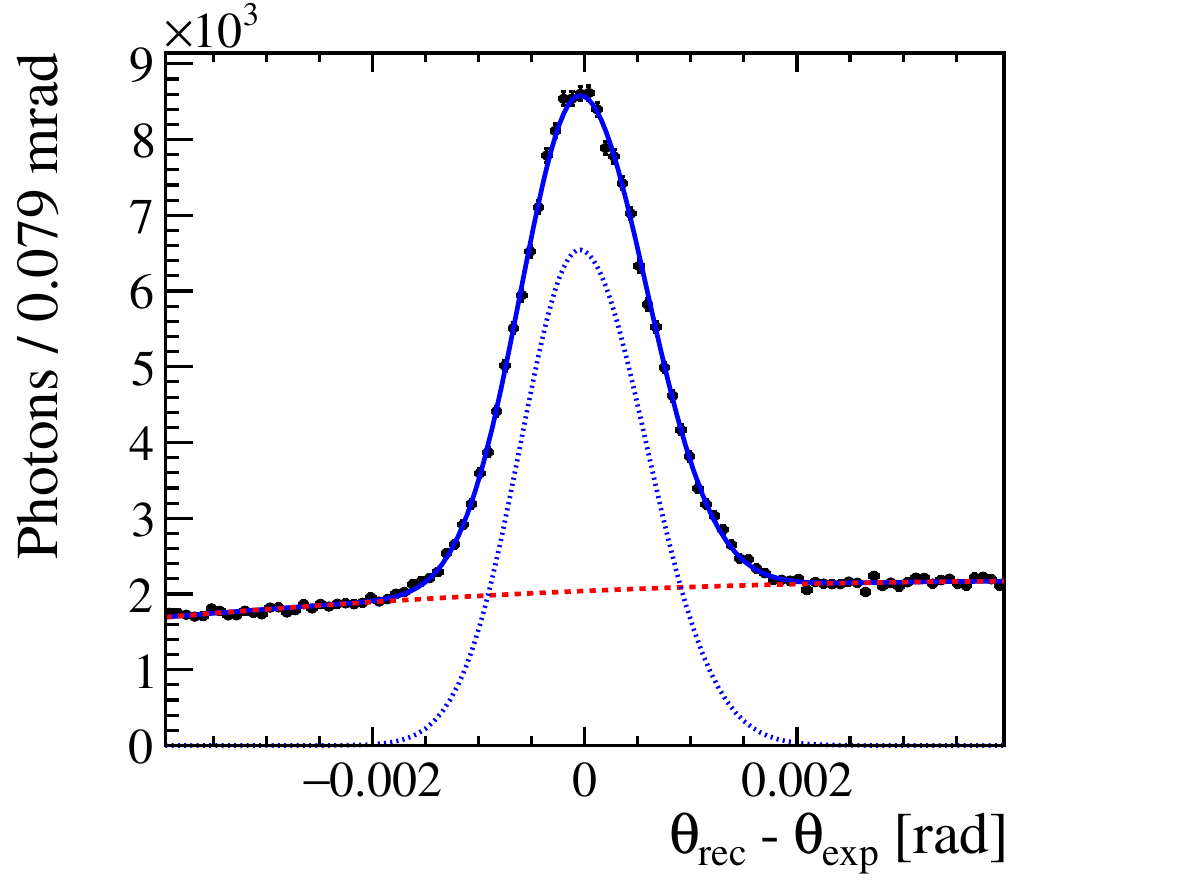}\put(-160,110){\richtwo}
    \caption{Distributions of the Cherenkov-angle residuals used to determine the photon yield. The signal-to-background ratio is significantly improved with respect to the samples used for the resolution determination, allowing a robust extraction of the photon yield after the background subtraction procedure described in the text.}
    \label{fig:deltaThetaCkvYield}
\end{figure}

Pions from the \Dz meson in the $\Dstarp \to \Dz (\to \Km \pip) \pip$ decay mode are used to measure the photon yield. The photon yield benchmark is defined at saturation, \ie for pions above 10\gevc and 30\gevc for \richone and \richtwo, respectively. Tracks must satisfy minimal quality criteria and lie within the acceptance of the \rich detectors. Due to the different acceptance and occupancy distributions of \richone and \richtwo, the criteria for isolation of low multiplicity events differ between the two detectors. For \richone, ambiguities in the photon–track association are limited by requiring each fired pixel to be compatible with at most 10 tracks, while allowing up to 10 photon candidates per track to exceed this ambiguity threshold. For \richtwo, the corresponding requirements are four tracks and two photons. These requirements retain approximately 9\% and 6\% of the candidate events in \richone and \richtwo, respectively. The resulting samples have substantially higher purity than those used for the resolution determination, reducing the sensitivity of the measurement to the chosen background parametrisation. A fit to the Cherenkov-angle residual distributions, shown in Fig.~\ref{fig:deltaThetaCkvYield}, is performed in order to classify the photons as signal or background. The composite model is given by an asymmetric Gaussian for the signal and a Bernstein third-degree polynomial for the background.

\begin{figure}[tb]
    \centering
    \includegraphics[width=0.45\columnwidth]{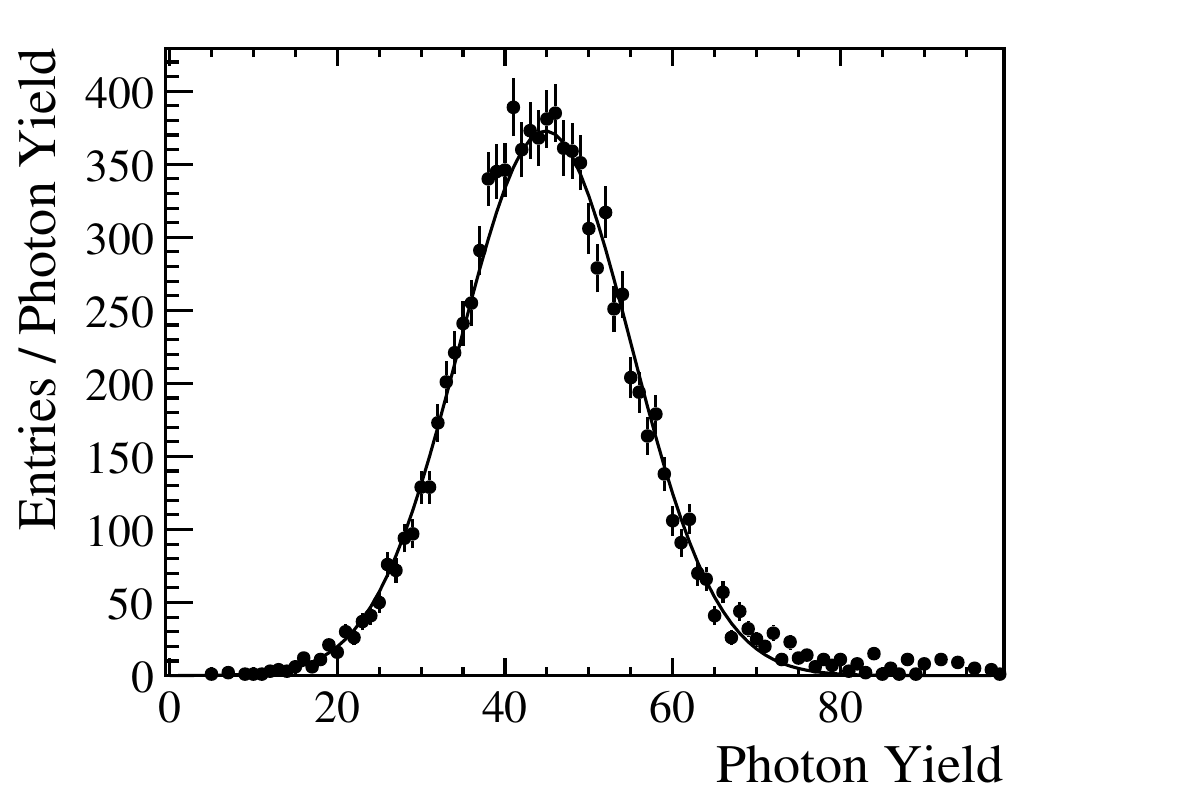}  \put(-165,110){\richone} \includegraphics[width=0.45\columnwidth]{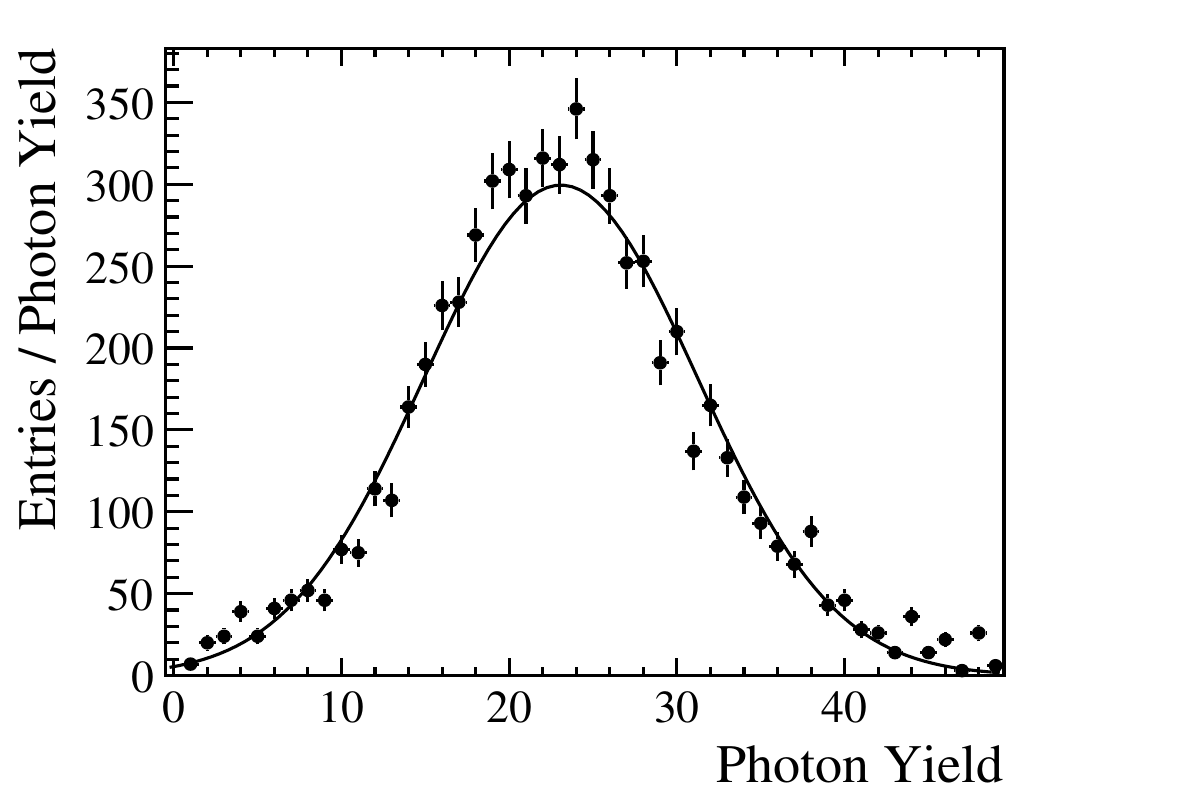}\put(-165,110){\richtwo}
    \caption{Distributions of the number of Cherenkov photons per track unambiguously associated with that track. The curves show Gaussian fits to the photon-yield distributions. For \richone the mean and standard deviation are $44.83 \pm 0.11$ and $10.24 \pm 0.08$. For \richtwo the corresponding numbers are $23.08 \pm 0.11$ and $8.16 \pm 0.09$.}
    \label{fig:photonYield}
\end{figure}

The per-photon signal probabilities obtained from this fit are used to populate the distribution of the number of signal photons detected for each track shown in Fig.~\ref{fig:photonYield}. A fit using a Gaussian probability density function is performed to obtain a mean photon yield of $44.83 \pm 0.11$ and $23.08 \pm 0.11$ for \richone and \richtwo, respectively. The systematic uncertainty associated with the event-selection procedure is evaluated by varying the ambiguity requirements and repeating the full analysis chain. The largest variation with respect to the nominal result is observed when changing the maximum number of tracks allowed to share photons with the track under study. Including these systematic uncertainties, the photon yields are $44.8 \pm 3.1$ and $23.1 \pm 1.3$ for \richone and \richtwo, respectively, consistent with simulation expectations within uncertainties. %

\subsection{Cherenkov angle separation}
\label{sec:angles}

Samples of pions, kaons and protons selected from $\Dstarp \to \Dz (\to \Km \pip)\pip$ and $\Lambda \to p\pi^-$ decays are used to study the separation of the reconstructed Cherenkov-angle distributions for the different charged-hadron species.

\begin{figure}[h!]
    \centering
    \includegraphics[width=0.45\columnwidth]{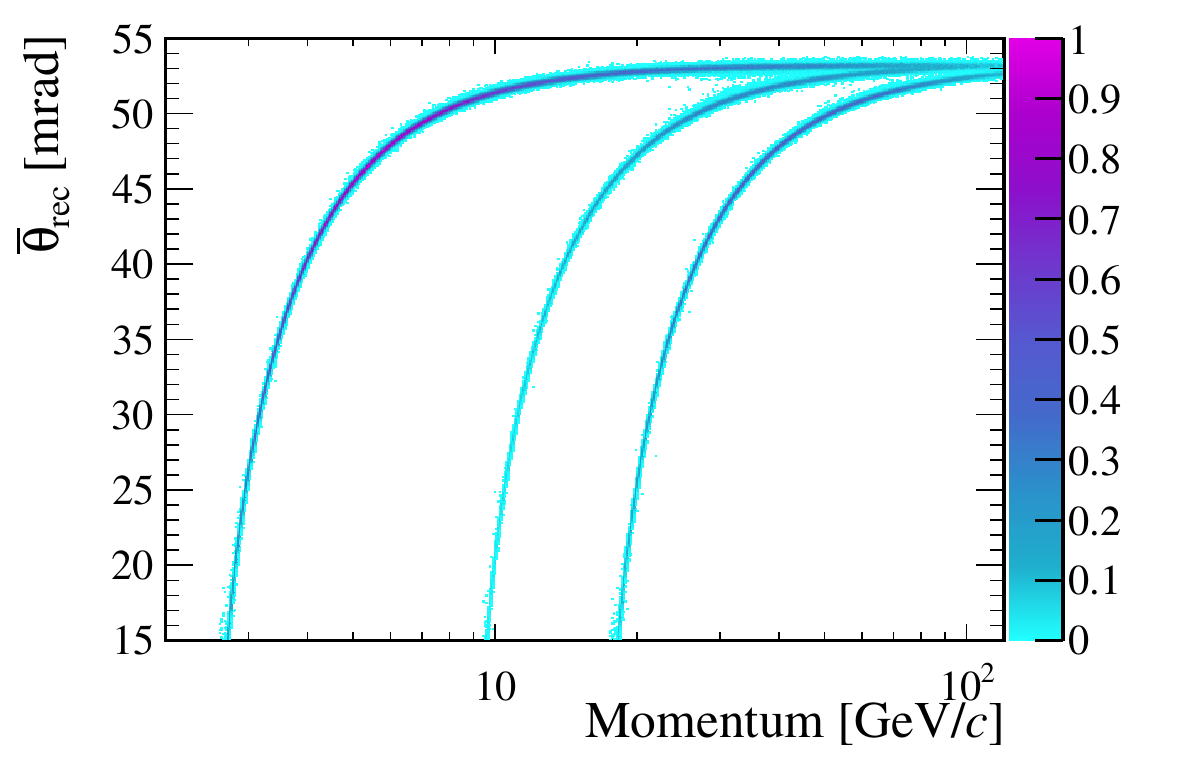}\put(-170,110){\richone}   \includegraphics[width=0.45\columnwidth]{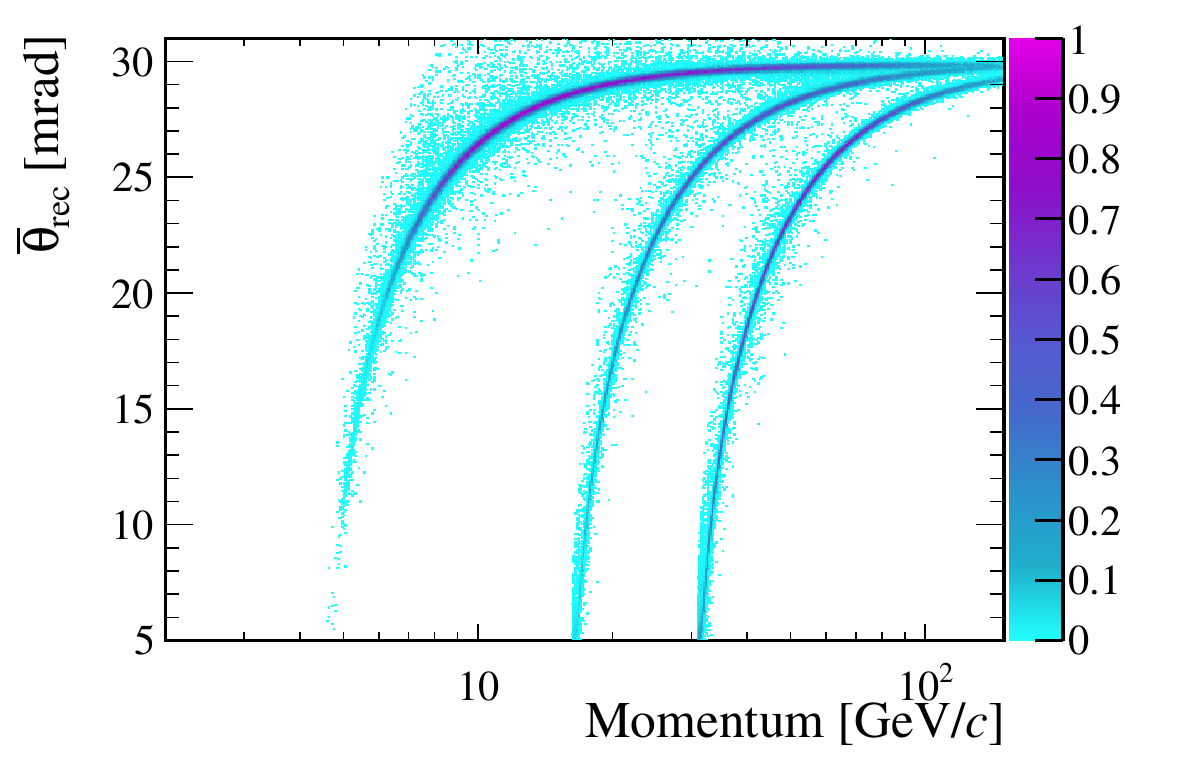}\put(-170,110){\richtwo}
    \caption{The weighted-average reconstructed Cherenkov-angle distributions for pions, kaons and protons in (a) \richone and (b) \richtwo. The separation between these distributions determines the momentum regions over which charged-hadron identification can be achieved.}
    \label{fig:cherenkovAngles}
\end{figure}

As shown in Fig.~\ref{fig:cherenkovAngles}, \richone provides the largest pion--kaon separation power in the momentum range from approximately 3 to 40\gevc, while \richtwo extends the separation up to about 100\gevc due to the lower value of the refractive index. The larger proton mass results in greater Cherenkov-angle separation at high momentum, extending the momentum range over which proton identification can be achieved. To enhance the separation between species, a background suppression method has been developed in which photon Cherenkov angles are weighted according to the difference between their reconstructed and expected Cherenkov angles. The method employs the same fit to the $\theta_{\mathrm{rec}}-\theta_{\mathrm{exp}}$ residual distribution as shown in Fig.~\ref{fig:resolutions}. The signal and background components of the distribution are fitted and integrated to estimate their respective yields. These yields are used to estimate the probability that a photon originates from the signal component based on its residual, such that photons with residuals close to zero receive the largest weights, while those in regions dominated by background receive little or no weight. The weighted-average Cherenkov angle, $\bar{\theta}_{\mathrm{rec}}$, is then calculated separately for each track and RICH detector using all associated photons and their assigned weights.

The separation of the Cherenkov-angle distributions shown in Fig.~\ref{fig:cherenkovAngles} provides an intuitive illustration of the momentum regions in which the two detectors contribute to charged-hadron identification. The corresponding particle-identification efficiencies and misidentification probabilities are discussed in the following section.

\subsection{Hadron identification}
\label{sec:performance_hadron}

The \rich reconstruction algorithm assigns a mass hypothesis to each track using the pattern of detected Cherenkov photons. A global likelihood is first constructed from the comparison between the observed hit pattern on the photon-detector planes and the pattern expected for all reconstructed tracks crossing the radiators~\cite{FORTY1996167,Forty:684714}. The most likely configuration is determined by iteratively varying the mass hypotheses assigned to each track.

For a given track, particle-identification information is expressed in terms of a delta-log-likelihood (DLL), defined as the difference between the likelihood associated with a specific mass hypothesis and that associated with the pion hypothesis while keeping the remaining event configuration fixed.

The standard figure of merit for \rich performance is the misidentification (misID) probability as a function of the identification (ID) efficiency for charged hadrons. A probe hadron is the charged particle from a calibration decay whose track is tested by the PID selection. Its species is determined from the decay kinematics independently of the RICH PID decision. The ID efficiency and misID probability of a specific PID selection on a probe hadron (pion, kaon, or proton) are evaluated using an unbinned maximum likelihood fit to the invariant-mass distributions of the parent particles in the calibration samples, with each parent mass reconstructed from its decay products. The fitting procedure allows signal candidates to be separated from the remaining background contributions. The fit is performed on two independent data samples: one sample is obtained by requiring the particle of interest to pass the PID selection, the other sample is obtained by requiring the particle to fail the PID selection. The ID efficiency (or misID probability) is determined by computing the ratio $N_\mathrm{pass} / (N_\mathrm{pass} + N_\mathrm{fail})$, where $N_\mathrm{pass}$ ($N_\mathrm{fail}$) is the yield of signal candidates passing (failing) the PID selection. For a given kaon PID selection, the identification efficiency is the fraction of kaons that pass the cut in the kaon control sample, while the pion-to-kaon misidentification probability is the fraction of pions that pass the same cut in the pion control sample. Varying the log-likelihood PID selection from loose to tight gives a curve of misidentification probability (\eg pions identified as kaons) versus correct identification efficiency (\eg kaons identified as kaons).

\begin{figure}
    \centering       \includegraphics[width=0.45\columnwidth]{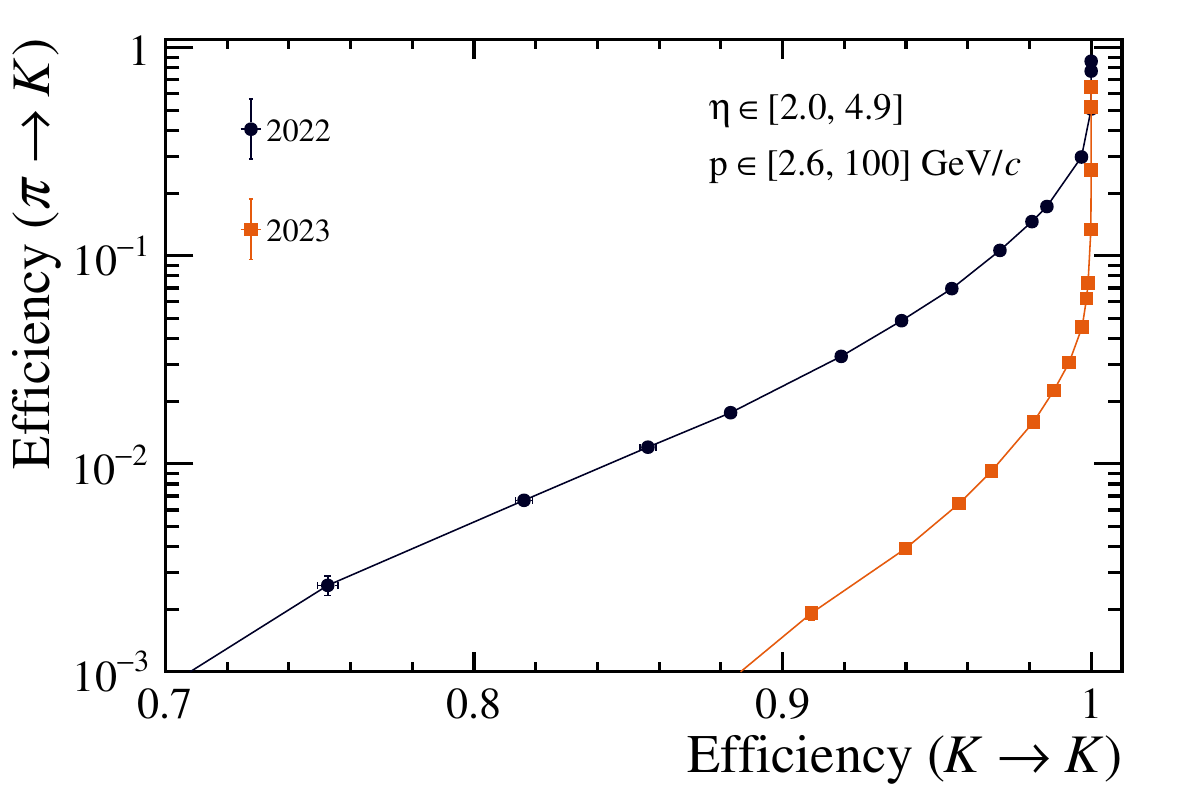} \put(-120,110){(a)}     \includegraphics[width=0.45\columnwidth]{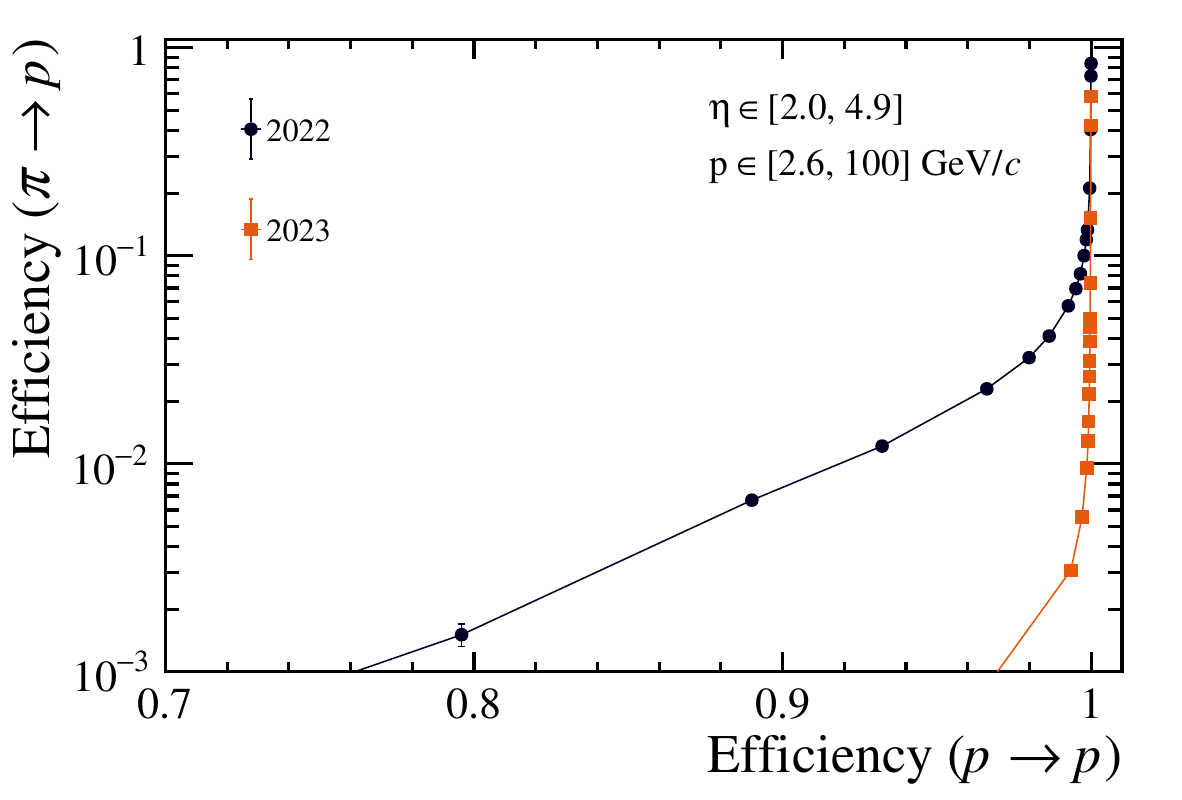}  \put(-120,110){(b)}    \\
    \includegraphics[width=0.45\columnwidth]{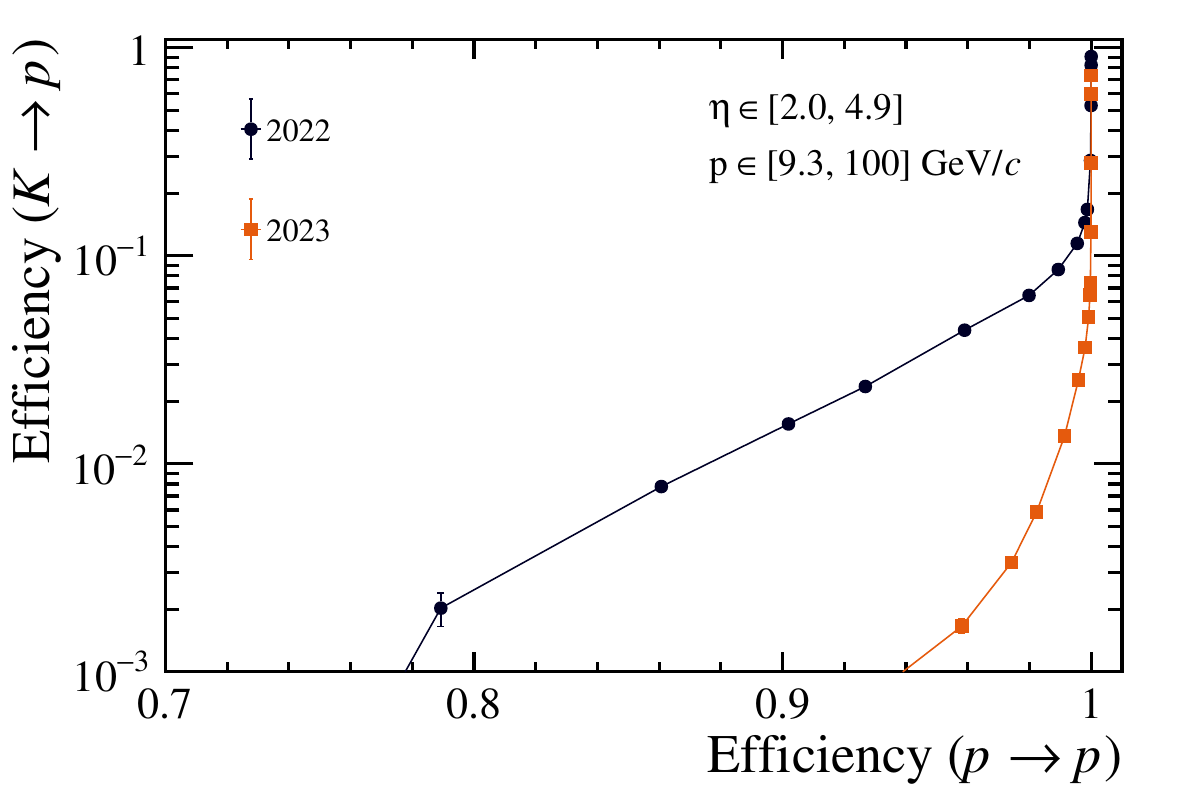}\put(-120,110){(c)}
    \caption{Misidentification probability of (a,b) pions and (c) kaons being classified as (a) kaons and (b,c) protons as a function of the corresponding identification efficiency during the \lhcb commissioning phase. The improved performance in 2023 is due to the reduced acceptance and to a lower background from secondary particles due to the \velo running in a partially-retracted position.}
\label{fig:PID_ROC_years_commissioning}
\end{figure}

The separation power between pions, kaons and protons is evaluated by using the control samples collected by the \lhcb experiment during the data-taking periods from 2022 to 2026 inclusive. The datasets recorded in 2022 and 2023 represent the initial commissioning phase of the upgraded \lhcb experiment. The Vertex Locator (\velo) is the silicon tracking detector surrounding the interaction region~\cite{LHCb-TDR-013}. In 2023, an \lhc vacuum incident deformed the thin side of the aluminium box separating the \velo detector vacuum from the \lhc beam vacuum. The \velo therefore operated in a partially-retracted position. The performance curves evaluated during this commissioning phase are shown in Fig.~\ref{fig:PID_ROC_years_commissioning}. In a given radiator, the Cherenkov threshold is the momentum below which a particle of a given mass emits no Cherenkov light. Below the kaon threshold of approximately 9.3\gevc, the pion veto identifies a kaon by the absence of the Cherenkov light expected from a pion of the same momentum. Below the proton Cherenkov threshold of approximately 17.7\gevc, proton detection is determined through the pion/kaon veto mode. The performance observed during the commissioning period is strongly influenced by the detector configuration. The improved performance measured in 2023 relative to 2022 is primarily due to the operation of the \velo in a partially-retracted position following the vacuum incident, which reduced the acceptance at large pseudorapidities ($\eta=-\ln\tan(\theta/2)$, where $\theta$ is the polar angle to the beam axis) and lowered the flux of secondary particles reaching \richone by approximately 30\%.

\begin{figure}
    \centering
        \includegraphics[width=0.45\columnwidth]{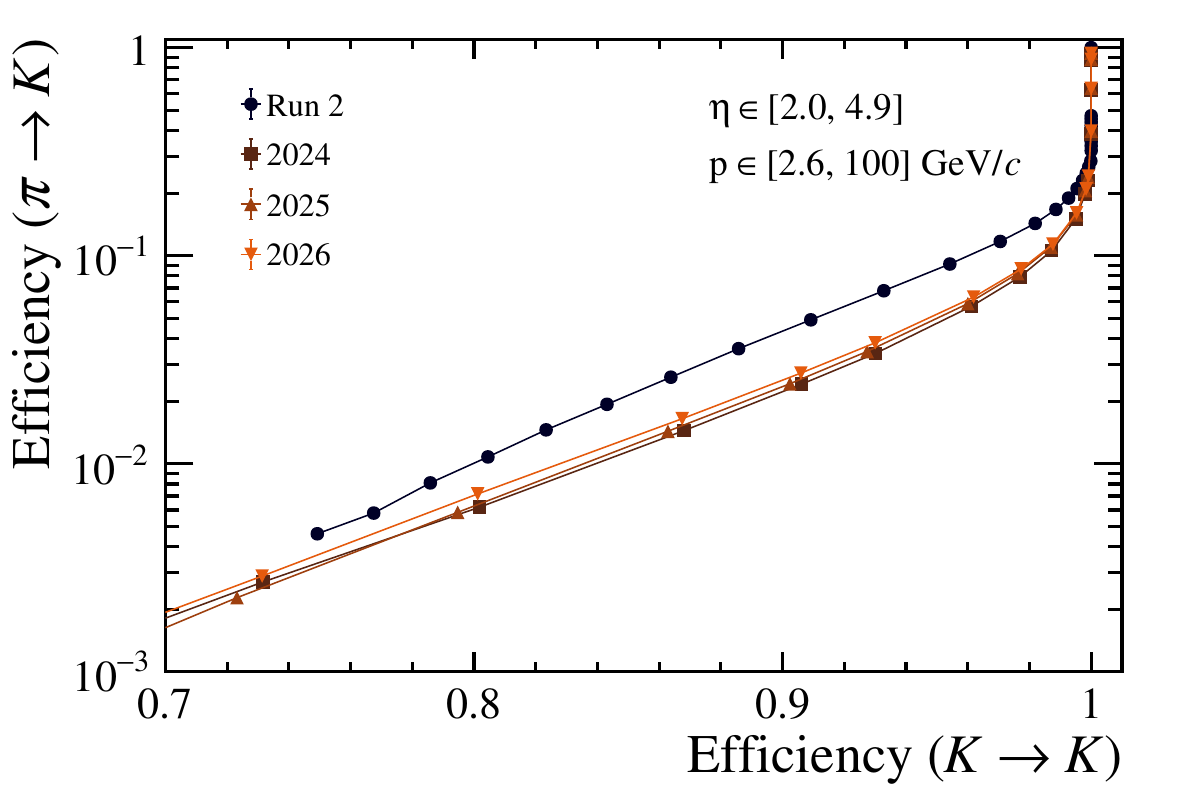}\put(-120,110){(a)}
        \includegraphics[width=0.45\columnwidth]{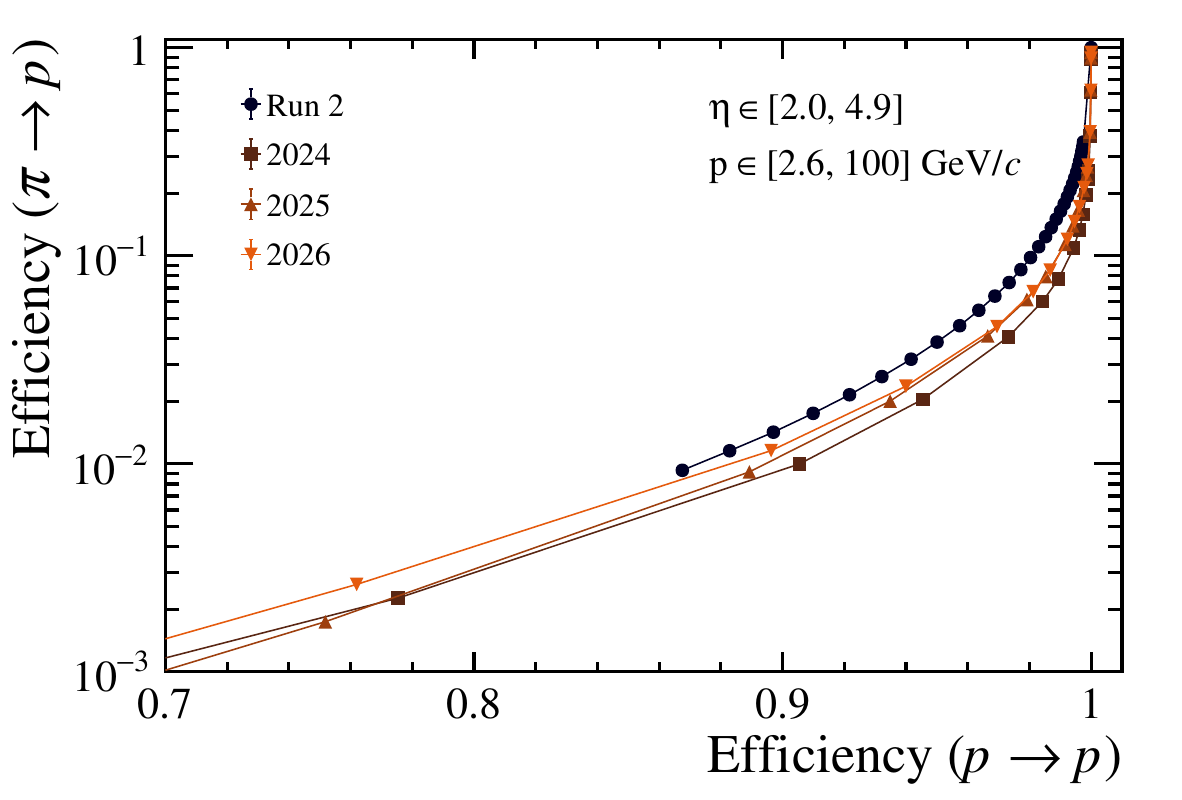}\put(-120,110){(b)}
        \\
        \includegraphics[width=0.45\columnwidth]{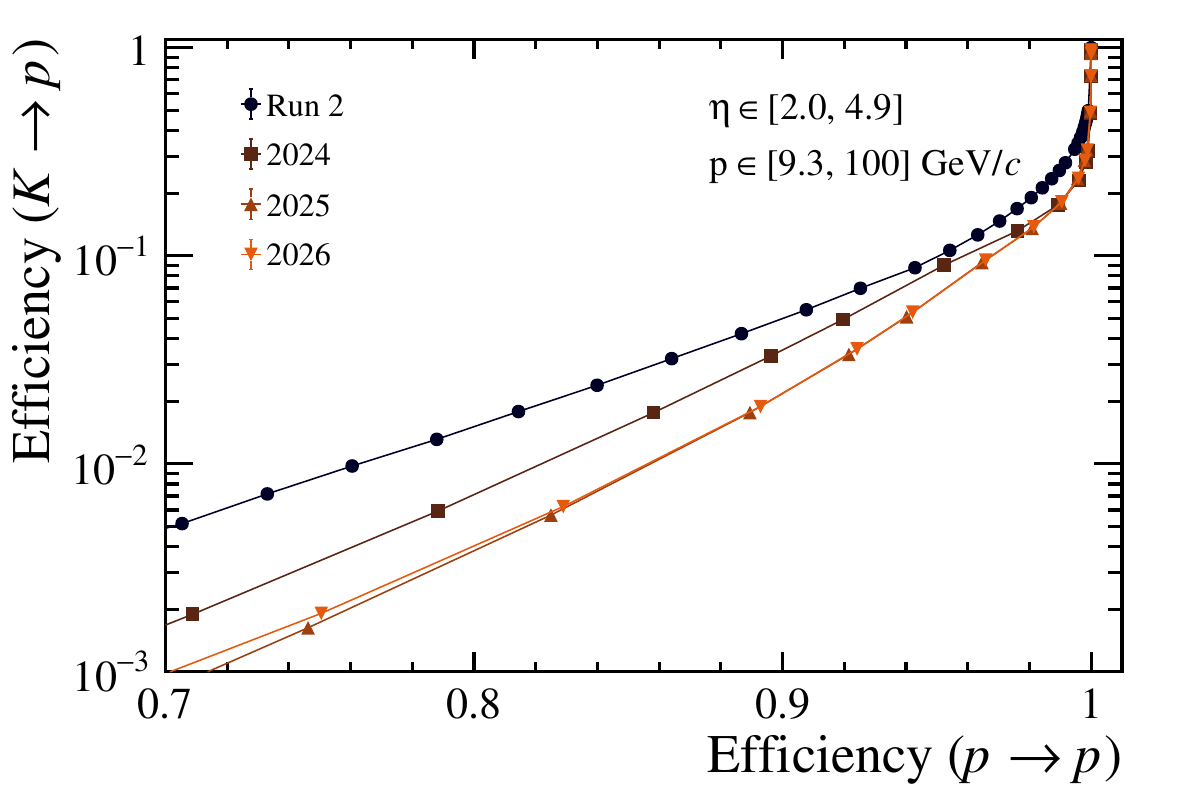}\put(-120,110){(c)}
    \caption{Misidentification probability of (a,b) pions and (c) kaons being classified as (a) kaons and (b,c) protons as a function of the corresponding identification efficiency during the \lhcb physics production phase. The Run~2 curves are overlaid, showing a better overall performance in Run~3 despite the five-fold increase in the instantaneous luminosity.}
    \label{fig:PID_ROC_years}
\end{figure}

Figure~\ref{fig:PID_ROC_years} compares the charged-hadron identification performance achieved during the Run~3 physics-production period with that obtained during Run~2. Despite the five-fold increase in instantaneous luminosity and the substantially higher detector occupancies, the upgraded \rich system achieves improved discrimination between pions, kaons and protons. This improvement is driven by the enhanced single-photon Cherenkov-angle resolution and increased photon yield provided by the upgraded photon-detection system.

\begin{figure}[tb]
  \begin{center}
    \includegraphics[width=0.45\columnwidth]{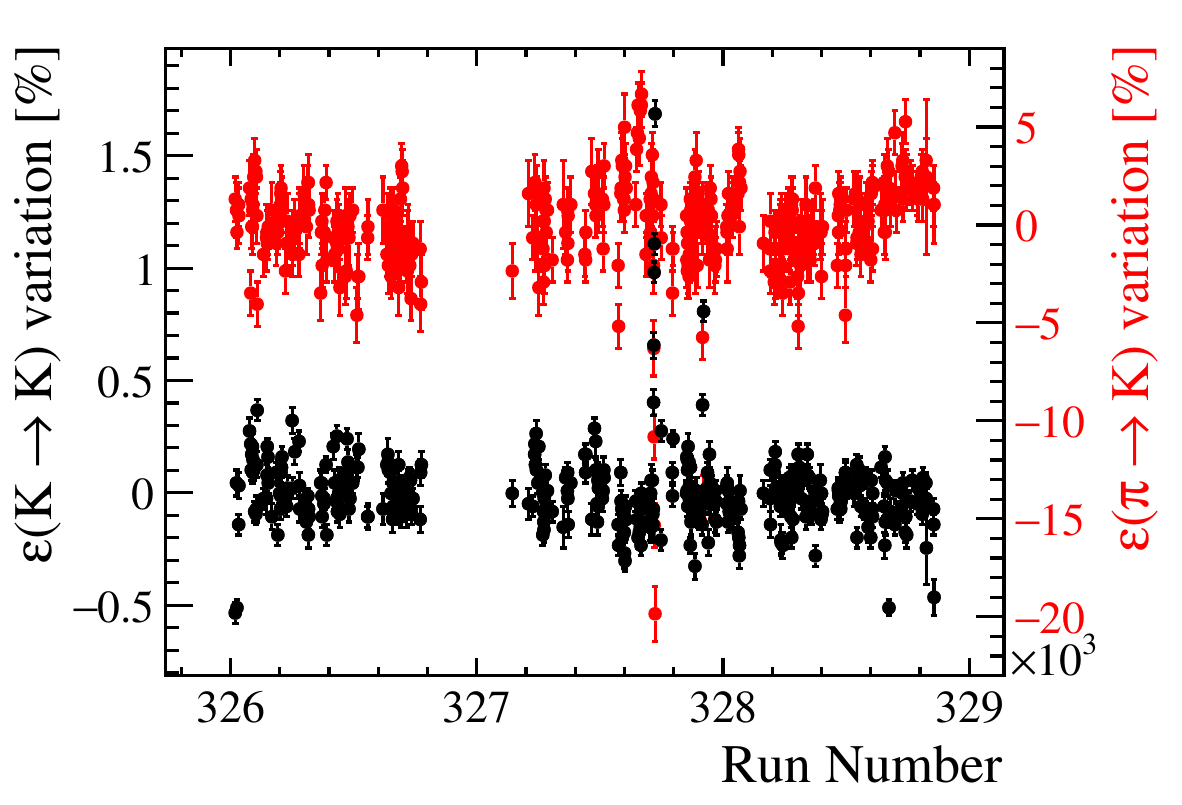}\put(-150,118){(a)}\hfill
    \includegraphics[width=0.45\columnwidth]{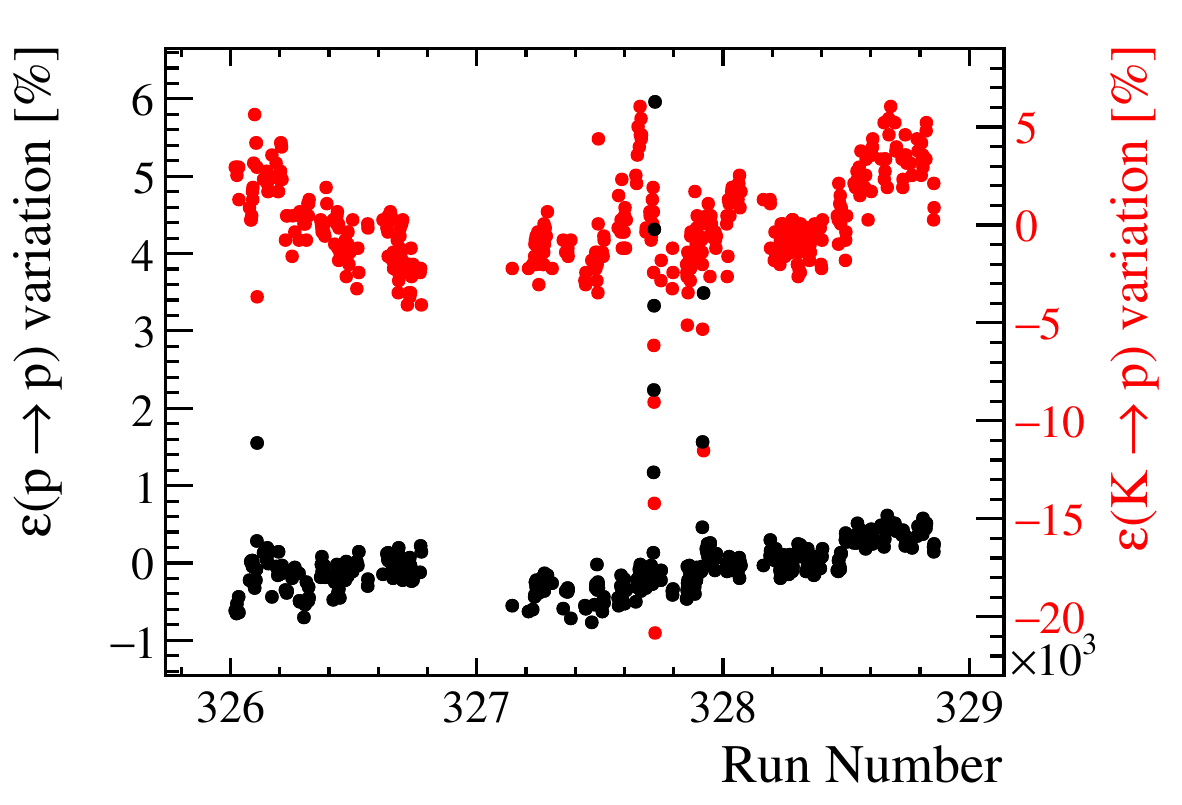}\put(-150,118){(b)}
    \vspace*{-0.5cm}
  \end{center}
  \caption{Trends of the relative variation of the identification efficiency (black) and misidentification probability (red) for (a) \kaon\pion and (b) \proton\kaon discrimination as a function of the run number during the 2025 data-taking year. Runs showing larger variations in ID efficiency and smaller variations in misID probability correspond to lower pile-up values due to the decrease in instantaneous luminosity during long \lhc fills (over 15 hours).}
  \label{fig:pidTrends}
\end{figure}

PID efficiencies are also monitored per run using the same fit model but employing a binned fit. The fit uses the output of the full \lhcb reconstruction sequence and provides results a few hours after data taking. As an example, the results for the 2025 data-taking year, when the tool was implemented, are shown in Fig.~\ref{fig:pidTrends}. Only runs with at least 20,000 signal candidates are fitted, corresponding to about 400 measurements over the course of the year. No significant long-term drift is observed in either the identification efficiency or the misidentification probability.

\begin{figure}
    \centering
        \includegraphics[width=0.45\columnwidth]{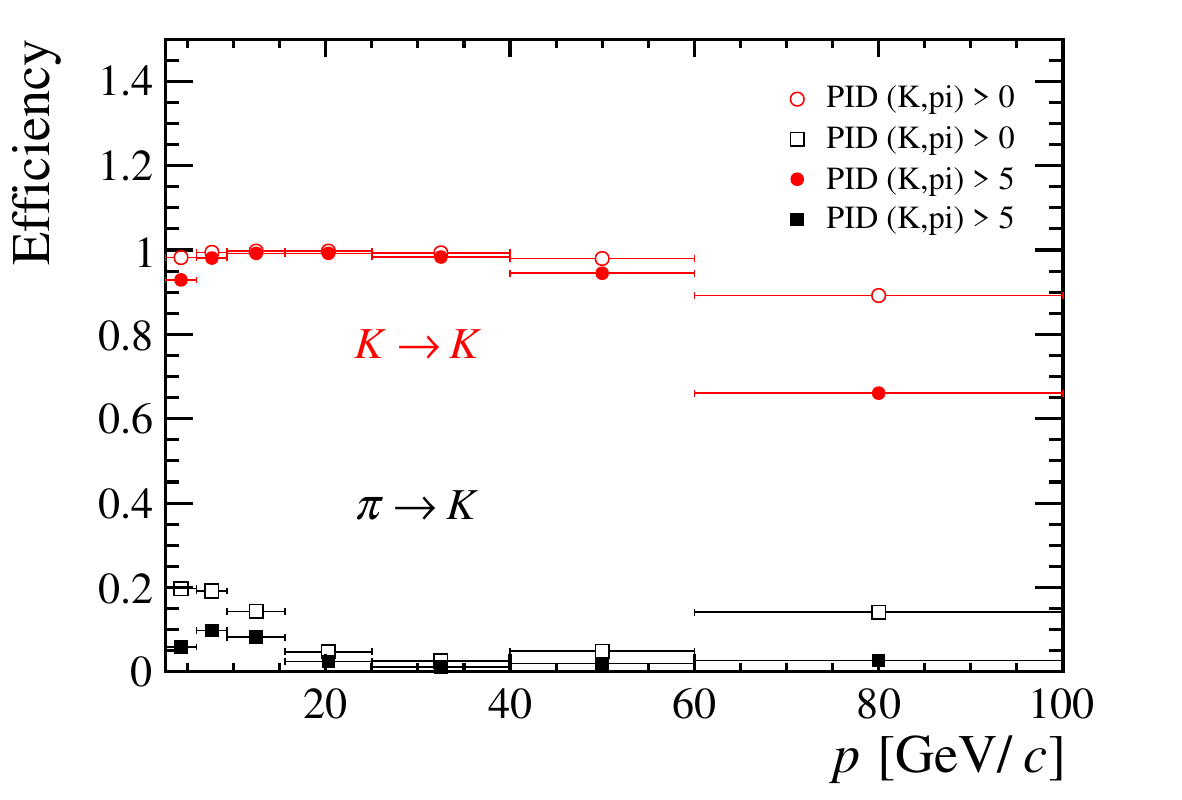}\put(-120,110){(a)}
        \includegraphics[width=0.45\columnwidth]{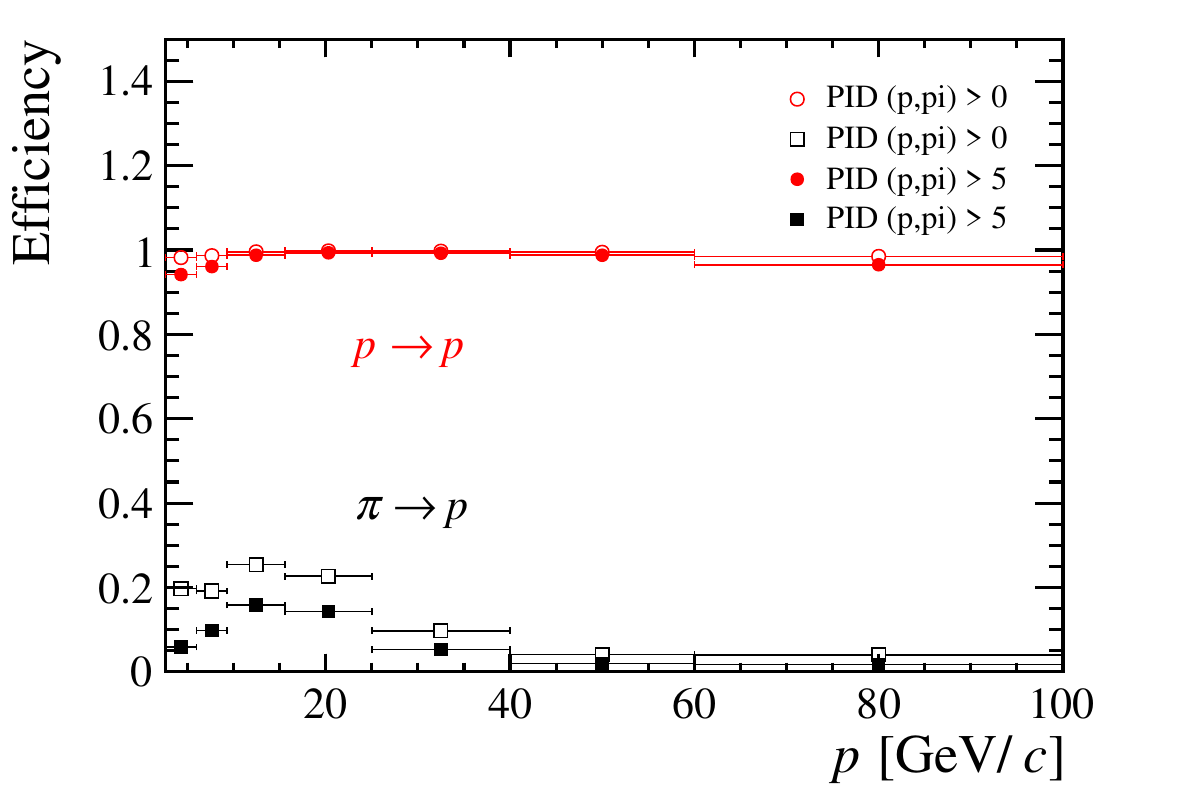}\put(-120,110){(b)}
        \\
        \includegraphics[width=0.45\columnwidth]{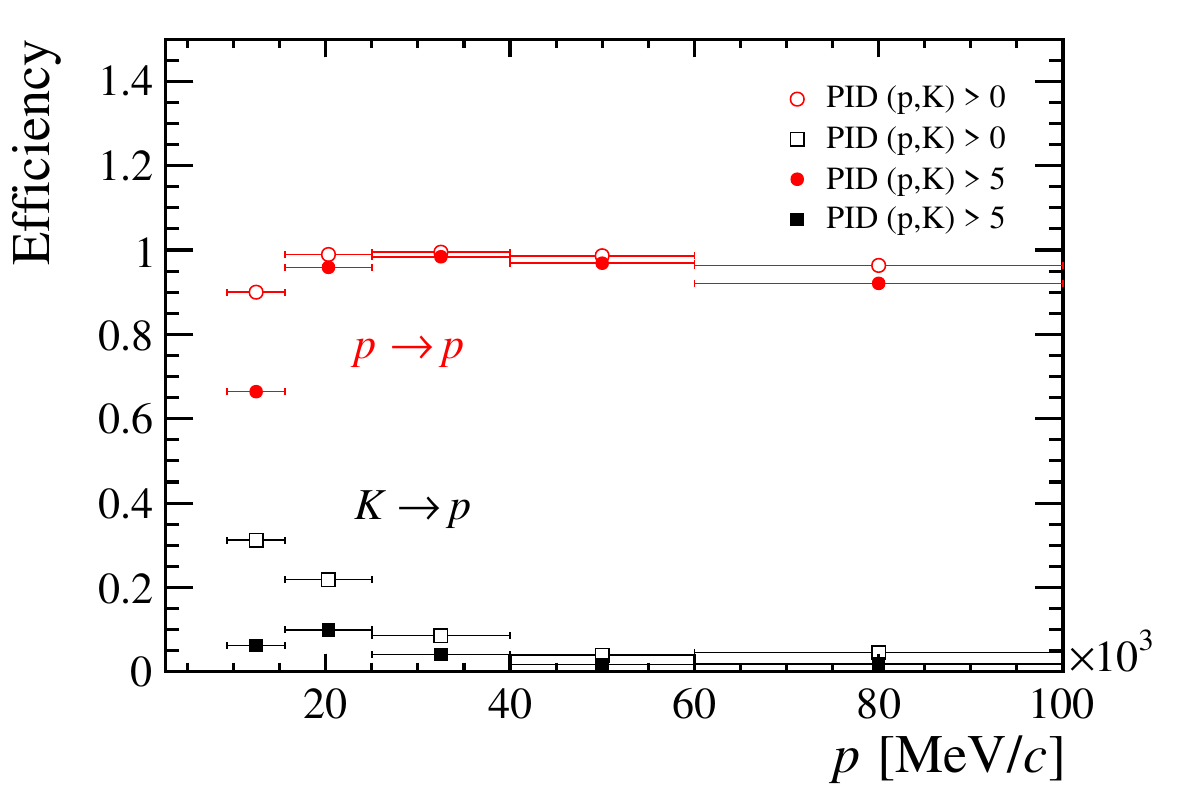}\put(-120,110){(c)}
    
    \caption{The efficiency of selecting (a) kaons and (b,c) protons with the associated leakage from misidentifying (a,b) pions and (c) kaons as a function of momentum. Two selections are made, a loose log-likelihood selection (hollow circles) and a tighter selection (solid circles).}
    \label{fig:PID_vs_p_2025}
\end{figure}

\begin{figure}
    \centering
        \includegraphics[width=0.45\columnwidth]{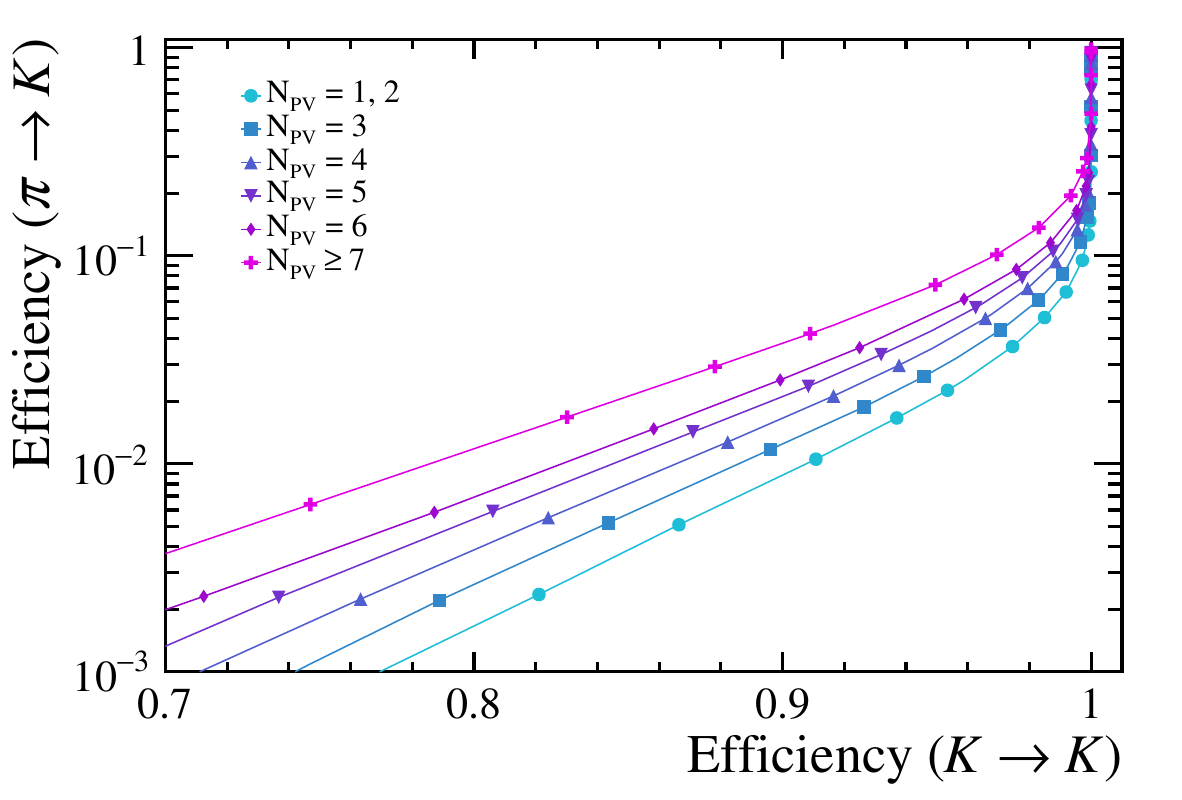}\put(-120,110){(a)}
        \includegraphics[width=0.45\columnwidth]{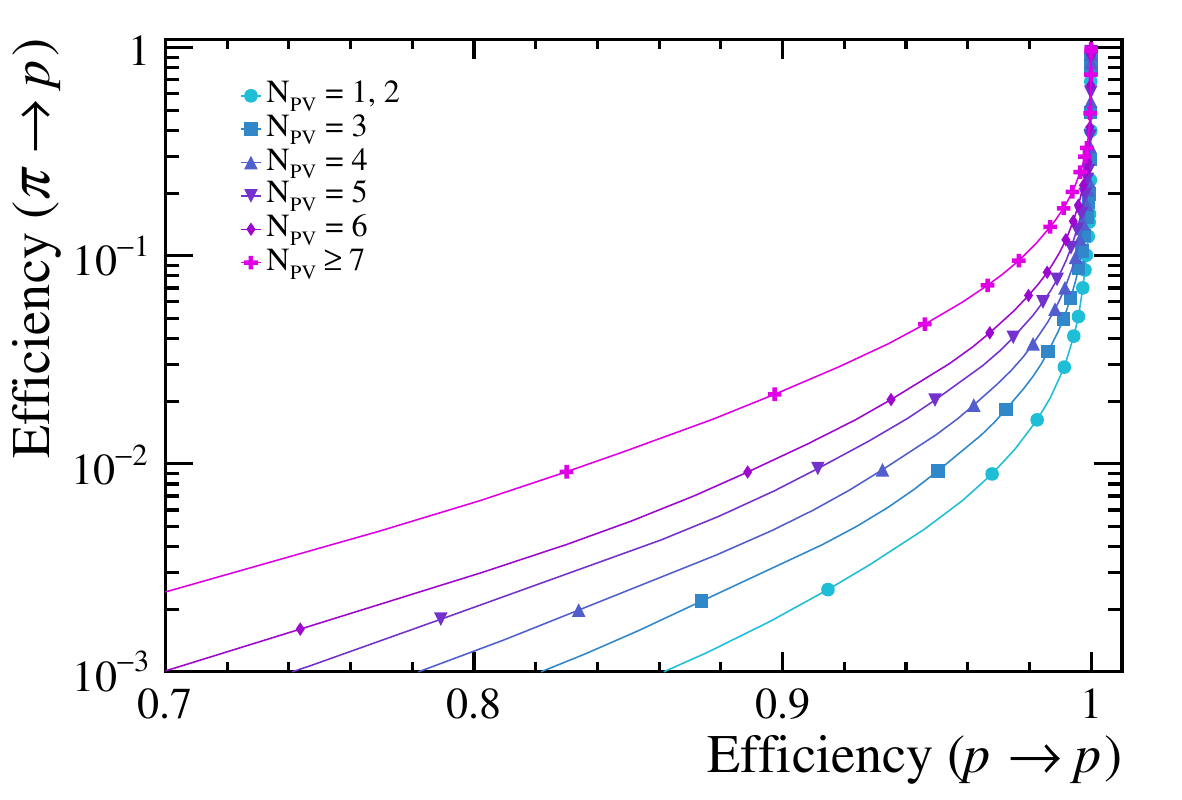}\put(-120,110){(b)}
        \\
        \includegraphics[width=0.45\columnwidth]{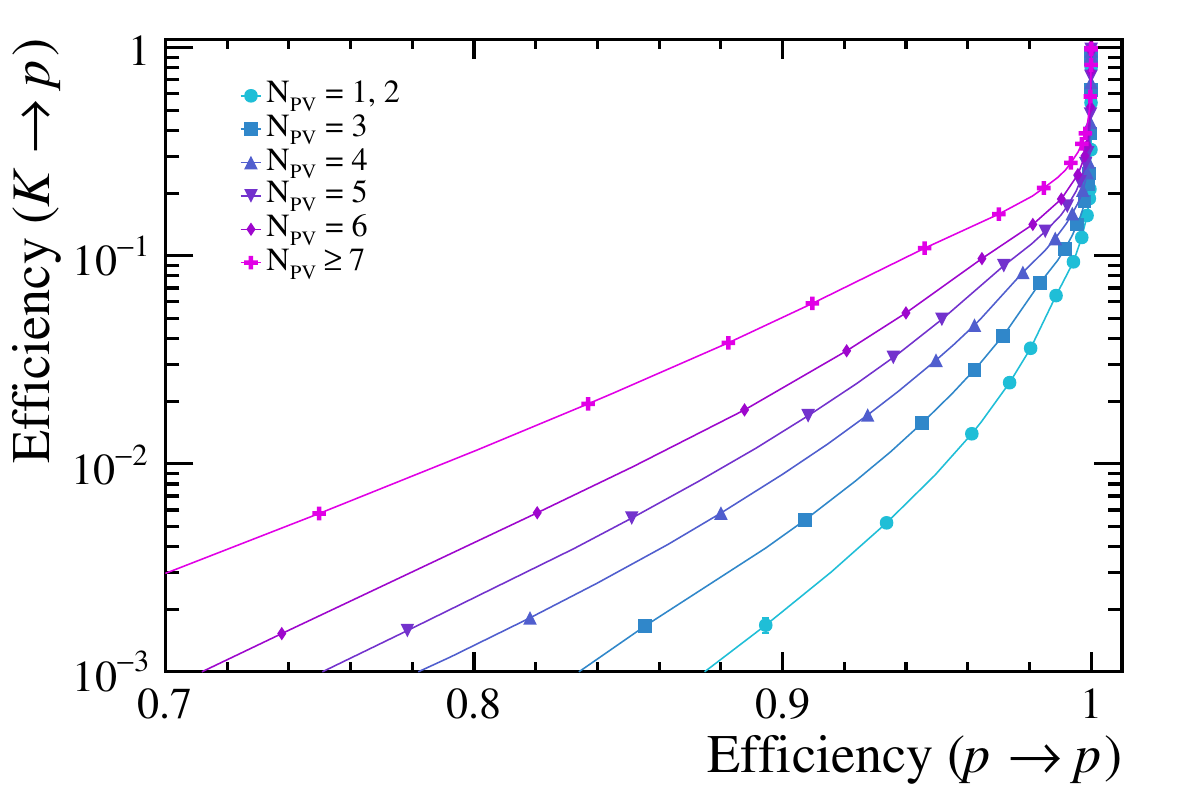}\put(-120,110){(c)}
    
    \caption{PID performance as a function of the number of primary vertices varying from $N_{PV}=1,\,2$ (similar to Run~2 conditions) up to $N_{PV}\geq7$. Efficiency of selecting (a) kaons and (b,c) protons with the associated leakage from misidentifying (a,b) pions and (c) kaons.}
    \label{fig:PID_vs_mult_2025}
\end{figure}

ID efficiency and misID probability are also measured as a function of particle momentum, as shown in Fig.~\ref{fig:PID_vs_p_2025} for 2025 data. In this case two selections are considered: a loose selection on the relevant DLL distribution, resulting in a high signal efficiency, and a tighter selection on the same variable, resulting in a good background rejection. In addition, performance is evaluated as a function of the number of primary vertices (reconstructed proton--proton interaction points) in the event, which serves as a proxy for event multiplicity, as shown in Fig.~\ref{fig:PID_vs_mult_2025} for data collected during 2025. Only a modest degradation of the particle-identification performance is observed as the event multiplicity increases, demonstrating the robustness of the upgraded detector under high-occupancy operating conditions.

The charged-hadron identification performance achieved during Run~3 is stable in time and marginally exceeds that obtained during Run~2 despite the substantially more challenging operating conditions.

\section{Conclusions}
\label{sec:Conclusions}

The \lhcb \rich detectors were upgraded to operate under the significantly more demanding conditions of \lhc Run~3, characterised by a five-fold increase in instantaneous luminosity and the introduction of the 40\mhz triggerless read-out architecture of \lhcb Upgrade~I.

Detailed commissioning and calibration procedures allowed the detectors to operate with stable performance throughout Run~3. The combined data-taking and data-quality efficiencies are above 99\%.

Monitoring and calibration procedures result in a uniform and stable photon detection efficiency,
whereas online calibration procedures allow corrections for refractive index variations due to changes of the pressure
and purity of the \rich gas radiators. The combination of the low- and high-level monitoring shows that the operational
and performance stability of the \rich system has been excellent, ultimately ensuring that the systematic uncertainties
associated with the response of the \rich detectors remain negligible.
The benchmark single-photon resolutions are measured to be $1.028\pm0.034$\mrad and $0.568\pm0.024$\mrad for \richone
and \richtwo, respectively. The mean photon yields are $44.8 \pm 3.1$ and $23.1 \pm 1.3$ photons per track for \richone and \richtwo, respectively.

The charged-hadron identification performance achieved during Run~3 meets and, in several momentum regions, exceeds the design expectations for the upgraded detector. Despite the substantially higher occupancies associated with the increased \lhc luminosity, the upgraded photon-detection system provides a higher photon yield, better Cherenkov-angle resolution and excellent particle-identification performance. Across the momentum range covered by the \rich detectors, kaon and proton identification efficiencies of approximately 95\% are achieved with pion misidentification probabilities of about 4\% and 2\%, respectively, while proton--kaon separation is maintained with a kaon misidentification probability of approximately 6\%.

These results demonstrate the successful commissioning and operations of the upgraded \rich detectors and confirm their ability to provide the stable and precise charged-hadron identification required by the LHCb physics programme throughout Run~3 and beyond.

\addcontentsline{toc}{section}{References}
\bibliographystyle{LHCb}
\bibliography{main,standard,LHCb-PAPER,LHCb-CONF,LHCb-DP,LHCb-TDR}
 
\newpage
\centerline
{\large\bf LHCb RICH group}
\begin
{flushleft}
\small
M.~Adinolfi$^{1}$\lhcborcid{0000-0002-1326-1264},
J.~Amey$^{1,*}$,
Z.~Amos$^{1}$\lhcborcid{0009-0000-3817-1794},
M.~Andreotti$^{2}$\lhcborcid{0000-0003-2918-1311},
A.~Anelli$^{3,4,a}$\lhcborcid{0000-0002-6191-934X},
A.~Balboni$^{2}$\lhcborcid{0009-0003-8872-976X},
P.~Barclay$^{5}$,
M.~Bartolini$^{6,*}$\lhcborcid{0000-0002-8479-5802},
M.~Benettoni$^{7}$\lhcborcid{0000-0002-4426-8434},
J.~Bex$^{6,9}$\lhcborcid{0000-0002-2856-8074}
% ...
\bigskip

{\footnotesize \it

$^{1}$H.H. Wills Physics Laboratory, University of Bristol, Bristol, United Kingdom\\
$^{2}$INFN Sezione di Ferrara, Ferrara, Italy\\
$^{3}$INFN Sezione di Milano-Bicocca, Milano, Italy\\
$^{4}$Universit{\`a} degli Studi di Milano-Bicocca, Milano, Italy\\
$^{5}$STFC Rutherford Appleton Laboratory, Didcot, United Kingdom\\
$^{6}$Cavendish Laboratory, University of Cambridge, Cambridge, United Kingdom\\
$^{7}$INFN Sezione di Padova, Padova, Italy\\
% ...
$^{9}$European Organization for Nuclear Research (CERN), Geneva, Switzerland\\
% ...
$^{a}$ Now at INFN Sezione di Cagliari, Monserrato, Italy\\
% ...
$ ^{*}$Formerly at\\
}
\end{flushleft}

\end{document}